\documentclass[reprint,aps,prb,superscriptaddress,amsmath,amssymb,floatfix]{revtex4-2}
\usepackage{bm}
\usepackage{booktabs}
\usepackage{graphicx}
\usepackage{xcolor}
\usepackage[colorlinks,linkcolor=blue!50!black,citecolor=blue!50!black,urlcolor=blue!50!black]{hyperref}
\newcommand{\nb}{\bar\sigma}

\graphicspath{{figures/}}
\begin{document}

\title{Microscopic identity of the hidden fermions behind the Mott gap and pseudogap in the Hubbard model}
\author{Lijun Zhu}
\affiliation{Division of Geological and Planetary Sciences, California Institute of Technology, Pasadena, CA 91125, USA}
\date{\today}

\begin{abstract}
Two-component descriptions of the doped Mott insulator attribute the Mott gap and the pseudogap to hybridization of the electron
with a second, ``hidden'' fermion, whose microscopic identity remains open. Using exact diagonalization of the square-lattice Hubbard
model, we project the electron dynamics onto the on-site Hubbard operators $e_{i\sigma}=c_{i\sigma}(1-n_{i\nb})$ and
$d_{i\sigma}=c_{i\sigma}n_{i\nb}$ and resolve the microscopic content of the dominant self-energy poles. In this exact representation
the electron couples only to $\tilde q$, the part of $q_{i\sigma}=c_{i\sigma}(2n_{i\nb}-1)$ orthogonal to it, the doorway through which
all other dynamics reaches the electron; its hybridization and dispersion are fixed by equal-time correlations. At half filling the
Mott pole is the dressed level of $\tilde q=q$. On doping the antinodal pseudogap pole descends from a pole of the self-energy of
$\tilde q$, pushed toward the Fermi level by level repulsion from $\tilde q$, and at $U=8t$ its $\tilde q$ content is only 4--7\%.
Composites of the electron with one or two other sites hold 95--97\% of the operator of the strong antinodal poles on the clusters
studied, and their extended part carries antiferromagnetic spin correlations. Despite this compact operator content, the pseudogap
hidden fermion extends over many levels of the electron's Krylov chain.
\end{abstract}

\maketitle

\section{Introduction}
\label{sec:intro}

In many strongly correlated electron systems a gap or pseudogap in the electron spectrum appears as a pole of the self-energy, a
hybridization of the electron with a second fermion that, without long-range order, is a composite of the electron with short-range
spin and charge fluctuations. At half filling such a pole opens the Mott gap of the Hubbard model \cite{Hubbard63,Georges96,Sakai09}
and replaces the Fermi surface by a surface of Green's function zeros \cite{Dzyaloshinskii03,StanescuPhillipsChoy07,Wagner23}. The
pseudogap of the underdoped cuprates suppresses the antinodal spectral weight up to a critical hole doping $p^*\approx0.19$--$0.23$
\cite{Keimer15,ProustTaillefer19}; in the two-dimensional Hubbard model \cite{Arovas22,Qin22} cluster dynamical mean-field theories
\cite{Maier05} find it momentum selective \cite{Kyung06,Gull10} and driven by short-range spin correlations \cite{Kyung06,Gunnarsson15},
and it too has been described by a self-energy pole and a Luttinger surface of zeros \cite{YRZ06,StanescuKotliar06}. Similar partners
appear in Sr$_2$IrO$_4$ \cite{Bertinshaw19}, iron-based superconductors \cite{Kugler22}, heavy-fermion metals
\cite{Kirchner20,PaschenSi21} and twisted bilayer graphene \cite{Ledwith25,HuSongBernevig25,SongBernevig22,Checkelsky24}.

Several proposals make the second fermion explicit: a hidden Fermi liquid \cite{Anderson08,CaseyAnderson11}, quasiparticles at a
Luttinger surface \cite{Fabrizio22} and hybridization with a composite fermion \cite{Yamaji11}. In the two-impurity Anderson model
Ref.~\cite{ZhuZhu13} introduced an explicit operator for the hidden fermion, the on-site composite
$q_{i\sigma}=f_{i\sigma}(2n_{i\nb}-1)$, whose $f$-irreducible propagator makes up the singular part of the $f$-electron self-energy;
where the intersite (RKKY) exchange dominates, $q$ is coherent at the Fermi level and the $f$-electron spectrum is pseudogapped. In the
Hubbard model, auxiliary fermions fitted to cluster self-energies generate the pseudogap \cite{Sakai16PRL,Sakai16PRB,Sakai15}, ancilla
fermions are added to the electron \cite{ZhangSachdev20,Mascot22}, $c_{i\sigma}(1-2n_{i\nb})=-q_{i\sigma}$ is taken as the Mott-gap
fermion and an extended ``dark'' fermion as the pseudogap one \cite{ImadaSuzuki19}, extended spin-dependent composites are inferred from
the charge dynamics \cite{Ido20}, and dynamical-cluster calculations find an antinodal self-energy pole below $p^*$ \cite{Pelz26a,Pelz26b}.
The composite operator method \cite{ManciniAvella04,AvellaMancini98,Avella14,DiCioloAvella18} builds the Green's function from the on-site
Hubbard operators \cite{Hubbard65}
\begin{equation}
e_{i\sigma}=c_{i\sigma}(1-n_{i\nb}),\qquad d_{i\sigma}=c_{i\sigma}n_{i\nb}.
\label{eq:ed}
\end{equation}
These proposals address one question: \emph{can a two-component description account completely for the low-energy electron spectrum of
a lattice system, and how is its second component related to $q$?} It has been answered exactly only in the atomic limit
\cite{ImadaSuzuki19}, in the two-impurity model \cite{ZhuZhu13} and in solvable lattice models with correlated hopping and no Mott physics
\cite{GK26}, and in all three the second component is $q$ itself. For the Hubbard model the question is whether the pseudogap pole remains the dressed level of $q$, so that one hidden fermion lies
behind both gaps and the pseudogap is a dressed Mott pole, or originates in an excitation coupled to $q$, a second hidden fermion that
a two-component model built on $q$ captures only through a dynamical self-energy of $q$.

The question is sharp because the on-site candidates form a small space. An operator on site $i$ alone that removes an electron of spin
$\sigma$ has only the matrix elements $|\sigma\rangle\to|0\rangle$ and $|{\uparrow\downarrow}\rangle\to|\bar\sigma\rangle$, and is
therefore a combination of $e_{i\sigma}$ and $d_{i\sigma}$. The electron $c_{i\sigma}=e_{i\sigma}+d_{i\sigma}$, the Mott-gap fermion
$q_{i\sigma}=d_{i\sigma}-e_{i\sigma}$, the doublon-phase family $e^{i\phi n_{i\nb}}c_{i\sigma}=e_{i\sigma}+e^{i\phi}d_{i\sigma}$
\cite{GK26} and the ``stronger candidate'' $\tilde f_{i\sigma}\propto(1-x)\,e_{i\sigma}-(1+x)\,d_{i\sigma}$ of Ref.~\cite{Sakai16PRL}, with
$x$ the hole doping, all lie in $\mathrm{span}\{e,d\}$, so one exact test rules on all of them. Since we project at each $\bm k$, the test
admits any translation-invariant superposition
\begin{equation}
\sum_j\big[\alpha(\bm r_i-\bm r_j)\,e_{j\sigma}+\beta(\bm r_i-\bm r_j)\,d_{j\sigma}\big],
\label{eq:onsite}
\end{equation}
which we call \emph{on-site}. An operator is \emph{extended} when it contains products of operators on different sites, such as
$c_{j\nb}S^{\mp}_i$; its on-site fraction is the squared norm of its projection onto $\mathrm{span}\{e,d\}$ in the metric
$\langle\{A,B^\dagger\}\rangle$, relative to its own. The distinction is the internal extent of the composite, as between Frenkel and
Wannier excitons, not its motion: an on-site fermion disperses, and its level and self-energy can be nonlocal.

We perform this test, the exact two-component test with the electron and $q$, since $\mathrm{span}\{e,d\}=\mathrm{span}\{c,q\}$. We
compute the Green's function matrix of $(c_{\bm k},q_{\bm k})$ on finite clusters and project the dynamics onto it (Mori--Zwanzig
\cite{Zwanzig61,Mori65a}), exactly where two-pole, composite-operator and equation-of-motion theories approximate it
\cite{Roth69,PrelovsekRamsak01,PrelovsekRamsak02,PlakidaOudovenko07,PlakidaOudovenko14}. The electron then hybridizes only with
$\tilde q$, the part of $q$ orthogonal to it, $\Sigma_c=V^2/(z-\varepsilon_{\tilde q}-\Sigma_{\tilde q})$, with $V^2$ and
$\varepsilon_{\tilde q}$ fixed by equal-time correlations. We call $\tilde q$ the doorway, after the doorway states of nuclear reactions
\cite{Feshbach67}: every other excitation, including the spin fluctuations that spin-fluctuation theories couple to the electron directly
\cite{BickersScalapinoWhite89,VilkTremblay97,AbanovChubukov03}, reaches the electron through $\Sigma_{\tilde q}$. We have three
main results. (i) At half filling the Mott pole is the dressed level of $\tilde q=q$, and the residual beyond $\{e,d\}$ has 1--10\% of the
low-energy slope of $\Sigma_c$ (Sec.~\ref{sec:halffilling}). (ii) On doping $\tilde q$ remains the doorway, but at $U=8t$ the antinodal
pseudogap pole has a $\tilde q$ content of only 4--7\% and lies almost entirely in composites of the electron with one or two other
sites, carrying antiferromagnetic spin correlations (Secs.~\ref{sec:doping}--\ref{sec:extended}). (iii) Level repulsion places this pole
near $\mu$: with a cuprate-like $t'=-0.3t$, $\Sigma_{\tilde q}$ has at the antinode a coherent pole, carried mainly by the spin-assisted
hopping of $\tilde q$, whose operator $\varphi$ is a composite of the electron with spin fluctuations of several momenta, and the
pseudogap pole is the lower level of $\tilde q$ and $\varphi$ (Sec.~\ref{sec:repulsion}). Both hidden fermions share their largest
component, the split electron formed from the removal and addition parts of $c$ (Sec.~\ref{sec:extended}). The Mott hidden fermion is
concentrated near the head of the Krylov chain, whereas the pseudogap hidden fermion extends over many levels (Sec.~\ref{sec:chain}).
Away from the antinode the doped self-energy spreads over many weak poles (Sec.~\ref{sec:spread}).

\section{Model and method}
\label{sec:method}

\subsection{Model}
\label{sec:model}

We study the Hubbard model on the square lattice,
\begin{equation}
H=H_0+H_U=\sum_{ij,\sigma}t_{ij}c^\dagger_{i\sigma}c_{j\sigma}+U\sum_in_{i\uparrow}n_{i\downarrow},
\label{eq:H}
\end{equation}
with $t_{ij}=-t$ on nearest-neighbor and $-t'$ on next-nearest-neighbor bonds and $t=1$ the unit of energy, so that
$\varepsilon_{\bm k}=-2t(\cos k_x+\cos k_y)-4t'\cos k_x\cos k_y$. The hole doping is $x=1-N_e/N$ for $N_e$ electrons on $N$ sites. Since
$c_{i\sigma}=e_{i\sigma}+d_{i\sigma}$ and $q_{i\sigma}=d_{i\sigma}-e_{i\sigma}$, and likewise for the Fourier components, $\{e,d\}$ and $\{c,q\}$ span the same space; $e$ and $d$ are only a
convenient computational basis. We compute the electron Green's function $G_c(\bm k,z)$ and its spectral function
$A_c(\bm k,\omega)=-\mathrm{Im}\,G_c(\bm k,\omega+i0^+)/\pi$, the diagonal elements $G_{ee}$ and $G_{dd}$ of the on-site Green's
function matrix [Eq.~\eqref{eq:Ged}], and the Green's functions of the composite fields below by Lanczos exact diagonalization on
finite clusters (Sec.~\ref{sec:numerics} and Appendix~\ref{app:numerics}). The off-diagonal elements follow from these spectra:
$G_{ed}=G_{de}$ (Appendix~\ref{app:pt}) and $G_{ed}=\tfrac12(G_c-G_{ee}-G_{dd})$ by polarization. On the Hubbard lattice $G_{ee}$ and
$G_{dd}$ also follow from $G_c$ by Eq.~\eqref{eq:Uud}; computing them directly keeps the projections independent of that identity,
which fails once $[c_{i\sigma},H]$ contains fields outside $\mathrm{span}\{e,d\}$ (Sec.~\ref{sec:discussion}). Every other quantity is derived from these converged spectra.

\subsection{Projection and the Krylov chain}
\label{sec:krylov}

\paragraph{Projection.} We project the electron dynamics onto the on-site fields $e_{\bm k}$ and $d_{\bm k}$, with Green's function matrix
and metric
\begin{eqnarray}
G(\bm k,z)&=&\begin{pmatrix}G_{ee}&G_{ed}\\G_{de}&G_{dd}\end{pmatrix},\nonumber\\
S&=&\begin{pmatrix}(e|e)&(e|d)\\(d|e)&(d|d)\end{pmatrix}=\frac12\begin{pmatrix}1+x&0\\0&1-x\end{pmatrix},
\label{eq:Ged}
\end{eqnarray}
where $(A|B)=\langle\{A,B^\dagger\}\rangle$. With the static part $\Omega=S^{-1/2}M^{(1)}S^{-1/2}$,
$M^{(1)}_{AB}=\langle\{[A,H-\mu N],B^\dagger\}\rangle$, the residual self-energy matrix
\begin{equation}
\Sigma_r(z)=z-\Omega-S^{1/2}G(z)^{-1}S^{1/2}
\label{eq:sigmar}
\end{equation}
holds everything outside the span. The same definitions apply to any field basis. For on-site fields and inversion-symmetric composites with real coefficients, off-diagonal elements follow from diagonal spectra by
polarization, $G_{AB}=\frac12(G_{A+B}-G_{AA}-G_{BB})$, since their residues are real on all our clusters (Appendix~\ref{app:pt}).

\paragraph{Krylov levels.} With $\mathcal Lo=[o,H-\mu N]$, so that all energies are measured from $\mu$ (Sec.~\ref{sec:numerics}), the $n$-th Krylov level is
$\mathcal K_n(\bm k)=\mathrm{span}\{c_{\bm k},\mathcal Lc_{\bm k},\dots,\mathcal L^{n-1}c_{\bm k}\}$. Lanczos orthonormalization in the
metric $(A|B)$ turns it into vectors $\xi_0=c_{\bm k},\xi_1,\dots,\xi_{n-1}$ on which $\mathcal L$ is a chain,
$\mathcal L\xi_n=b_{n-1}\xi_{n-1}+a_n\xi_n+b_n\xi_{n+1}$, whose equal-time coefficients are those of the continued fraction of $G_c$ \cite{Mori65b},
\begin{equation}
G_c(\bm k,z)^{-1}=z-a_0-\cfrac{b_0^2}{z-a_1-\cfrac{b_1^2}{z-a_2-\cdots}}.
\label{eq:cf}
\end{equation}
The projection onto $\mathcal K_n$ leaves a rank-one residual, the remainder $\Sigma^{(n)}=b_{n-1}^2G^{(n)}$, with $\Sigma^{(1)}=\Sigma_c$ and
$G^{(n)}=[z-a_n-\Sigma^{(n+1)}]^{-1}=(\xi_n|(z-\mathcal Q_n\mathcal L\mathcal Q_n)^{-1}|\xi_n)$, $\mathcal Q_n=1-\sum_{l<n}|\xi_l)(\xi_l|$,
the propagator of $\xi_n$ projected off $\mathcal K_n$. It sums only the processes that do not return to $\xi_0,\dots,\xi_{n-1}$,
and its poles are the zeros of $G^{(n-1)}$. All levels follow from the exact electron spectrum; the fraction is the auxiliary-chain representation of the self-energy of Ref.~\cite{Sen20}.
Reference~\cite{Pelz26L} formulates the dynamical self-energy through the single-particle irreducible Liouvillian and uses its continued
fraction to interpolate cluster dynamical mean-field results; its first normalized operator is $\xi_1=\tilde q$ here.
We do not build the chain for a few levels and close it with an ansatz, as two-pole and composite-operator approximations do
\cite{Roth69,AvellaMancini98}. We read $a_n$, $b_n$ and the remainders off the computed $G_c$, 170--350 levels deep, and cut the
chain only to test what a truncation would lose.

\subsection{\texorpdfstring{$\mathcal K_2$}{K2}: the doorway}
\label{sec:doorway}

The commutator of the electron with the Hamiltonian is
\begin{equation}
[c_{\bm k\sigma},H]=\varepsilon_{\bm k}\,c_{\bm k\sigma}+U\,d_{\bm k\sigma}:
\label{eq:comm}
\end{equation}
the hopping acts along $c_{\bm k\sigma}$, and the interaction adds only the on-site field $d_{\bm k\sigma}$. For any one-body hopping,
therefore, $\mathcal K_2=\mathrm{span}\{e,d\}=\mathrm{span}\{c,q\}$, and $\xi_1$ is $q$ orthogonalized to the electron
[$\langle\{q_{i\sigma},c^\dagger_{i\sigma}\}\rangle=-x$],
\begin{equation}
\xi_1=\tilde q_{\bm k}=\frac{q_{\bm k}+x\,c_{\bm k}}{\sqrt{1-x^2}}\qquad(\tilde q=q\ \text{at half filling}).
\label{eq:qtilde}
\end{equation}
The interaction thus generates a second fermionic degree of freedom in operator space, orthogonal to the electron, without adding an
orbital. The doorway is the electron dressed by the density fluctuation of the opposite spin on its site,
$\tilde q_{i\sigma}=c_{i\sigma}\,\delta n_{i\nb}/\sqrt{m(1-m)}$ with $\delta n_{i\nb}=n_{i\nb}-m$ and $m=\langle n_{i\nb}\rangle=(1-x)/2$,
or in momentum space
\begin{equation*}
\tilde q_{\bm k\sigma}=\frac{1}{N\sqrt{m(1-m)}}\sum_{\bm q}c_{\bm k-\bm q,\sigma}\,\delta n_{\bm q\nb},
\end{equation*}
with $\delta n_{\bm q\nb}=\sum_ie^{-i\bm q\cdot\bm r_i}\delta n_{i\nb}$.
The on-site interaction gives every transfer $\bm q$ the same bare amplitude, and the subtraction of the mean density removes the only
overlap with $c_{\bm k\sigma}$, at $\bm q=0$. On the Lanczos chain the
electron's only neighbor is $\tilde q$: every other excitation, whether spin, charge or pair fluctuations or extended composites, lies from
$\xi_2$ on and reaches the electron only through $\tilde q$, the doorway. In the frame $(c,\tilde q)$, $S=1$ and
\begin{equation}
G^{-1}=z-\Omega-\Sigma_r=\begin{pmatrix}z-\tilde\varepsilon_{\bm k}&-V\\-V&z-\varepsilon_{\tilde q}-\Sigma_{\tilde q}\end{pmatrix},
\label{eq:sigmaq}
\end{equation}
with $\tilde\varepsilon_{\bm k}=a_0=\varepsilon_{\bm k}+\tfrac U2(1-x)-\mu$ the Hartree-shifted band, $V=b_0$ the hybridization,
$\varepsilon_{\tilde q}(\bm k)=a_1$ the static level of $\tilde q$ and $\Sigma_{\tilde q}=\Sigma^{(2)}=b_1^2G^{(2)}$ its self-energy. Since
$\mathcal Lc_{\bm k}$ lies in $\mathcal K_2$, $\Sigma_r$ has no electron row or column: the residual sits entirely in the $\tilde q$ element.
The $cc$ element gives, with no approximation,
\begin{equation}
G_c(\bm k,z)^{-1}=z-\tilde\varepsilon_{\bm k}-\frac{V^2}{z-\varepsilon_{\tilde q}(\bm k)-\Sigma_{\tilde q}(\bm k,z)},
\label{eq:twocomp}
\end{equation}
so $\Sigma_c$ and $\Sigma_{\tilde q}$ are the residuals of $\mathcal K_1$ and $\mathcal K_2$. Solved for the doorway, it gives
\begin{equation}
\begin{aligned}
G^{(1)}(\bm k,z)^{-1}&=\frac{V^2}{z-\tilde\varepsilon_{\bm k}-G_c(\bm k,z)^{-1}}\\
&=z-\varepsilon_{\tilde q}(\bm k)-\Sigma_{\tilde q}(\bm k,z),
\end{aligned}
\label{eq:Gq}
\end{equation}
the $n=1$ case of $G^{(n)}$, the propagator of $\tilde q$ with the electron projected out. It differs from the full propagator
of $\tilde q$, the $\tilde q\tilde q$ element of the inverse of Eq.~\eqref{eq:sigmaq},
$G_{\tilde q}=(z-\tilde\varepsilon_{\bm k})G^{(1)}G_c=G^{(1)}+G^{(1)}VG_cVG^{(1)}$, whose poles are among those of $G_c$, the eigenstates of $H$.
Both have unit weight and first moment $\varepsilon_{\tilde q}$; the coupling to the electron raises the second central moment from
$b_1^2$ to $b_1^2+V^2$.
Equation~\eqref{eq:cf} is the continued fraction of the electron chain $T$, whose eigenvalues are the poles of $G_c$; $G^{(1)}$ is
that of the doorway chain $T'$, $T$ without its electron site, whose eigenvalues are the poles of $\Sigma_c=V^2G^{(1)}$: the zeros
of $G_c$, where $G_{\tilde q}$ has no pole. Throughout, $\Sigma_c$ denotes the self-energy without its Hartree term
$\Sigma_\infty=Um$, which Eq.~\eqref{eq:twocomp} places in $\tilde\varepsilon_{\bm k}$; it is restored only in
Appendix~\ref{app:composition}. Whether $\{e,d\}$
absorbs the low-energy self-energy is measured by how much of it $\Sigma_{\tilde q}$ retains near $\mu$, through $\lambda_r$ and $W_r$
(Sec.~\ref{sec:measures}). The projection reproduces the first four spectral
moments, the level of the two-pole approximations \cite{Roth69,AvellaMancini98} (the Hubbard-I approximation \cite{Hubbard63} fixes three). In the language of doorway states,
$-\mathrm{Im}\,\Sigma_{\tilde q}$ is the spreading width: where it is small near $\mu$, as at half filling, $\tilde q$ is an isolated doorway
and itself the low-energy excitation; where it is large, as on doping, its strength is fragmented over the states behind it.

The weight and level of the doorway are equal-time averages (Appendix~\ref{app:epsq}),
\begin{equation}
V^2=b_0^2=U^2m(1-m)=\tfrac{U^2}{4}(1-x^2),
\label{eq:V2}
\end{equation}
independent of $\bm k$ and $z$, and, in a spin-singlet ground state,
\begin{eqnarray}
  \varepsilon_{\tilde q}(\bm k)&=&C+\frac{4}{1-x^2}\,\frac1N\sum_{\bm q}\Big[S(\bm q)+\tfrac14 N(\bm q)\nonumber\\
  &&-P(\bm q)\Big]\,\varepsilon_{\bm k-\bm q},
  \label{eq:epsqS}
\end{eqnarray}
with $S(\bm q)$, $N(\bm q)$ and $P(\bm q)$ the equal-time spin, connected charge and on-site pair structure factors and $C$ a constant:
$\tilde q$ disperses with the electron band averaged over momentum transfers $\bm q$, weighted by the fluctuations at $\bm q$, through the
correlation-assisted hopping of Sec.~\ref{sec:K3}.

Equation~\eqref{eq:twocomp} is an exact, momentum-resolved lattice generalization of the $(f,\bar f)$ hybridization model of
Ref.~\cite{ZhuZhu13}: at half filling $\bar f=\pm q$, the coupling is $U/2$ and $G^{(1)}$ [Eq.~\eqref{eq:Gq}] plays the role of their
$\tilde G_0$, while on doping the orthogonalization fixes the doorway and its coupling [Eqs.~\eqref{eq:qtilde} and \eqref{eq:V2}]. It is
also the exact form of the two-component model of Refs.~\cite{Sakai16PRL,Sakai16PRB} with their ``stronger candidate'' $\tilde f$, which
the condition
$\langle\{\tilde f_{i\sigma},c^\dagger_{i\sigma}\}\rangle=0$ fixes to $\pm\tilde q$. ``$q$ is the hidden fermion'' at $\bm k$ means that
$\Sigma_{\tilde q}$ has no pole near the low-energy pole of $\Sigma_c$, which is then the $\tilde q$ level dressed off resonance and has $\tilde q$ content $R_1/V^2<1$ (Sec.~\ref{sec:measures}), as an electron quasiparticle with $Z<1$ remains the electron; where
$\Sigma_{\tilde q}$ has a pole nearby, the pole of $\Sigma_c$ is a fragment of whatever $\tilde q$ couples to. The criterion is the origin of
the pole, not its operator content: even the dressed $\tilde q$ level is only partly on site. The doorway structure is exact wherever Eq.~\eqref{eq:comm} holds,
and fails with density-assisted hopping or a nearest-neighbor interaction. The chain still has a doorway there, the normalized part
of $\mathcal Lc_{\bm k}$ orthogonal to the electron, but it is no longer on site: a nearest-neighbor repulsion $V_1$ adds
$V_1c_{i\sigma}N_i$ to $Ud_{i\sigma}$, with $N_i$ the charge on the four neighbors of $i$, and density-assisted hopping adds
composites of its own (Sec.~\ref{sec:discussion}).

By Eq.~\eqref{eq:comm} the matrix elements $u_o$ of $o=c,d$ between the ground state and any eigenstate at excitation energy
$\omega_n$ (measured from $\mu$) obey
\begin{equation}
Uu_d=(\omega_n+\mu-\varepsilon_{\bm k})\,u_c,
\label{eq:Uud}
\end{equation}
so every on-site fermion has the electron's spectrum, reweighted state by state [Eqs.~\eqref{eq:Aed} and \eqref{eq:Af}, Appendix~\ref{app:composition}]:
none has weight where the electron has none, or a pole on its surface of zeros. The doorway structure thus fixes $V^2$, $\varepsilon_{\tilde q}$
and the on-site content of every state; all remaining dynamics, and everything the measures of Sec.~\ref{sec:measures} test, is in
$\Sigma_{\tilde q}$.

\subsection{\texorpdfstring{$\mathcal K_3$}{K3}: correlation-assisted hopping}
\label{sec:K3}

The third level adds the hopping part of $[d_{\bm k},H]$, the first extended composites; each further level extends them by one bond.
On site $i$, with $\bm\sigma$ the Pauli matrices and $[d_{i\sigma},H_U]=Ud_{i\sigma}$,
\begin{equation}
[d_{i\sigma},H_0]=\sum_jt_{ij}\big[\tfrac12n_ic_{j\sigma}-(\bm S_i\cdot\bm\sigma\,c_j)_\sigma-c^\dagger_{j\nb}c_{i\nb}c_{i\sigma}\big],
\label{eq:dH0}
\end{equation}
the charge-, spin- and pair-assisted hopping composites \cite{Avella14,Ido20}: $q$ hops to a neighbor together with a density, spin or
pair fluctuation. With $n_i$ replaced by $\delta n_i=n_i-(1-x)$ (Fourier components as for $\delta n_{\bm q\nb}$ in Sec.~\ref{sec:doorway}), which removes the part along $c$, the Bloch sum is
\begin{eqnarray}
h_{\bm k}&=&\frac1N\sum_{\bm q}\varepsilon_{\bm k-\bm q}\big[\tfrac12c_{\bm k-\bm q,\sigma}\delta n_{\bm q}-(\bm S_{\bm q}\cdot\bm\sigma\,c_{\bm k-\bm q})_\sigma\nonumber\\
&&{}\mp c^\dagger_{\bm q-\bm k,\nb}P_{\bm q}\big]
\label{eq:hk}
\end{eqnarray}
(inversion-symmetric hopping, $P_i=c_{i\downarrow}c_{i\uparrow}$, upper sign for $\sigma=\uparrow$). Since $\mathcal L^2c_{\bm k}$ adds only
$Uh_{\bm k}$ to $\mathcal K_2$, and $h_{\bm k}$ is orthogonal to $c_{\bm k}$ but not to $\tilde q_{\bm k}$,
\begin{eqnarray}
\mathcal K_3(\bm k)&=&\mathrm{span}\{c_{\bm k},\tilde q_{\bm k},\xi_{2,\bm k}\},\nonumber\\
b_1\xi_{2,\bm k}&=&\frac{2}{\sqrt{1-x^2}}\,\mathcal Q_2h_{\bm k},
\label{eq:xi2}
\end{eqnarray}
with $\mathcal Q_2$ projecting out $\mathcal K_2$. The $\tilde q$ component of $h_{\bm k}$ gives the dispersion of
$\varepsilon_{\tilde q}(\bm k)$ [Eq.~\eqref{eq:epsqS}]; the rest, $\xi_2$, is the first extended operator of the chain and carries the
weight $b_1^2$ of $\Sigma_{\tilde q}=b_1^2G^{(2)}$. Like $\tilde q$, $\xi_2$ and every later $\xi_n$ carry the charge, spin and momentum of
$c_{\bm k\sigma}$, since $\mathcal L$ commutes with the symmetries of $H$: the density, spin and pair fluctuations of Eq.~\eqref{eq:hk}
enter the chain only bound to a fermion, and the spin term couples $\bm S_{\bm q}$ and $c_{\bm k-\bm q}$ to total spin $1/2$ only. What
sets $q$ apart is that it is on site and canonical, $\{q_{i\sigma},q^\dagger_{i\sigma}\}=1$; $\{\xi_{2,\bm k},\xi^\dagger_{2,\bm k}\}$ is
an operator, normalized only in the ground-state average. Projecting the three terms of Eq.~\eqref{eq:hk} separately splits $\Sigma_{\tilde q}$ by
channel (Sec.~\ref{sec:doping}). The neighbor-dressed fields of Appendix~\ref{app:nbfields} and the $(\pi,\pi)$ spin composites of
Sec.~\ref{sec:extended} are two-site composites of the same kind.

\subsection{Computed quantities}
\label{sec:measures}

\paragraph{Low-energy measures.} We characterize the low-energy part of a self-energy by its slope $\lambda$ and its weight $W$,
\begin{eqnarray}
\lambda(w_0)&=&-\frac{\mathrm{Im}\,\Sigma(iw_0)}{w_0}=\int\! d\epsilon\,\frac{A_\Sigma(\epsilon)}{\epsilon^2+w_0^2},\nonumber\\
W(\Lambda)&=&\int_{-\Lambda}^{\Lambda}\!d\epsilon\,A_\Sigma(\epsilon),
\label{eq:measures}
\end{eqnarray}
with energies measured from $\mu$ and $A_\Sigma=-\mathrm{Im}\,\Sigma(\epsilon+i0^+)/\pi\ge0$. A pole at $s$ with residue $R$ contributes
$R/(s^2+w_0^2)$ to $\lambda$, the weight with which that excitation is mixed into a state at the Fermi level; $W(\Lambda)$ counts the
residues within $\Lambda$ of $\mu$ equally. Since a pole near $\mu$ contributes $R/s^2$ as $w_0\to0$ and can dominate $\lambda$
inside the finite-size gap, we use $w_0=0.3t$, comparable to the cluster gaps, and check every conclusion with $W(0.5t)$. For $\Sigma_c$ these are $\lambda_c$ and $W_c$, the dressing
of the electron at $\mu$: its Lorentzian-weighted spectral weight near $\mu$, $-w_0\,\mathrm{Im}\,G_c(\bm k,iw_0)$, is at most
$1/(1+\lambda_c)$, and $\lambda_c\to1/Z_c-1$ as $w_0\to0$ in a Fermi liquid.

\paragraph{Tests of a basis.} For the residual $\Sigma_r$ of a field basis [Eq.~\eqref{eq:sigmar}] we take $\lambda_r$ and $W_r$ on the
band $v$ of $\Omega+\mathrm{Re}\,\Sigma_r(iw_0)$ nearest $\mu$: $|v_{\tilde q}|^2\Sigma_{\tilde q}$ for $\{e,d\}$
[Eq.~\eqref{eq:sigmaq}], a full matrix for a basis that is not a Krylov level, such as one with extended composites or the split
electron $c_{\rm sp}$ [Eq.~\eqref{eq:qsplit}]. The ratio $\lambda_r/\lambda_c$ is a diagnostic, not a fraction of $\Sigma_c$, since the
two belong to different propagators: $\ll1$, the basis absorbs the low-energy dressing of the electron; $\gtrsim1$, it does not.
The operator content of a pole is measured separately, by the projection below. $W_r/W_c$ says the same for the weight within $\Lambda$. Without a
choice of basis, the slope $\lambda^{(n)}$ of the remainder $\Sigma^{(n)}$ says whether the Krylov level $\mathcal K_n$ absorbs the
low-energy self-energy.

\paragraph{Poles and their operators.} Independently of any basis, the self-energy is a sum of poles,
$\Sigma_c(\bm k,z)=\sum_jR_j/(z-s_j)$, its Lehmann representation as hybridization with auxiliary noninteracting
fermions \cite{GramschPotthoff15}. The $s_j$ are the eigenvalues of the doorway chain $T'$ of Eq.~\eqref{eq:Gq}, and $R_j=b_0^2\chi_j(1)^2$, with $\chi_j$ its eigenvectors (Appendix~\ref{app:sumrules}). Each pole is an excitation of the projected dynamics that makes up $\Sigma_c$, not
an eigenstate of $H$. Its operator $\Psi_j=(s_j-\mathcal L)^{-1}c_{\bm k}$ is the eigenoperator of the projected Liouvillian
$\mathcal Q\mathcal L\mathcal Q$, $\mathcal Q=1-|c_{\bm k})(c_{\bm k}|$, with eigenvalue $s_j$; it is orthogonal to the electron, since
$(\Psi_j|c_{\bm k})=G_c(\bm k,s_j)=0$, and has norm $(\Psi_j|\Psi_j)=-\partial_zG_c(\bm k,s_j)=1/R_j$. Without the projection,
\begin{equation}
(\hat\Psi_j|c_{\bm k})=0,\qquad
\mathcal L\hat\Psi_j=s_j\hat\Psi_j-\sqrt{R_j}\,c_{\bm k},
\label{eq:hidden_coupling}
\end{equation}
for the normalized operator $\hat\Psi_j=\sqrt{R_j}\,\Psi_j$: it is orthogonal to the electron, yet $\mathcal L$ couples it to the
electron with strength $|(\mathcal L\hat\Psi_j|c_{\bm k})|^2=R_j$. The orthogonality is a cancellation, not an absence: in $(\Psi_j|c_{\bm k})=G_c(\bm k,s_j)$ the
contributions of the poles of $G_c$ below $s_j$ cancel those above it, and for a zero between the removal and addition spectra these
are the removal and addition parts. The pole operator can therefore have a large content in the split electron $c_{\rm sp}$
[Eq.~\eqref{eq:qsplit}], itself orthogonal to the electron. Since $\mathcal Lc_{\bm k}=a_0c_{\bm k}+V\tilde q_{\bm k}$, its
$\tilde q$ content is
\begin{equation}
w_j=|(\hat\Psi_j|\tilde q_{\bm k})|^2=\frac{R_j}{V^2},\qquad\sum_jw_j=1,
\label{eq:wj}
\end{equation}
so doping hardly changes the total weight $V^2=\tfrac{U^2}{4}(1-x^2)$ with which the electron couples to these excitations, only how
it is distributed over them. The $w_j$ are contents, the residues of the projected propagator $G^{(1)}$ [Eq.~\eqref{eq:Gq}] at $s_j$, not spectral weights of the full $G_{\tilde q}$: at $s_j$ the spectral weight of $\tilde q$, like that of
every on-site fermion [Eq.~\eqref{eq:Uud}], vanishes with the electron's. Every chain fermion obeys the same sum rule, and every pole of $G_c$ is a unit-norm combination of them
(Appendix~\ref{app:sumrules}). The operator of a dominant pole is what we call a hidden fermion, and $\tilde q$ the doorway through which
it couples to the electron; when the pole is the dressed $\tilde q$ level itself, with no partner pole in $\Sigma_{\tilde q}$
(Sec.~\ref{sec:halffilling}), we identify the hidden fermion with $q$.

\paragraph{Pole measures.} The dominant low-energy pole, the one with the largest contribution $c_j=R_j/(s_j^2+w_0^2)$ to $\lambda_c$,
has position $s_1$ and residue $R_1$, the dressed counterparts of $\varepsilon_{\tilde q}$ and $V^2$ and of the $\varepsilon_f(\bm k)$
and $V_{\bm k}^2$ of Refs.~\cite{Sakai16PRL,Sakai16PRB}. Its share of the slope, $f_1=\max_jc_j/\lambda_c$ with $\lambda_c=\sum_jc_j$,
asks without an operator basis whether one pole
carries the low-energy self-energy: near 1 it does, as in a two-component description \cite{Sakai16PRL,Sakai16PRB}; small, the
self-energy is spread. The content of a pole in a set of fields is the squared norm of the projection of $\hat\Psi_j$ onto
their span; for $\mathrm{span}\{e,d\}=\mathrm{span}\{c,\tilde q\}$ it is $w_j$. Appendix~\ref{app:nbfields} lists every set we tested.
The same projection of any operator onto $\{e,d\}$ gives its on-site fraction. Table~\ref{tab:notation} in Appendix~\ref{app:notation}
lists the symbols and measures.

\begin{table*}[t]
\centering\small
\begin{tabular}{lcccccc}
\toprule
 & $x$ & $n=2$ & 3 & 4 & 5 & 6\\
\midrule
half filling, $U\ge8t$ (8 runs) & 0 & 0.04--0.54 & 1.9--4.2 & 0.08--0.88 & 5--27 & 0.07--0.82\\
doped, $U=8$--$12t$ (21 runs) & $\tfrac1{16}$--$\tfrac38$ & 3.9--16 & 1.1--4.4 & 3.2--10 & 3.7--25 & 4.1--17\\
\bottomrule
\end{tabular}
\caption{Krylov levels: range over runs of the median over $\bm k$ of $\lambda^{(n)}/\lambda_c$ ($w_0=0.3t$), from the exact continued
fraction of $G_c$. A run is one cluster, boundary condition, $t'$ and $U$; $t'=0$ and $-0.3t$ give overlapping ranges. The doped row
leaves out the periodic $4\times4$ run at $x=1/8$, $t'=-0.3t$ ($38$ at $n=2$; see Fig.~\ref{fig:closure}). At half filling the even levels close and the odd ones reopen, as for a gapped two-peak spectrum, since a pole of $\Sigma^{(n)}$ at $s$ fixes $\Sigma^{(n+1)}(s)=s-a_n$, so at particle--hole symmetry ($a_n=0$) a pole at $\mu$ gives a zero at the next level; the small $n=2$ value means the Mott pole sits mainly on $\tilde q$. On doping
no level up to $n=6$, which already spans the cluster, absorbs the low-energy self-energy. $n=2$ is the $\{e,d\}$ projection; the full
rank-one remainder is larger than the band-projected value of Fig.~\ref{fig:closure}, which carries the factor $|v_{\tilde q}|^2$
(Sec.~\ref{sec:measures}).}
\label{tab:ladder}
\end{table*}

\subsection{Clusters and spectra}
\label{sec:numerics}

We use two 16-site clusters ($4\times4$ and a sheared one), an 18-site and a 20-site cluster, with periodic, antiperiodic or twisted
boundary conditions, at $U=8t$ (other values for the $U$ dependence, Appendix~\ref{app:numerics}), $t'=0$ and $-0.3t$, and hole doping up to $x=3/8$. For every momentum we compute the removal and
addition spectra by Lanczos on GPUs in double precision, 200 steps per side \cite{GaglianoBalseiro87,Dagotto94}; energies are measured
from $\mu=[E_0(N_e+1)-E_0(N_e-1)]/2$. The runs apply only $H$. The coefficients of Eq.~\eqref{eq:cf}, the self-energies and the
projections are then read off from the converged spectra. Representative antinodal poles converge by 20 steps, and pole counts over
twist grids by 100.
We distinguish three kinds of convergence. The spectra, and with them $\Sigma_c$ and $\Sigma_{\tilde q}$, are converged on each
cluster and involve no truncation of the chain; the operator content of a pole converges with the size of the field basis; and a
truncation of the chain that drops the remainder $\Sigma^{(n)}$ converges at half filling but fails on doping. The algorithms, their
convergence, and the clusters and parameters of each result are given in Appendix~\ref{app:numerics}.
\section{Results}
\label{sec:results}

\subsection{Half filling: the on-site \texorpdfstring{$q$}{q} behind the Mott gap}
\label{sec:halffilling}

\begin{figure}[t]
\centering
\includegraphics[width=\linewidth]{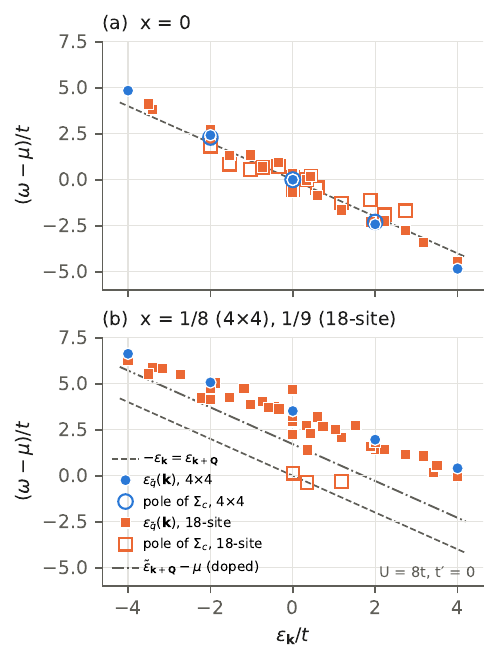}
\caption{Doorway level $\varepsilon_{\tilde q}(\bm k)=a_1(\bm k)$ (filled) and the dominant low-energy pole of $\Sigma_c$ where
$f_1\ge0.5$ (open) against $\varepsilon_{\bm k}=-2t(\cos k_x+\cos k_y)$ at every cluster momentum, $U=8t$, $t'=0$, on the periodic $4\times4$ cluster
(where $\varepsilon_{\bm k}$ takes only the values $0$, $\pm2t$ and $\pm4t$; $0$ at both the node and the antinode) and the 18-site cluster [boundary conditions $(+,-)$
and $(-,+)$ at $x=0$, all four at $x=1/9$]. (a) Half filling; (b) $x=1/8$ ($4\times4$; no pole reaches $f_1=0.5$) and $1/9$ (18-site).
Dashed: the static fold $\varepsilon_{\bm k+\bm Q}=-\varepsilon_{\bm k}$, $\bm Q=(\pi,\pi)$;
dash-dotted: the doped fold $\tilde\varepsilon_{\bm k+\bm Q}$, with the Hartree shift $U\langle n_{i\nb}\rangle-\mu$ averaged over the
runs ($1.71t$). Filled points at equal $\varepsilon_{\bm k}$ differ only on the 18-site cluster, whose shear and twisted boundary
conditions make $a_1(\bm k)$ anisotropic; on the $4\times4$ cluster $a_1$ depends on $\bm k$ only through $\varepsilon_{\bm k}$.}
\label{fig:epsq}
\end{figure}

\begin{figure*}[t]
\centering
\includegraphics[width=0.8\textwidth]{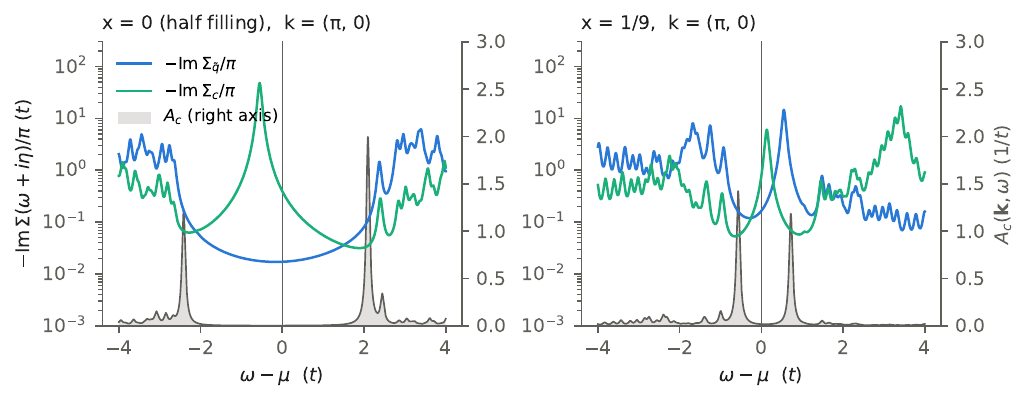}
\caption{Self-energies and electron spectral function at $\bm k=(\pi,0)$, 18-site cluster, $U=8t$, $t'=0$, boundary condition $(+,-)$, $\eta=0.05t$:
$-\mathrm{Im}\,\Sigma_{\tilde q}/\pi$ of the doorway (blue) and $-\mathrm{Im}\,\Sigma_c/\pi$ of the electron (green); $\Sigma_{\tilde q}$ is the remainder of the continued fraction in Eq.~\eqref{eq:twocomp}. Shaded (right axis):
the electron spectral function $A_c(\bm k,\omega)$ at the same momentum. Left: half filling; the Mott pole of $\Sigma_c$ ($\approx-0.55t$), inside the Mott gap of $A_c(\bm k,\omega)$, is absent from $\Sigma_{\tilde q}$. Right:
$x=1/9$; the pseudogap pole of $\Sigma_c$ near $\mu$ ($\approx+0.13t$), where $A_c(\bm k,\omega)$ is suppressed between peaks at $-0.57t$ and
$+0.72t$, has a partner in $\Sigma_{\tilde q}$ at $\approx+0.55t$: the $\tilde q$ pole that produces it through
Eq.~\eqref{eq:twocomp}, with $\Sigma_c$ vanishing at its energy.}
\label{fig:sigma}
\end{figure*}

\begin{figure}[t]
\centering
\includegraphics[width=\linewidth]{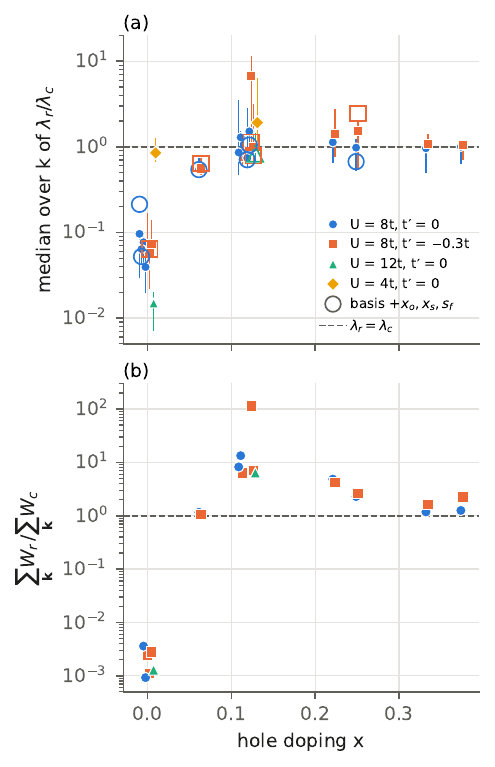}
\caption{The on-site test by doping. Each symbol is one run: one cluster ($4\times4$, sheared or 18-site), boundary condition, $t'$
and $U$ (28 runs), spread about its doping. (a) Median over $\bm k$ of $\lambda_r/\lambda_c$ ($w_0=0.3t$) for $\{e,d\}$ (filled; bars:
interquartile range over $\bm k$) and for $\{e,d,x_o,x_s,s_f\}$ (rings, 16-site runs), which adds the $s$-wave neighbor composites of
Appendix~\ref{app:nbfields}. Values $\ll1$ mean the basis absorbs the low-energy self-energy. The measure is not variational ($\lambda_r$
is taken on the band nearest $E_F$, which changes with the basis), so adding composites can raise the ratio. The outlier, the periodic $4\times4$
cluster at $x=1/8$, $t'=-0.3t$, has a large closed-shell gap, which puts a $\Sigma_r$ pole at $|s|\approx0.05t$ inside it. (b) Low-energy weight of
the $\{e,d\}$ residual relative to the electron, $\sum_{\bm k}W_r/\sum_{\bm k}W_c$ at $\Lambda=0.5t$; $U\ge8t$, runs that store every
momentum. At $t'=0$ and $x\ge2/9$ the electron itself has little weight near $\mu$ ($\sum_{\bm k}W_c=0.05$--$0.1$, against 12--44 at $x=0$),
so the ratios there compare small weights. Dashed: ratio 1, no absorption.}
\label{fig:closure}
\end{figure}

At $x=0$ and $U\ge8t$, $\Sigma_c$ has a pole at every momentum, inside the Mott gap and dispersing with $\bm k$
(Fig.~\ref{fig:epsq}a); it is strongest near the noninteracting Fermi surface (Fig.~\ref{fig:sigma}, left: $\omega\approx-0.55t$ at
$(\pi,0)$ on the 18-site cluster). $\Sigma_{\tilde q}$ has no such pole: its spectral function is smooth across the gap, down to the broadening tail near $\mu$. On
every cluster the residual beyond $\{e,d\}$ has 1--10\% of the low-energy slope of $\Sigma_c$ ($\lambda_r/\lambda_c$, median over $\bm k$; $1.5\%$ at $U=12t$; Fig.~\ref{fig:closure}a), and it carries
0.1--0.4\% of the electron's low-energy weight (Fig.~\ref{fig:closure}b). Dropping $\Sigma_{\tilde q}$ altogether, the static level
alone reproduces $G_c$ near $\mu$ with a relative deviation of 14--42\% (Appendix~\ref{app:checks}): the Mott pole needs the dressing by
$\Sigma_{\tilde q}$, but that dressing has no pole near it, so the Mott pole is the $\tilde q$ level shifted and reweighted, not a new
excitation. One fermionic excitation carries the low-energy self-energy at every momentum, a hidden fermion in the sense of
Refs.~\cite{ZhuZhu13,Sakai16PRL} ($f_1=0.98$--$1.00$ at the hottest momentum, the one with the largest $\lambda_c$, on every cluster).
There the static level $\varepsilon_{\tilde q}=+0.4$--$0.5t$ (16-site clusters, $t'=-0.3t$) lies inside the gap, and the pole carries
44--49\% of $V^2=16t^2$ (median over $\bm k$ 37--39\%). Its operator is therefore not on site: 44--49\% of it is $\tilde q$, and the rest,
nearly all in two-site composites on the $4\times4$ cluster (Sec.~\ref{sec:extended}), is the dressing by $\Sigma_{\tilde q}$. This makes
quantitative, on the lattice at intermediate coupling and at every $\bm k$, the statement that $q$ is exact in the atomic limit
\cite{ImadaSuzuki19}: the Mott pole is the dressed level of $q$; its $\tilde q$ content grows with $U$, from 22\% at $U=6t$ to 63\% at
$12t$ on the sheared cluster at $t'=0$ (Appendix~\ref{app:checks}). At $U=4t$ there is little to absorb: the low-energy self-energy is
weak ($\sum_{\bm k}W_c=0.05$, against 12--44 at $U\ge8t$) and $\{e,d\}$ leaves it in place (median 0.85). The on-site pair captures the
Mott pole, not weak-coupling scattering.

\paragraph{The Mott hidden fermion $q$ disperses.} At half filling $\varepsilon_{\tilde q}(\bm k)$ is an inverted tight-binding band,
$\approx-(1.1$--$1.2)\,\varepsilon_{\bm k}$ at $U=8$--$12t$, close to $\varepsilon_{\bm k+\bm Q}$ with $\bm Q=(\pi,\pi)$ and carried by the spin term of
Eq.~\eqref{eq:epsqS} (Appendix~\ref{app:epsq} and Fig.~\ref{fig:epsq}); the Mott pole follows it, pulled toward $\mu$ by
$\Sigma_{\tilde q}$ (by up to $0.13t$ on the $4\times4$ cluster and $1.2t$ on the 18-site cluster). The zeros of $G_c$, which sit at this pole, therefore form a band that disperses with $\bm k$, as
Ref.~\cite{Wagner23} found for the zeros of Mott insulators; here it is the dressed level of $\tilde q$. The Mott self-energy $\Sigma_c\approx V^2/[\omega-\varepsilon_{\tilde q}(\bm k)]$ thus has the momentum structure of
the spin-density-wave form $\Delta^2/(\omega-\varepsilon_{\bm k+\bm Q})$ without long-range order, not the momentum-independent atomic
form; exact diagonalization of a strong-coupling model on 18 and 20 sites also found bands of strongly dispersing self-energy poles
\cite{Eder11}; the next link continues the fold (Appendix~\ref{app:epsq}). On doping the band shifts up to a center at $+3.0$--$3.7t$ and flattens,
and the dominant low-energy poles of $\Sigma_c$ lie near $\mu$, 2--5$t$ below the $\tilde q$ band (Sec.~\ref{sec:pole}).

\subsection{Finite doping: \texorpdfstring{$\tilde q$}{q\textasciitilde} remains the doorway but is no longer the hidden fermion}
\label{sec:doping}

At any doping the electron hybridizes only with $\tilde q$ (Sec.~\ref{sec:doorway}); the question is whether $\Sigma_{\tilde q}$ stays
small.
It does not (Fig.~\ref{fig:closure}): from $x=1/9$ on, $\{e,d\}$ absorbs little or none of the low-energy self-energy (median
$\lambda_r/\lambda_c=0.74$--$1.5$ at $U=8t$, against $0.54$--$0.56$ with one hole), and the residual has more low-energy weight than
the electron (Fig.~\ref{fig:closure}b): the two static bands of the frame do not contain the narrow coherent band of the doped Mott
insulator, which the residual must then generate with a pole near $\mu$ \cite{Avella14}. The low-energy self-energy itself persists up
to $x=1/3$ at $t'=-0.3t$ ($\sum_{\bm k}W_c=1.7$--$2.4$ within $0.5t$ of $\mu$, against 12--44 at $x=0$) and is largely gone from
$x=2/9$ on at $t'=0$ (0.05--0.1). Increasing $U$ does not help (median $1.03$ at $U=12t$, $x=1/8$): $J=4t^2/U$ shrinks while the
Hubbard-band scale grows, so the residual is spin physics on the scale $J$, which the on-site pair cannot represent. Neither the $s$-wave nearest-neighbor composites $x_o$, $x_s$, $s_f$ of the composite operator method \cite{Avella14} and
the dark fermion \cite{ImadaSuzuki19,Ido20} (Appendix~\ref{app:nbfields}) nor any Krylov level up to $n=6$ (Table~\ref{tab:ladder})
restores closure; at the antinode a $(\pi,\pi)$ spin composite does better, and the split electron better still
(Sec.~\ref{sec:extended}).

\paragraph{Behind the doorway.} Whatever the on-site projection misses enters through $\Sigma_{\tilde q}$, the second link of the chain,
generated by the fluctuating part $\xi_2$ of the assisted hopping of $\tilde q$ (Sec.~\ref{sec:K3}). Splitting $\xi_2$ into the three terms of Eq.~\eqref{eq:hk} divides
$\Sigma_{\tilde q}$ by channel: on the twisted $4\times4$ cluster ($t'=-0.3t$), at every doping from $x=1/16$ to $3/8$, the spin term carries
75--82\% of its weight (83--89\% within $1.5t$ of $\mu$), the charge term 5--16\% and the pair term the rest (each term's share is its
projection on $\xi_2$, so the shares add to one).

The two self-energies are tied pole by pole: by Eq.~\eqref{eq:twocomp}, $\Sigma_c$ vanishes at every pole of $\Sigma_{\tilde q}$ and has a
pole where $\omega-\varepsilon_{\tilde q}-\mathrm{Re}\,\Sigma_{\tilde q}(\omega)=0$. Once doping has moved $\varepsilon_{\tilde q}$ several
$t$ above $\mu$, a low-energy pole of $\Sigma_c$ needs a large negative $\mathrm{Re}\,\Sigma_{\tilde q}$, which on our clusters a strong pole
of $\Sigma_{\tilde q}$ just above it supplies (Fig.~\ref{fig:sigma}; on the Fermi surface at every doping, Fig.~\ref{fig:sigq} in
Appendix~\ref{app:robust}): on the twisted $4\times4$ cluster at $x\ge1/8$, 93 of the 103 poles of
$\Sigma_c$ within $0.5t$ of $\mu$ with residue $\ge0.1t^2$ have more $\Sigma_{\tilde q}$ weight within $0.6t$ above them than below. With one
hole ($\varepsilon_{\tilde q}$ only 1--$2.5t$ above) the rule fails: the low-energy pole is closer to the dressed $\tilde q$ level of half
filling, and $\{e,d\}$ still absorbs about half of the low-energy self-energy. Away from these poles $\mathrm{Im}\,\Sigma_c$ is $\mathrm{Im}\,\Sigma_{\tilde q}$ reduced by the factor
$V^2/|\omega-\varepsilon_{\tilde q}-\Sigma_{\tilde q}|^2$.

\subsection{The pseudogap pole}
\label{sec:pole}

\begin{figure*}[t]
\centering
\includegraphics[width=0.67\textwidth]{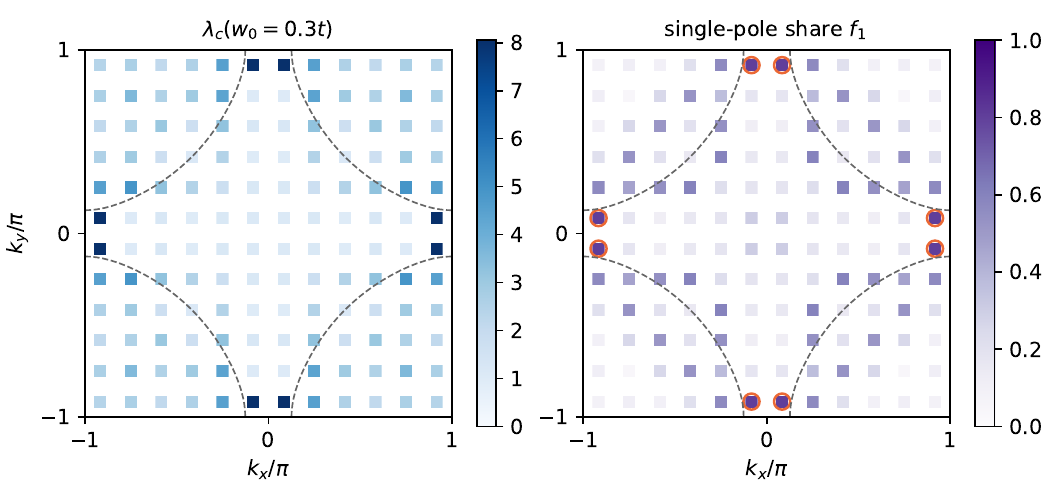}
\caption{Doped self-energy on the twisted $4\times4$ cluster, $x=1/8$, $U=8t$, $t'=-0.3t$, nine twists ($3\times3$ grid, three
symmetry classes; raw momenta). Left: low-energy slope $\lambda_c(w_0=0.3t)$. Right: single-pole share $f_1=\max_jc_j/\lambda_c$, the
largest of the pole contributions $c_j=R_j/(s_j^2+w_0^2)$ to $\lambda_c=\sum_jc_j$ over their sum (1 for a single pole); circles mark momenta
with a dominant pole near $\mu$ ($f_1\ge0.6$, $|s_1|<0.5t$, $\lambda_c\ge3$). Dashed: $U=0$ Fermi surface.}
\label{fig:pole}
\end{figure*}

\begin{figure*}[t]
\centering
\includegraphics[width=\textwidth]{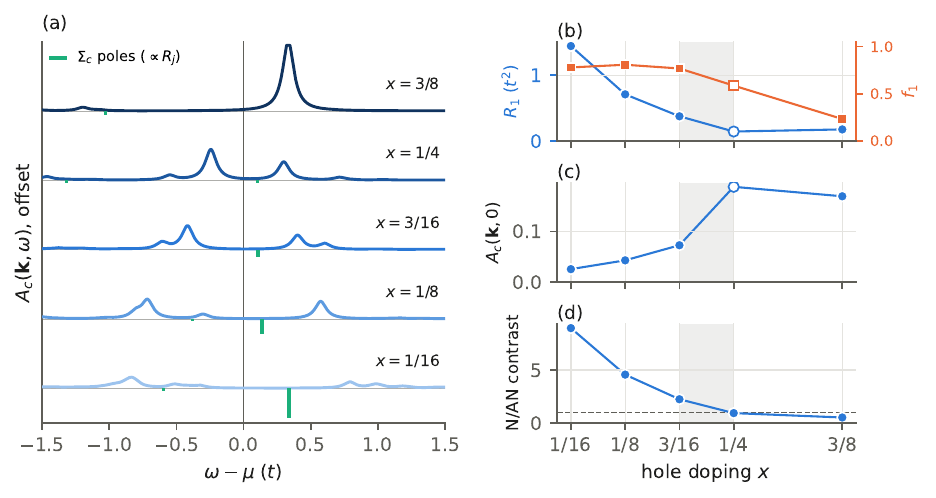}
\caption{Antinodal pseudogap versus hole doping, twisted $4\times4$ cluster, $U=8t$, $t'=-0.3t$. (a) $A_c(\bm k,\omega)$ at
$\bm k=(0.08,-0.92)\pi$ on the $(\tfrac13,\tfrac13)$ twist (broadening $0.05t$), offset by doping; ticks: poles of $\Sigma_c$ within $1.5t$
of $\mu$ with residue $\ge0.1t^2$, length proportional to the residue. (b) Residue $R_1$ (circles, left axis) and single-pole share $f_1$
(squares, right axis) of the dominant low-energy pole of $\Sigma_c$ there ($\lambda_c=9.0$, $8.1$, $4.8$, $2.4$, $0.7$ from $x=1/16$ to
$3/8$). (c)
$A_c(\bm k,0)$ there (broadening $0.1t$). Open symbols in (b) and (c): many-body gap $0.019t$ at $x=1/4$, just below the $0.02t$
cutoff. (d)
Node-to-antinode contrast of $A_c(\bm k,0)$ near the $U=0$ Fermi surface (antinodal $0$--$15^\circ$, nodal $30$--$45^\circ$ about
$\Gamma$), over all twists with a many-body gap $\ge0.02t$ (with the excluded twist, 1.0 at $x=1/4$). Dashed: no contrast. Shading:
$3/16<x<1/4$.}
\label{fig:dopk}
\end{figure*}

On doping the single-pole share $f_1$, which asks without an operator basis whether one fermionic excitation carries the low-energy
self-energy, picks out the antinode. On the twisted $4\times4$ cluster at $x=1/8$, $t'=-0.3t$ (Fig.~\ref{fig:pole}), which
has the square symmetry, contains $(\pi,\pi)$ and has a many-body gap of $0.04$--$0.11t$ in all three twist classes, one pole near the Fermi
level ($s_1=+0.14t$, $R_1=0.71t^2$) carries $f_1=0.81$ of $\lambda_c=8.05$ at the eight momenta $(\pm0.08,\pm0.92)\pi$ and
$(\pm0.92,\pm0.08)\pi$ beside the antinodes. The sheared and 18-site ($x=1/9$) clusters, which lack $(\pi,\pi)$ and the square symmetry, show the same pole
($f_1=0.71$--$0.91$ at 8 of 9 twists and $0.65$--$0.88$ in 4 of 7 runs over boundary condition and $t'$). At $t'=0$ the strongest self-energy of the
$4\times4$ cluster ($\lambda_c=5.6$, $f_1=0.74$) lies instead at $(0.45,0.60)\pi$, near the antiferromagnetic zone boundary where the pole of
Ref.~\cite{YRZ06} sits, while one 18-site boundary condition shows the antinodal pole already at $t'=0$ (Fig.~\ref{fig:sigma}, right); we state results for $t'=-0.3t$, where Ref.~\cite{Pelz26a} finds an antinodal pole near the Fermi level.

The pole suppresses the electron's Fermi-level weight: near the $U=0$ Fermi surface the node-to-antinode contrast of $A_c(\bm k,0)$ is 4.6
(broadening $0.1t$), against 1.8 at $t'=0$ and 1.9 on the sheared cluster, which suppresses only one antinode. At $t'=0$ the van
Hove doping of the $U=0$ band is $x=0$, so every doped $U=0$ Fermi surface there is closed around $\Gamma$; at $t'=-0.3t$ that
happens only above $x\simeq0.27$ (see below). We take this contrast, driven by the antinodal
pole, as the mark of the pseudogap regime of our clusters; cluster dynamical mean-field calculations find a pseudogap at the same parameters
\cite{Pelz26a,Pelz26b}.

With doping the contrast falls from 8.9 with one hole to 2.2 at $x=3/16$ and is gone at $x=1/4$ (Fig.~\ref{fig:dopk}d). At the antinode
(Fig.~\ref{fig:dopk}a--c) the pole stays near the Fermi level but loses residue, the gap edges move in and $A_c(\bm k,0)$ rises about sevenfold;
at $x=1/4$ the strongest pole lies $25^\circ$ away along the Fermi surface. The suppression thus ends between $x=3/16$ and $1/4$, a crossover on these clusters rather than a located critical point,
above $p^*\simeq0.14$ of Refs.~\cite{Pelz26a,Pelz26b}, close to $p^*\approx0.19$--$0.23$ in the
cuprates \cite{ProustTaillefer19,Badoux16}, and below the van Hove doping of the $U=0$ band ($x\simeq0.27$), as cluster calculations also
find \cite{Wu18}. The loss tracks the antinodal states more than the doorway level. On the twisted $4\times4$ cluster at fixed $x=1/4$, changing $t'$ from $-0.2t$ to $-0.3t$ and $-0.4t$ moves the van Hove doping from
$0.17$ to $0.27$ and $0.42$, while the median $\varepsilon_{\tilde q}$ moves only from $5.6t$ to $6.0t$. For this scan we take
$\varphi$, the partner of $\tilde q$ from which the pseudogap pole descends (Sec.~\ref{sec:repulsion}), at each momentum as the
largest-residue pole of $\Sigma_{\tilde q}$ in $0<\omega\le1.5t$. On the four twists that pass the gap cut at all three values of $t'$,
7, 6 and 30 of the 64 momenta have a strong $\varphi$ ($g^2\ge0.7t^2$, with $g^2$ its residue), and 2, 2 and 27 of these lie below the
electron--spin-excitation threshold (Sec.~\ref{sec:repulsion}; Appendix~\ref{app:numerics} gives the statistics over all twists). At the 24 of these
momenta that acquire a strong $\varphi$ as $t'$ goes from $-0.3t$ to $-0.4t$, the selected $\varphi$ lies lower in every case, by a
median $0.87t$, while the doorway level and the threshold rise by medians of $0.29t$ and $0.07t$; at 21 of them $\varphi$ moves from
above the threshold to below it. These results favor stronger binding of the partner over a shift of the doorway level. The largest change, between $t'=-0.3t$ and $-0.4t$, occurs with $x$ below the van Hove doping in both
cases, so these clusters do not tie it to the van Hove crossing. With only two dopings per cluster bracketing the end of the suppression ($x=3/16$ and $1/4$), a single doping
in the $t'$ scan, and $t'$ also changing the frustration and the spin spectrum, we cannot tell a transition from a crossover. Our clusters are at zero temperature and probe the short-range-correlated state; the infinite system may order at these
parameters, for example into the stripes found on larger lattices~\cite{Qin22}, whose spin period of eight or more lattice spacings
does not fit on our clusters.

The static $\tilde q$ level at the doped antinode lies in the upper Hubbard band ($\varepsilon_{\tilde q}=+3.5t$ on the $4\times4$ cluster and $+2.9t$ on the 18-site cluster), and the pole
carries only 4--7\% of $V^2\approx15.8t^2$, against 40--43\% at the antinode at half filling: it is a small fragment of $\tilde q$ split off by
$\Sigma_{\tilde q}$ [Eq.~\eqref{eq:twocomp}]. The pole fitted in Refs.~\cite{Sakai16PRL,Sakai16PRB} thus couples to their candidate
$\tilde f=\tilde q$ but is not $\tilde q$. Its effective hybridization $V_h=\sqrt{R_1}=0.8$--$1.0t$, against $V=4t$, is of the order
of the one fitted at the antinode in Ref.~\cite{Sakai16PRB} (about $0.5$--$0.9t$ for $n=0.875$--$0.95$, $U=8t$, $t'=-0.2t$; their
Fig.~11): the fit measures the fragment, while the microscopic coupling stays $V$.

\subsection{The extended hidden fermion behind the pseudogap}
\label{sec:extended}

\begin{figure}[!tb]
\centering
\includegraphics[width=\linewidth]{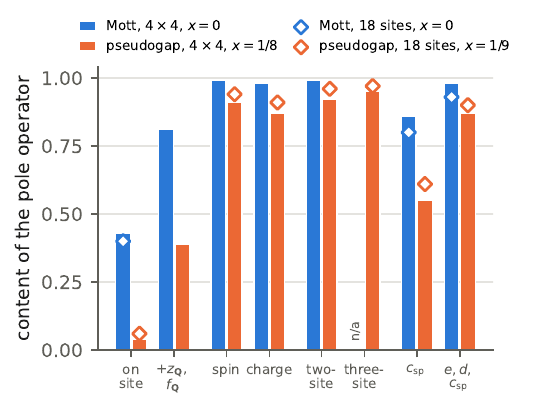}
\caption{Operator content of the dominant low-energy pole of $\Sigma_c$ near the antinode, $U=8t$: the Mott pole at half filling (blue)
and the pseudogap pole on doping (orange). Bars: twisted $4\times4$ cluster, twist $(\tfrac13,\tfrac13)$, $t'=-0.3t$,
$\bm k=(0.08,-0.92)\pi$. Diamonds: 18-site cluster, $(+,-)$, $\bm k=(\pi,0)$, $t'=-0.3t$ at $x=0$ and $t'=0$ at $x=1/9$. From left:
content of the normalized pole operator in $\mathrm{span}\{e,d\}$ ($=R_1/V^2$); with $z_{\bm Q},f_{\bm Q}$ added; with all two-site
spin composites; with all two-site charge composites instead; with all two-site composites; with the three-site composites $[O,H]$ as
well; in the split electron $c_{\rm sp}$; and in $\mathrm{span}\{e,d,c_{\rm sp}\}$. The spin and charge bars are alternatives, the other
composite bars nested. Values of Table~\ref{tab:content}; n/a: not computed (the two-site content is already 0.99), and the 18-site
cluster lacks $\bm Q$ and, at half filling, the composite projections.}
\label{fig:content}
\end{figure}

\paragraph{Spin-fluctuation composites.} The pole is not in $\mathrm{span}\{e,d\}$. We add the electron dressed by the spin or charge
fluctuation of momentum $\bm q$ on all other sites,
\begin{equation}
\begin{gathered}
z_{\bm q,j\sigma}=2\sigma\,c_{j\sigma}\sum_{\bm d\ne0}w_{\bm d}S^z_{j+\bm d},\qquad
f_{\bm q,j\sigma}=\sum_{\bm d\ne0}w_{\bm d}\,c_{j\nb}S^{\mp}_{j+\bm d},\\
r_{\bm q,j\sigma}=c_{j\sigma}\sum_{\bm d\ne0}w_{\bm d}(n_{j+\bm d}-1),
\end{gathered}
\label{eq:pfields}
\end{equation}
with $w_{\bm d}=\cos(\bm q\cdot\bm d)$ averaged over the star of $\bm q$; $z_{\bm q}$ and $f_{\bm q}$ together span the spin-rotation
covariant composite $\sum_{\bm d}w_{\bm d}(\bm\sigma\cdot\bm S_{j+\bm d})c_j$, whose nearest-neighbor part lies in $x_o$, $x_s$, $s_f$
(Appendix~\ref{app:nbfields}). At $\bm q=\bm Q$ on the $4\times4$ cluster and at its two nearest momenta on the sheared cluster
(Table~\ref{tab:pQ}), the charge composite $r_{\bm Q}$ has no effect, while $z_{\bm Q}$ and $f_{\bm Q}$ together lower $\lambda_r/\lambda_c$
at the antinode to $0.08$--$0.12$, the half-filling level of $\{e,d\}$; only the covariant pair works on both clusters (the sheared ground
state is the $M=0$ member of a spin triplet), and the stronger the pole, the more it absorbs, through its overlap with the split electron (end of this section). Away from the antinode it does not close the
projection (median over $\bm k$ from $0.90$ to $0.63$ on the $4\times4$ cluster, no gain on the sheared cluster).

\begin{table}[t]
\centering\small
\begin{tabular}{lcccccc}
\toprule
cluster, $t'/t$ & $\lambda_c$ & $\{e,d\}$ & $+r_{\bm Q}$ & $+z_{\bm Q}$ & $+f_{\bm Q}$ & $+z_{\bm Q},f_{\bm Q}$\\
\midrule
$4\times4$, $0^{\ast}$ & 2.1 & 0.75 & 0.75 & 0.94 & 0.44 & 0.35\\
$4\times4$, $-0.3$ & 8.1 & 0.53 & 0.53 & 0.23 & 0.15 & 0.12\\
sheared, $-0.3^{\ast}$ & 12.4 & 0.40 & 0.41 & 0.12 & 0.77 & 0.08\\
\bottomrule
\end{tabular}
\caption{Spin and charge composites at $(\pi,\pi)$, Eq.~\eqref{eq:pfields}: $\lambda_r/\lambda_c$ ($w_0=0.3t$, band nearest $\mu$) at the
antinode, $x=1/8$, $U=8t$. $4\times4$: $(\tfrac13,\tfrac13)$ twist, $\bm k=(0.08,-0.92)\pi$, $\bm q=\bm Q$. Sheared: boundary
condition $(-,+)$, $\bm k=(0,\pi)$, $\bm q=(\pm\tfrac34,1)\pi$; the nearest-neighbor basis $\{e,d,x_o,x_s,s_f\}$ gives $0.16$. With the split electron instead,
$\{e,d,c_{\rm sp}\}$ gives $0.06$ in the $4\times4$, $t'=-0.3t$ row and $0.03$ in the sheared row
(Sec.~\ref{sec:extended}).
$^\ast$Many-body gap below the $0.02t$ cutoff of Appendix~\ref{app:numerics}: $0.019t$ ($4\times4$, shown for comparison) and
$0.013t$ (sheared).}
\label{tab:pQ}
\end{table}

\paragraph{Operator content.} We project the pole operator $\Psi_j$ (Appendix~\ref{app:numerics})
onto all two-site composites (Appendix~\ref{app:nbfields} lists every field set we tested), the electron
times the density, spin or pair operator of one other site ($c_{j\sigma}n_{j+\bm d,\sigma'}$,
$c_{j\nb}S^{\mp}_{j+\bm d}$, $c^\dagger_{j+\bm d,\nb}c_{j\uparrow}c_{j\downarrow}$) at every offset $\bm d$, a set that contains
$\mathcal K_3$ and the composites of Eq.~\eqref{eq:pfields} at every $\bm q$. At $x=1/8$ on the $4\times4$ cluster
($t'=0$ and $-0.3t$; Fig.~\ref{fig:content}; Table~\ref{tab:content} in Appendix~\ref{app:nbfields}) the antinodal pole is only
2--4.5\% on site but 89--92\% in the two-site composites and 92--95\% with the three-site composites $[O,H]$ (95\% and 97\% for the
strong antinodal poles, $4\times4$ at $t'=-0.3t$ and 18 sites at $x=1/9$). The spin and charge channels overlap on this pole (charge
alone 79--87\%), so the content does not single out the spin channel; the channel split of the second link does, the spin term carrying
75--82\% of the weight of $\Sigma_{\tilde q}$ (Sec.~\ref{sec:doping}), and Table~\ref{tab:pQ} points the same way, through the split
electron (below). Every other pole with $f_1>0.5$ is as compact (80--100\% in the two-site and 88--100\% with the three-site
composites), with one exception (Sec.~\ref{sec:spread}), but the same composites hold only 46\% and 53\% (medians) of the 28 weak poles
with $f_1<0.4$: the compactness belongs to the strong poles, not to the size of the basis.

The two-site set contains one global operator, $S^-_{\rm tot}c_{\bm k\downarrow}$. In a singlet ground state
$c^-_{\bm k\uparrow}\equiv-S^-_{\rm tot}c_{\bm k\downarrow}$ acts as $c_{\bm k\uparrow}$ on $|\psi_0\rangle$ while its adjoint annihilates
$|\psi_0\rangle$: it is the removal part of the electron, and $c^+_{\bm k}=c_{\bm k}-c^-_{\bm k}$ the addition part. Their combination
orthogonal to the electron is the split electron,
\begin{equation}
c_{{\rm sp},\bm k\sigma}\propto(1-n_{\bm k})\,c^-_{\bm k\sigma}-n_{\bm k}\,c^+_{\bm k\sigma},\qquad n_{\bm k}=\langle c^\dagger_{\bm k\sigma}c_{\bm k\sigma}\rangle,
\label{eq:qsplit}
\end{equation}
which tends to $-\tilde q_{\bm k\sigma}$ in the atomic limit at half filling and equals $\Psi_j$ exactly when $G_c$ has one pole on each
side of $\mu$. For any ground state, singlet or not, we construct the removal and addition parts directly from their
Lehmann images, $(c_{\bm k}|\psi_0\rangle,0)$ and $(0,c^\dagger_{\bm k}|\psi_0\rangle)$ (Appendix~\ref{app:numerics}); the singlet is
needed only to identify $c^-$ with an operator of the two-site set. With $G_c=G_-+G_+$, its content in a pole is
\begin{equation}
w_{\rm sp}=\frac{G_-(\bm k,s_j)^2}{n_{\bm k}(1-n_{\bm k})\,|\partial_zG_c(\bm k,s_j)|}.
\label{eq:wsplit}
\end{equation}
This content and that of $\mathrm{span}\{e,d,c_{\rm sp}\}$ follow from the removal and addition parts of $G_c$, $G_e$ and $G_d$: they add
no information beyond the spectra but identify the operator kinematically, while the composites characterize its dynamics.

The split electron is the largest component of both hidden fermions: 86\% of the Mott pole and 44--55\% of the antinodal pole at
$x=1/8$ on the $4\times4$ cluster (98\% and 78--87\% with $e$ and $d$, after which $z_{\bm Q}$ and $f_{\bm Q}$ add nothing), and on the
18-site cluster 75--89\% of every half-filling pole with $f_1\ge0.9$ and 44--61\% of the antinodal poles at $x=1/9$
(Table~\ref{tab:content}). It is itself about 80\% on site at half filling and 60\% on doping, and $z_{\bm Q}$, $f_{\bm Q}$ are the largest
resolvable part of its extended piece on the $4\times4$ cluster. Less on-site is not less compact: the doped 18-site poles have
81--97\% of their operator in the two- and three-site composites, even where $c_{\rm sp}$ carries only 41\%, and this content builds up
over all separations (pairs up to two lattice spacings give only 32--61\% with $e$ and $d$): the composites capture the pole because it
carries one particle--hole pair, not because it is short-ranged. How far the extended part reaches we cannot measure: a fifth of
$c_{\rm sp}$ lies beyond two lattice spacings, where the composites cover the whole cluster.

The split electron also carries the low-energy slope. On the twisted $4\times4$ cluster $\{e,d,c_{\rm sp}\}$ lowers $\lambda_r/\lambda_c$
at the antinode to $0.06$, below the $0.12$ of $z_{\bm Q},f_{\bm Q}$, which then add nothing (on the sheared cluster, with
a triplet ground state, to $0.03$ against $0.08$), and to $0.04$--$0.13$ at all eight
computed momenta with $\lambda_c>1.5$ ($x=1/8$ and $1/4$). This closure is kinematic: $\mathrm{span}\{c,c_{\rm sp}\}$ is that of the removal and
addition parts of the electron, and a pole of $\Sigma_c$ near $\mu$, a zero of $G_c$ between removal and addition weight, disappears
once the two are propagated separately. The $(\pi,\pi)$ spin composites of Table~\ref{tab:pQ} act through this overlap: at the antinode they raise the content of $c_{\rm sp}$ in the basis from its on-site 59\% to 75\% (61\% to 79\% on the
sheared cluster), while every other spin or charge star of
Eq.~\eqref{eq:pfields} with $\bm q\ne0$ adds at most 2\% (the $\bm q=0$ stars contain $c_{\rm sp}$ itself). Table~\ref{tab:pQ} thus shows
that the extended part of the split electron carries antiferromagnetic spin correlations, not that the low-energy dynamics is
confined to $(\pi,\pi)$.

\begin{figure*}[t]
\centering
\includegraphics[width=\textwidth]{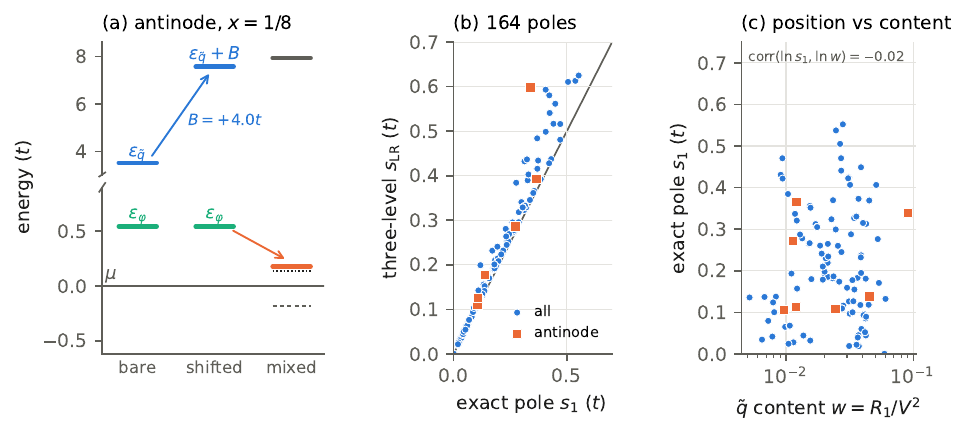}
\caption{The pseudogap pole as a two-level repulsion between $\tilde q$ and the spin-dressed composite $\varphi$. (a) Levels at the doped antinode [twisted $4\times4$ cluster, $(\tfrac13,\tfrac13)$,
$x=1/8$, $U=8t$, $t'=-0.3t$, $\bm k=(0.08,-0.92)\pi$]: the static level $\varepsilon_{\tilde q}$ and the dominant pole $\varepsilon_\varphi$
of $\Sigma_{\tilde q}$ (bare); $\tilde q$ raised by the static rest $B$ of $\Sigma_{\tilde q}$ (shifted); the levels of the $2\times2$
block (mixed), whose lower level is the pole of $\Sigma_c$ (dotted: exact). Without $B$ the lower level falls below $\mu$ (dashed). The
energy axis is broken between $0.9t$ and $3t$. (b) Three-level position against the exact pole for the 164 strong poles of $\Sigma_c$
above $\mu$ with their partner $\varphi$ above them (16- and 18-site clusters, all dopings and $t'$; $U=12$ and $16t$ only on the twisted $4\times4$ cluster at $x=3/16$ and $1/4$); squares: within $0.2\pi$ of the antinode at
$t'=-0.3t$. (c) Position against $\tilde q$ content $w=R_1/V^2$ for the same poles: the content does not follow the position
[$\mathrm{corr}(\ln s_1,\ln w)=-0.02$].}
\label{fig:level}
\end{figure*}

\subsection{Level repulsion from \texorpdfstring{$\tilde q$}{q\textasciitilde} places the pseudogap pole}
\label{sec:repulsion}

The pseudogap fermion arises behind the doorway. At half filling the excitations of the second link, an electron dressed
by a spin fluctuation, cost the Mott gap with the electron, and the static level $\varepsilon_{\tilde q}(\bm k)$ sets the Mott pole;
the rest of $\Sigma_{\tilde q}$ only shifts and reweights it. On doping the electron has low-energy states, and the hybridization of
$\tilde q$ with the electron dressed by spin fluctuations puts into $\Sigma_{\tilde q}$ a pole near $\mu$, from which, through
Eq.~\eqref{eq:twocomp}, the antinodal pole of $\Sigma_c$ descends, just below it (Fig.~\ref{fig:level}). It is not the static fold of an
ordered state: $r_{\bm Q}$ plays no role, and at $t'=0$ the band of $\tilde q$ lies on average $1.3$--$1.8t$ above the folded band at
$\varepsilon_{\bm k}=0$ (Fig.~\ref{fig:epsq}b).

\paragraph{Level repulsion.} At the doped antinode $\Sigma_{\tilde q}$ has one dominant pole, at $\varepsilon_\varphi=+0.54t$ with
residue $g^2=2.7t^2$ ($4\times4$, $x=1/8$), which carries 87\% of the weight of $\Sigma_{\tilde q}$ within $1.5t$ above $\mu$ (95\% for
the pole at $+0.55t$ on the 18-site cluster at $x=1/9$, $t'=0$). Its operator $\varphi$ is defined for $\Sigma_{\tilde q}$ as $\Psi_j$ is
for $\Sigma_c$ (Sec.~\ref{sec:measures}): the eigenoperator, at $\varepsilon_\varphi$, of the dynamics behind the doorway, with $c$ and
$\tilde q$ projected out; $g^2=b_1^2|(\varphi|\xi_2)|^2$ for normalized $\varphi$. The other poles of $\Sigma_{\tilde q}$ lie
farther from $\mu$, the nearest with appreciable weight $1$--$2t$ below it, and near $\mu$ they act as a static shift $B$ of the
$\tilde q$ level, $\mathrm{Re}\,\Sigma_{\tilde q}$ at $\mu$ without the $\varphi$ pole. Keeping
\begin{equation}
\Sigma_{\tilde q}(\bm k,z)\simeq B+\frac{g^2}{z-\varepsilon_\varphi}
\end{equation}
in Eq.~\eqref{eq:twocomp} leaves a three-level problem for $c$, $\tilde q$ and $\varphi$, whose low-energy pole of $\Sigma_c$ is the lower
level of the $\tilde q$--$\varphi$ block. For $\Delta=\varepsilon_{\tilde q}+B-\varepsilon_\varphi\gg g$ its position $s$ and $\tilde q$ content
$w=R_1/V^2$ are
\begin{equation}
s\simeq\varepsilon_\varphi-\frac{g^2}{\Delta},\qquad w\simeq\frac{g^2}{\Delta^2},
\label{eq:lr}
\end{equation}
and near $\mu$ the electron sees a single pole,
\begin{equation}
\Sigma_c(\bm k,z)\simeq\Sigma_c^{\rm bg}+\frac{V^2w}{z-s},
\label{eq:yrz}
\end{equation}
the single-pole form of the pseudogap ansatz of Ref.~\cite{YRZ06}, with a Green's function zero at $z=s$; there the pole is placed
at $-\xi_0(\bm k)$, on the antiferromagnetic zone boundary, while here $s$ and the residue $V^2w\simeq V^2g^2/\Delta^2$ follow from the chain.
At the antinode the $\tilde q$ level, $\varepsilon_{\tilde q}=3.53t$, is raised by $B=+4.0t$ to $7.6t$, so $\Delta=7.0t$, and the
$2\times2$ block gives $s=+0.18t$ and $w=0.047$, against the exact $+0.14t$ and $0.045$ ($+0.16t$ and 0.064 against $+0.13t$ and 0.060
on the 18-site cluster). Without $B$ the lower level lies below $\mu$, at $-0.18t$; $B$ comes mostly from poles of $\Sigma_{\tilde q}$
within $2t$ below $\mu$, which appear on doping (Appendix~\ref{app:checks}).
In terms of the doorway chain $T'$ the isolated level has moved behind the doorway: the $\tilde q$ content of a pole of $\Sigma_c$
obeys the rule that fixes $Z_c$ at a pole of $G_c$ [Eq.~\eqref{eq:Zh}], $w^{-1}=1+\sum_\alpha g_\alpha^2/(s-\varepsilon_\alpha)^2$,
and here the $\varphi$ term alone is 16 of $w^{-1}=22$, so the isolated level near $\mu$ is $\varphi$, whereas
at half filling no pole of $\Sigma_{\tilde q}$ lies near the Mott zero and $\tilde q$ itself holds $w=0.43$--$0.47$
(Sec.~\ref{sec:chain}).

The same holds beyond the antinode. Of the 362 strong low-energy poles of $\Sigma_c$ on the 16- and 18-site clusters (selection in
Appendix~\ref{app:checks}), every one of the 164 above $\mu$ has its partner $\varphi$, the pole of $\Sigma_{\tilde q}$ that carries most
of the pole operator, above it and $\tilde q$ above both, and the $2\times2$ block reconstructs their position to a median $0.013t$ and
their content to a median ratio $w_{\rm LR}/w=0.95$. The 198 below $\mu$ come from the same repulsion: their partner lies above them
(all but two) and in most cases above $\mu$, and a stronger coupling pushes the lower level through $\mu$,
$\varepsilon_\varphi(\varepsilon_{\tilde q}+B)<g^2$; the block places them more roughly, with median errors of $0.10t$ in position and a
factor 2.2 in content. The pole operator is exactly $\sqrt w$ in $\tilde q$, the part through which it couples to the electron
[Eq.~\eqref{eq:hidden_coupling}]; its part orthogonal to $\tilde q$ is mostly $\varphi$, a median 89\% above $\mu$ (78\% at the
antinode, 74\% below $\mu$). The absolute contents $w$ and $Z_\varphi$ also give the sensitivities of the pole to the two levels: with the rest of the chain fixed,
$\partial s/\partial\varepsilon_{\tilde q}=w$ and $\partial s/\partial\varepsilon_\varphi=wg^2/(s-\varepsilon_\varphi)^2$
[Eq.~\eqref{eq:hf}], so the pole follows $\varphi$ a median 34 times more closely than $\tilde q$ above $\mu$ (16 at the antinode, 20
below $\mu$). Equation~\eqref{eq:lr} thus separates the two properties of the pole: its content is set by the coupling to the far
$\tilde q$ level and the distance from it, its position by the composite level, and the two are uncorrelated over the 164 poles
[Fig.~\ref{fig:level}(c)].

\paragraph{The partner $\varphi$.} The operator $\varphi$ lies behind the doorway, in the dynamics from $\xi_2$ on, where the spin
term carries most of the weight of $\Sigma_{\tilde q}$ (Sec.~\ref{sec:doping}). Projected directly, it is not the product
$c_{\bm k-\bm Q}\bm S_{\bm Q}$ that Table~\ref{tab:pQ} might suggest. On the twisted $4\times4$ cluster ($x=1/8$ and $3/16$, $U=8$ and
$12t$) every pole of $\Sigma_{\tilde q}$ within $0.55t$ of $\mu$ has 61--80\% of its operator in the split electron $c_{\rm sp}$ (with $c$
and $\tilde q$ removed; this content, like $w_{\rm sp}$, is fixed by $G_c$), 72--87\% in the two-site composites and 85--93\% with their
commutators with $H$. Its $(\pi,\pi)$ content, 3--25\%, lies inside $c_{\rm sp}$; spin composites of transfer $(\pi/2,\pi/2)$ add
6--14\% beyond it. Nor is the energy of $\varphi$ that of an independent electron and spin excitation. We compare it with the factorized
electron--spin-excitation threshold $\min_{\bm q\ne0}[E_{\rm add}(\bm k-\bm q)+E_S(\bm q)]$, with $E_{\rm add}(\bm k)$ the lowest
addition pole at $\bm k$ and $E_S(\bm q)$ the lowest spin excitation at $\bm q$, each carrying at least 5\% of its spectral weight
at that momentum; here $\varphi$ is taken at each momentum as the largest-residue pole of $\Sigma_{\tilde q}$ in $0<\omega\le1.5t$, which
needs no exact pole operator. At antinodal momenta near the noninteracting Fermi
surface of the twisted $4\times4$ cluster, 76\% of the partners with $g^2\ge0.7t^2$ lie below this threshold, a median $0.20t$ below it,
against 17\% of those with $g^2\le0.4t^2$, which lie a median $0.10t$ above it (selection in Appendix~\ref{app:checks}). Every strong
partner lies below the threshold or at most $0.05t$ above it, except at $x=1/16$ and $U=12t$, where the antinodal partner lies $0.35t$
above it; inside the Fermi sea some strong poles lie up to $0.7t$ above it. This is evidence for binding near the antinode on the
clusters studied, consistent with $\varphi$ being a bound composite of the electron with spin fluctuations of several momenta, a spin
polaron whose largest part is the extended remainder of the split electron; its spin content alone does not show that the binding is
spin-mediated. The threshold is that of an independent electron and spin excitation, not an eigenvalue of the projected dynamics to
which $\varphi$ belongs, and it is a minimum over the cluster momenta.

\paragraph{Interaction strength.} The $U$ dependence at the antinode of Fig.~\ref{fig:level}(a) illustrates the role of level
repulsion. Raising $U$ from $8t$ through $12t$ to $16t$ reduces $g^2/t^2$ from 2.70 through 1.47 to 0.93 and raises the static doorway
level $\varepsilon_{\tilde q}$ from $3.5t$ to $7.6t$ and $\Delta$ from $7.0t$ to $10.7t$, so the repulsion $g^2/\Delta$ falls from
$0.38t$ to $0.09t$. Although $\varepsilon_\varphi$ falls from $0.54t$ to $0.37t$, the weaker repulsion raises the pseudogap pole from
$0.14t$ to $0.27t$, while its $\tilde q$ content $w$ falls from 0.045 to 0.010. The factorized threshold falls faster than
$\varepsilon_\varphi$, remaining close to $1.6J$, and their separation shrinks from $0.24t$ to $0.03t$. The residue
$R=V^2w$ of the pole stays between $0.42$ and $0.75t^2$ from $U=8t$ to $20t$, while $V^2$ grows 6.25-fold and $w$ falls elevenfold: the
pole loses its doorway content, not its coupling to the electron (Appendix~\ref{app:checks}). This evolution at a single momentum does
not establish a general scaling of the binding with $J$.

The hidden fermion behind the pseudogap is therefore not the Mott hidden fermion rigidly displaced: its operator changes, not only its
energy. It descends from $\varphi$, a pole of $\Sigma_{\tilde q}$ with none near $\mu$ at half filling, pushed toward $\mu$ by level
repulsion from $\tilde q$ (from $+0.54t$ to $+0.14t$ at the antinode). Whether it connects continuously to the Mott pole at
infinitesimal doping the clusters cannot decide; in cellular dynamical mean-field theory the antinodal self-energy pole evolves
continuously at very small doping from the Mott-gap pole, or at larger $U$ from the waterfall of the insulator \cite{Sakai18},
compatible with the change of operator content we find at $x\ge1/16$. Static truncations through six levels fail on doping, while the
three-level model captures the dominant pseudogap pole (Sec.~\ref{sec:chain}). Of the four numbers that place the pole [Eq.~\eqref{eq:lr}], $\varepsilon_{\tilde q}$
is an equal-time quantity [Eq.~\eqref{eq:epsqS}], while $B$ and $g^2$ come from the weight that doping brings into $\Sigma_{\tilde q}$
within about $2t$ of $\mu$: its poles below $\mu$ supply most of $B$, and $\varphi$ collects a median 82\% of the weight within $1.5t$
above $\mu$ (263 strong poles at $t'=-0.3t$ with $\varphi$ in that window; 87\% at the antinode at $x=1/8$). What sets
$\varepsilon_\varphi$, and the balance of spectral weight above and below $\mu$ that determines on which side of $\mu$ the pole falls,
remain open.

\subsection{The Mott and pseudogap hidden fermions in the Krylov chain}
\label{sec:chain}

\begin{figure*}[t]
\centering
\includegraphics[width=\textwidth]{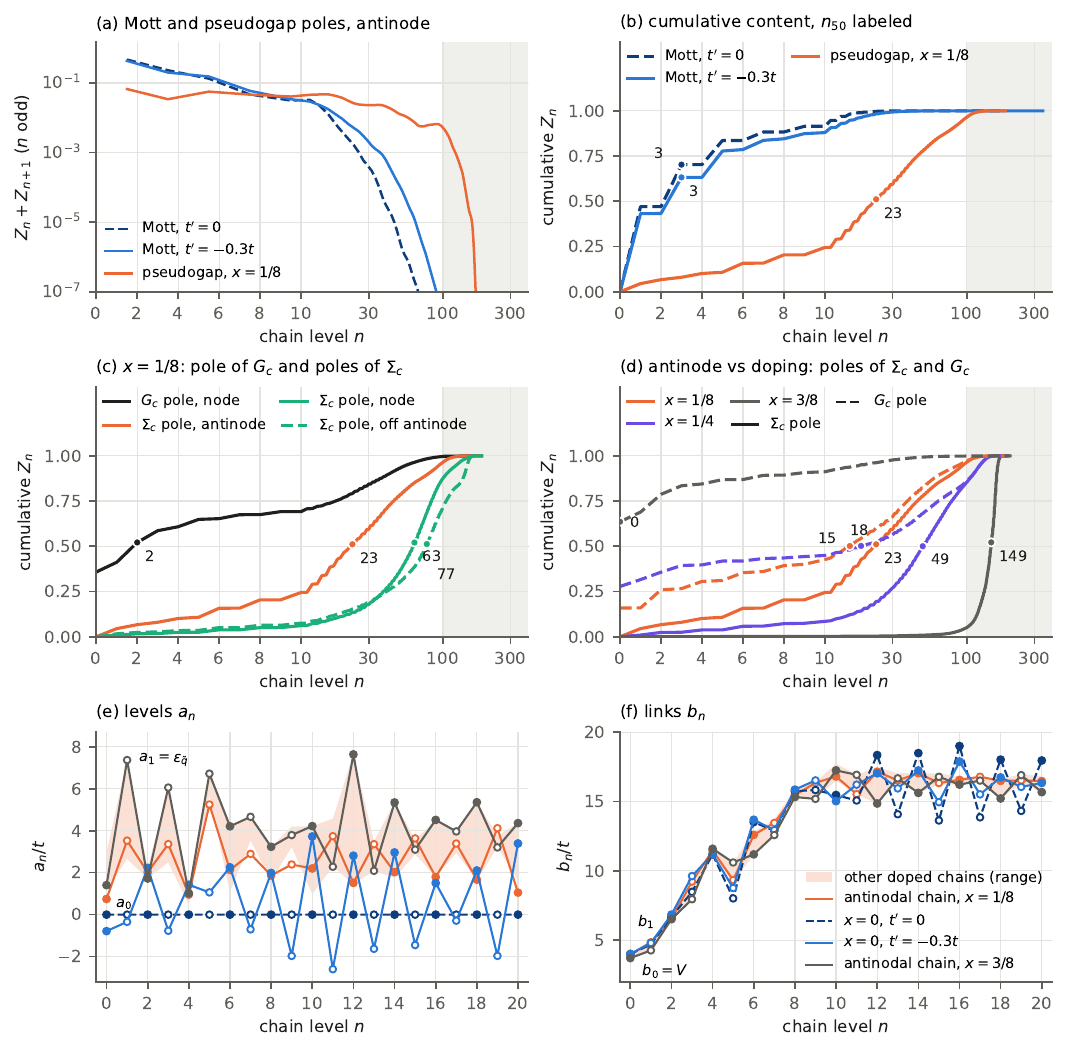}
\caption{Content $Z_n$ of the chain levels $\xi_n$ in a pole of $\Sigma_c$, $Z_n=\chi_j(n)^2$ ($n\ge1$; $Z_1=w$ on $\tilde q$), and weight in a pole of
$G_c$, $Z_n=\psi_j(n)^2$ ($Z_0=Z_c$ on the electron) (Appendix~\ref{app:sumrules}), and the chain coefficients. Twisted $4\times4$ cluster,
$(\tfrac13,\tfrac13)$, $U=8t$, $t'=-0.3t$; dashed in (a), (b), (e), (f): periodic $4\times4$ cluster, $t'=0$, $\bm k=(0,\pi)$. Each pole
of $\Sigma_c$ is the one within $t$ of $\mu$ with the largest contribution $c_j$ to $\lambda_c$. (a) Antinode, $\bm k=(0.08,-0.92)\pi$:
the Mott pole at $x=0$ ($s=-0.58t$, $w=0.43$; $t'=0$: $s=0$, $w=0.47$) and the pseudogap pole at $x=1/8$ ($s=+0.14t$, $w=0.045$),
$Z_n+Z_{n+1}$ for odd $n$, the pairs $(\xi_1,\xi_2)$, $(\xi_3,\xi_4)$, \dots. (b)--(d) Cumulative content (poles of $\Sigma_c$) or weight (poles of $G_c$), $\sum_{n'\le n}Z_{n'}$; dots and numbers:
$n_{50}$, the first level at which it reaches $1/2$. (b) The poles of (a). (c) $x=1/8$: the pole of $G_c$ nearest $\mu$ with $Z_c>0.05$ at
the node $\bm k=(0.58,-0.42)\pi$ ($\omega=+0.25t$, $Z_c=0.36$), the pole of $\Sigma_c$ there ($s=-0.56t$, $w=0.009$), a weak pole at
$\bm k=(-0.92,-0.42)\pi$ ($s=-0.61t$, $w=0.016$) and the antinodal pole. (d) The antinodal pole of $\Sigma_c$ at $x=1/8$, $1/4$ ($s=+0.11t$,
$w=0.010$) and $3/8$ ($s=-0.83t$, $w=1.3\times10^{-4}$, $c_j=0.002$), and (dashed) the antinodal pole of $G_c$ nearest $\mu$ with
$Z_c>0.05$ ($\omega=+0.57t$, $-0.24t$ and $+0.33t$; $Z_c=0.16$, $0.28$ and $0.64$; at $x=1/8$ a pole at $-0.72t$ has the same $Z_c$
and $n_{50}=33$). Shading in (a)--(d): $n>100$, near the end of the finite chains (170--350
levels). (e) Levels $a_n$, with $a_0=\tilde\varepsilon_{\bm k}$ and $a_1=\varepsilon_{\tilde q}$, and (f) links $b_n$ of
Eq.~\eqref{eq:cf} up to $n=20$: the two half-filling chains, the antinodal chain at $x=1/8$, and the range of the other four doped
chains of (c) and (d), and the antinodal chain at $x=3/8$ (gray); filled symbols even $n$, open symbols odd $n$.}
\label{fig:chainweight}
\end{figure*}

The pseudogap hidden fermion is compact in its few-site operator content but extended in the Krylov chain. At the antinode,
composites of the electron with one or two other sites account for 95\% of its content (Table~\ref{tab:content}), and the two-site
composites alone, 60 independent fields, hold 92\% (Table~\ref{tab:fields}), against 24\% in the first ten levels of the chain; the
Mott pole is compact in both, 99\% in the two-site composites and 88--91\% in the first ten levels. The two projections measure
different properties of the same operator. The few-site composites span a large space of independently dressed electron operators,
whereas successive commutation with the Hamiltonian selects one linear combination at each level, ten levels spanning only ten
dimensions. This helps explain why static truncations through six levels fail to reproduce the doped Green's function, while the three-level model of
Sec.~\ref{sec:repulsion}, whose dynamical level $\varphi$ draws on the entire chain, captures the position and doorway content of the
pole.

Figure~\ref{fig:chainweight} shows where the two hidden fermions sit in the chain of Eq.~\eqref{eq:cf}, through the content $Z_n$ of
each level $\xi_n$ in a pole of $\Sigma_c$ ($Z_1=w$) and the weight of each level in a pole of $G_c$ ($Z_0=Z_c$) [$Z_j^{(n)}$ of
Eq.~\eqref{eq:Zsum}], their cumulative sum, and $n_{50}$, the first level at which that sum reaches one half. The Mott pole is held at the
head: $\tilde q$ and $\xi_2$ carry 43--47\% of it and the first ten levels 88--91\%. The pseudogap pole at the same momentum has 7\% on
the first two levels and 24\% on the first ten, and half of it lies beyond $n=23$ [Fig.~\ref{fig:chainweight}(a,b)]. The same contrast
separates a pole of $G_c$ from a zero at one momentum. At the node the pole of $G_c$ nearest $\mu$ has 36\% on the electron and 69\%
within ten levels, while the dominant pole of $\Sigma_c$ there, a zero of $G_c$, lies almost entirely behind the doorway, 6\% within ten
levels [Fig.~\ref{fig:chainweight}(c)]. A weak pole off the antinode has a third of the strong pole's content on the first ten levels
(8\% against 24\%) and half of it beyond $n=77$ [Fig.~\ref{fig:chainweight}(c)].

At particle--hole symmetry the position of the Mott zero follows exactly from the sublattice structure of the chain, and its
concentration near the doorway is set by the links. At $t'=0$ every level $a_n$ of the half-filled chain vanishes at $\bm k=(0,\pi)$
[Fig.~\ref{fig:chainweight}(e)], so the chain connects only even and odd levels. The gapped electron chain has as many of each; removing
the electron leaves the doorway chain $T'$ with one more odd level than even ones, which forces a level at exactly $\mu$, the Mott zero, as
its end mode. Its $\tilde q$ content follows from the links alone,
\begin{equation}
w=\Big[1+\sum_{p=1}^{D/2-1}\prod_{l=1}^{p}\frac{b_{2l-1}^2}{b_{2l}^2}\Big]^{-1},
\label{eq:wend}
\end{equation}
where $D$, even, is the number of levels of the electron chain. Here $w=0.47$, the counterpart at fixed momentum of the end state of the
dimerized auxiliary chain that Ref.~\cite{Sen20} identified with the Mott insulator. On the twisted cluster with $t'=-0.3t$ the levels
no longer vanish and the zero lies at $s=-0.58t$, but it stays near the head ($w=0.43$, 88\% within ten levels).
In $T'$ the Mott zero is the quasiparticle of $\tilde q$: its weight $w$ is set by distant poles of $\Sigma_{\tilde q}$, none of
them near $\mu$ (Sec.~\ref{sec:repulsion}).

With doping, the dominant pole of $\Sigma_c$ within $t$ of $\mu$ at the antinode lies progressively deeper in the chain: its
$n_{50}$ grows from 23 to 49 and 149 at $x=1/8$, $1/4$ and $3/8$, while its $\tilde q$ content falls from 0.045 to 0.010 and
$1.3\times10^{-4}$. Meanwhile, the antinodal pole of $G_c$ nearest $\mu$ with $Z_c>0.05$ gains electron weight, from 0.16 to 0.28 and
0.64, with $n_{50}$ of 15, 18 and 0 [Fig.~\ref{fig:chainweight}(d)]. At $x=1/8$ and $1/4$ this pole is itself spread
down the chain, unlike the nodal pole ($n_{50}=2$). At $x=3/8$, beyond the end of the antinodal suppression, the only pole of $\Sigma_c$
within $t$ of $\mu$ adds almost nothing to $\lambda_c$ ($c_j=0.002$, against 6.5 for the pseudogap pole at $x=1/8$), and the pole of
$G_c$ at $+0.33t$ is a quasiparticle held at the head, 91\% of it on the electron and the first ten levels.

The early chain coefficients give little indication of these differences [Fig.~\ref{fig:chainweight}(e,f)]: over $n=1$--10 the links
$b_n$ vary by at most $1.4t$, and the levels $a_n$ separate only half filling, where they vanish or alternate about zero, from doping,
where they alternate about a positive mean that rises with $x$, as does $a_1=\varepsilon_{\tilde q}$. Whether a pole is held at the head
is decided by the whole chain at the pole energy, not by any one coefficient. These are single momenta on one cluster, and the chains
end after 170--350 levels, so depths beyond about a hundred levels mark weight at the end of the finite chain rather than a length in
the infinite one: a weight cutoff of $10^{-9}$ instead of $10^{-12}$ shortens the antinodal chains from 188--203 to 163--171 levels and
the deep $n_{50}$ in proportion (20, 39 and 119), leaving their order, the Mott value ($n_{50}=3$) and the contrast with half filling.

\subsection{Away from the antinode: the spread self-energy}
\label{sec:spread}

The antinodal pole is confined to within about $0.1\pi$ of the antinode (5.6\% of the zone on the $4\times4$ cluster, 7--10\% on the
sheared cluster). Elsewhere no pole dominates: on the $4\times4$ cluster $f_1\le0.60$ away from the antinode (Fig.~\ref{fig:pole}, right), and on the sheared cluster
at $x=1/8$ the median largest-pole share $w_{1.5}$, the largest residue over the summed residues of the poles within $1.5t$ of
$\mu$ (1 for a single pole), is $0.33$ over its nine twists ($0.29$ for the single boundary condition of Fig.~\ref{fig:incoh}, whose
many-body gap is $0.013t$; $1.00$ at half filling). The share falls off continuously, which the clusters resolve, so this is not the
discrete spectrum splitting one pole; whether the spread weight becomes a continuum in the thermodynamic limit we cannot settle. At
$t'=-0.3t$ the pseudogap fermion is thus coherent at the Fermi level only near the antinode. At $t'=0$ the dominant pole
($f_1=0.61$--$0.74$) lies instead near the antiferromagnetic zone boundary at five of the six $4\times4$ twists with a many-body gap above $0.05t$, made up
like the antinodal pole (Table~\ref{tab:content}).

No other coherent pole takes over on doping. From one hole to $x=1/3$ the median $w_{1.5}$ of $\Sigma_c$ is $0.15$--$0.31$ and the
participation ratio $N_{\rm p}=(\sum_jc_j)^2/\sum_jc_j^2$, the effective number of poles that make $\lambda_c$ (1 for a single
pole), is 9--29 on every cluster (Appendix~\ref{app:robust}, Fig.~\ref{fig:incoh}), except on the 16-site
clusters at $x=1/4$, where $w_{1.5}$ recovers to $0.38$--$0.46$ (and $N_{\rm p}$ falls to 5 on the sheared cluster); the 18- and 20-site clusters,
which bracket that doping, show no such recovery up to $x=1/3$, while the sheared cluster gives $0.51$ at $x=3/8$, so whether
coherence returns past the end of the pseudogap, and past the van Hove doping of the $U=0$ band ($x\simeq0.27$, beyond which lie
$x=3/10$ and $1/3$), in the thermodynamic limit we cannot settle. $\Sigma_{\tilde q}$ is spread too
(Appendix~\ref{app:robust}, Fig.~\ref{fig:sigq}): away from the antinode its $w_{1.5}$ is $0.08$--$0.67$ up to $x=3/16$, with the weight away from $\mu$; from
$x=3/16$ on its dominant pole moves along the Fermi surface, and at $x=1/4$ it reaches $\mu$ at 6 of the 15 momenta.

The operator content of these poles converges slowly (Appendix~\ref{app:nbfields}). The pole near $(\tfrac12,\tfrac12)\pi$ at $x=1/8$
($f_1\approx0.5$, $0.5t$ below $\mu$) has 75--77\% three-site content, against 95--97\% for the strong antinodal poles
(Table~\ref{tab:content}), and composites with two particle--hole pairs on up to three sites bring it and the other strong poles to
88--97\%. The weak poles, near the energy of an electron at $\bm k-\bm q$ plus a spin excitation at $\bm q$, reach only 64--72\% with
every composite we tried, as scattering states would, which we cannot test on these clusters.

\section{Discussion and conclusions}
\label{sec:discussion}

The Mott and pseudogap hidden fermions share the same exact doorway $\tilde q$ but have different microscopic origins. At half filling
the Mott pole is the dressed level of the on-site composite $q$. On doping the antinodal pole originates behind the doorway, in the
composite $\varphi$, lies almost entirely in composites of the electron with one or two other sites, and is brought toward the Fermi
level by level repulsion from $\tilde q$. At $x=1/8$ it carries only 4.5\% of the coupling weight $V^2$, yet 81\% of the low-energy
slope of $\Sigma_c$ at the antinode. The origin of a pole, its coupling to the electron and its operator content are thus separate
properties, and the projection resolves each.

\paragraph{The doorway and spin-fluctuation theory.} The two descriptions start from the same composite. The interaction couples the
electron to its on-site charge and spin fluctuations, $[c_{i\sigma},H_U]=\tfrac U2(c_{i\sigma}+q_{i\sigma})$ with
$q_{i\sigma}=c_{i\sigma}(n_i-1)-2\sigma c_{i\sigma}S^z_i$ ($\sigma=\pm1$), and every momentum transfer enters with the same bare
amplitude (Sec.~\ref{sec:doorway}). Orthogonalized and normalized, this composite is the doorway $\tilde q$, whose projected propagator
gives the electron self-energy exactly, $\Sigma_c=V^2G^{(1)}$ [Eq.~\eqref{eq:Gq}]. Spin- and charge-fluctuation theories
\cite{BickersScalapinoWhite89,VilkTremblay97,AbanovChubukov03} approximate that propagator by its decoupled form,
$\Sigma_c\approx g_{\rm sf}^2N^{-1}\sum_{\bm q}\int\chi(\bm q,\nu)\,G(\bm k-\bm q,z\mp\nu)$, an electron and a boson that propagate
independently with an effective coupling $g_{\rm sf}$. The chain keeps the composite as one fermion, with the exact weight $V^2$ and
level $\varepsilon_{\tilde q}(\bm k)$, which includes an on-site term $\tfrac U2(1+x)$ that a decoupled electron and spin fluctuation do
not carry. At half filling the propagation of this composite gives the low-energy self-energy its spin-density-wave form without long-range order, with its
gap set by $U$ and its dispersion by the band averaged over momentum transfers with weights set mainly by $S(\bm q)$
[Eq.~\eqref{eq:epsqS}], rather than by the energies $\varepsilon_{\bm k-\bm q}$ of a free-band bubble. On doping the spin fluctuation enters one link down, in $\Sigma_{\tilde q}$
(Sec.~\ref{sec:doping}). At any $z=\omega+i\eta$ Eq.~\eqref{eq:twocomp} gives exactly
\begin{equation}
-\mathrm{Im}\,\Sigma_c(z)=R^*(z)\,\big[\eta-\mathrm{Im}\,\Sigma_{\tilde q}(z)\big],
\label{eq:Rstar}
\end{equation}
with $R^*(z)=V^2/|z-\varepsilon_{\tilde q}-\Sigma_{\tilde q}(z)|^2$: the form of a spin-fluctuation self-energy with an energy-dependent
coupling, which we evaluate at $z=iw_0$ since it diverges at an isolated pole. Because $\Sigma_{\tilde q}$ is not small against
$\varepsilon_{\tilde q}$ near $\mu$ (near the noninteracting Fermi surface at $x=1/8$, $\varepsilon_{\tilde q}=3.5$--$5.4t$ against
$-\mathrm{Im}\,\Sigma_{\tilde q}(iw_0)=1$--$6t$), $R^*$ is 2.5 to 5 times smaller there than its bare zero-frequency value
$(V/\varepsilon_{\tilde q})^2$ (medians for $x=1/16$--$1/4$), and near a pole of $\Sigma_c$ it is resonant, the level repulsion of
Sec.~\ref{sec:repulsion}. In the chain the electron thus reaches the spin fluctuations through a fermion, the doorway, and
spin-fluctuation phenomenology follows when $\Sigma_{\tilde q}$ is approximated by an electron--spin bubble. A spin-fluctuation theory
might therefore be better formulated for $\tilde q$, with its exact weight and level; theories that couple spin fluctuations to the
Hubbard operators $e$ and $d$ in a noncrossing approximation \cite{PlakidaOudovenko07,PlakidaOudovenko14} go in this direction.

\paragraph{Approximations by Krylov level.} A benchmark on our clusters supports this (Appendix~\ref{app:bubble}). With the exact spin
structure factor the decoupled form fits the second link better than the first (from $x=1/8$ on its centroid lies within
$0.5$--$1.4t$ of that of $\Sigma_{\tilde q}$ but $1.6$--$3.1t$ from that of $\Sigma_c$) but is quantitative in neither, in line with
diagrammatic Monte Carlo, where spin-fluctuation theory describes the nonlocal self-energy only once modified \cite{Simkovic24}, and
with a boson-exchange decomposition in which the pseudogap also needs nonlocal multiboson diagrams \cite{Yu24}. For the low-energy
slope of $\Sigma_c$ the median ratio to the exact result is 1.6 for the bubble placed directly below the doorway and 0.95 for the
projection onto 32 composites per $\bm k$; neither reproduces the strong poles near $\mu$. The benchmark tests the decoupled bubble, not
vertex-corrected spin-fluctuation theory; a diagrammatic theory of the pseudogap would have to carry what the decoupled form lacks: the correlated propagation of the electron and the spin fluctuation in
$\Sigma_{\tilde q}$, the composite $\varphi$ near or below the factorized threshold, and the resonant coupling $R^*$. The results suggest
organizing approximations by Krylov level instead. The first two levels are fixed by equal-time correlations, which quantum Monte
Carlo, the density-matrix renormalization group and variational methods give far more reliably than dynamics, and they already contain
the Hubbard bands, their sum rules and the Mott pole. Approximations are needed only in $\Sigma_{\tilde q}$, where a closure needs the
three-site correlations of a hole with the spins around it, and dynamical correlations beyond them for the strong poles.

\paragraph{The pseudogap.} Our results distinguish the microscopic identities of the hidden fermions behind the Mott gap and the
pseudogap. The split between an on-site Mott pole and an extended pseudogap pole was anticipated: Ref.~\cite{Sakai16PRB} found that the
atomic-limit pole matches the high-energy peak while ``the origin of the low-energy pole is more involved'' (Ref.~\cite{Sakai18} later
traced it in energy to the Mott-gap pole or the waterfall at very small doping), Refs.~\cite{ImadaSuzuki19,Ido20} argued that the
pseudogap fermion is extended and spin dependent, and the Liouvillian formulation of Ref.~\cite{Pelz26L} points to the operators
underlying self-energy poles. Here we resolve their microscopic content at each cluster momentum, without fitting, and identify the
level repulsion that places the antinodal pole near the Fermi level. The test excludes the on-site candidate $\tilde f=\tilde q$ of
Ref.~\cite{Sakai16PRL} as the origin of the doped low-energy pole and bounds the scope of $q$: $q$ is the Mott fermion, but the
$q$-character of the doped quasiparticle, proposed for pseudogap metals in Refs.~\cite{ZhuZhu13,GK26}, is fixed by Eq.~\eqref{eq:rho}
and does not by itself produce the pseudogap self-energy. The antinodal pole that opens the pseudogap in Ref.~\cite{Pelz26a} lies, in
our clusters, outside $\mathrm{span}\{e,d\}$, with an extended part that carries antiferromagnetic spin correlations, consistent with
cluster studies that trace the pseudogap to short-range antiferromagnetic correlations \cite{Kyung06}, with diagrammatic Monte Carlo,
which finds the antinodal pseudogap at strong coupling with a short magnetic correlation length \cite{Simkovic24}, and with fluctuation
diagnostics that attribute the antinodal pseudogap self-energy to spin fluctuations near $(\pi,\pi)$ \cite{Gunnarsson15}. The
projection adds where these fluctuations enter, one link behind the doorway, and how they place the pole: by level repulsion between
$\tilde q$, whose weight and on-site level $U$ fixes, and the composite $\varphi$, which the hopping generates [Eq.~\eqref{eq:hk}] and
which vanishes in the atomic limit. The $2\times2$ block also says when the pole crosses $\mu$, as an antinodal pole does at low doping
in Ref.~\cite{Pelz26a}: when $\varepsilon_\varphi(\varepsilon_{\tilde q}+B)=g^2$; the 198 strong poles below $\mu$ on our clusters are
past this point.

\paragraph{Zeros and the doorway.} Only off-site dressing can give a fermion spectral weight at excitations the electron cannot
reach: an on-site fermion has weight only where the electron does [Eq.~\eqref{eq:Af}], so, unlike the two-impurity model, whose
conduction bath adds an independent field to the equation of motion behind Eq.~\eqref{eq:Uud}, the lattice hides the pseudogap hidden
fermion from the spectrum of $q$ (Appendix~\ref{app:composition}). A nearest-neighbor repulsion or the density-assisted hopping of
downfolded cuprate models \cite{SAG97,JSW23} would bring extended composites into that equation of motion and relax this constraint
(Sec.~\ref{sec:doorway}). In Eq.~\eqref{eq:twocomp} the electron hybridizes with the doorway $\tilde q$ with amplitude $V$, and in the
low-energy form of Eq.~\eqref{eq:yrz} with the mixed mode at $s$ with amplitude $V\sqrt w$. Unlike a second orbital, $\tilde q$ is built
from the electron, and its full spectrum is constrained by the electron's; only its projected propagator $G^{(1)}$ has poles at the
zeros of $G_c$, which the poles of $\Sigma_{\tilde q}$, such as $\varphi$, repel. These zeros are cancellations of holon and doublon
amplitudes, $G_{ee}+G_{ed}+G_{de}+G_{dd}=0$, which Ref.~\cite{Pangburn25} described within the composite operator method, in a two-band
Chern--Hubbard model, as tightly bound holon--doublon pairs. What distinguishes the two gaps is the origin of the pole of $\Sigma_c$
that produces the zero: at the antinode the Mott pole is 40--43\% $\tilde q$, the doorway level dressed by a $\Sigma_{\tilde q}$ with no
pole near it, with nearly ten times the squared coupling of the pseudogap pole, which is 4.5\% $\tilde q$ and 74\% $\varphi$. In both cases
the coupling remains finite, and the mechanism requires no long-range order. The chain also makes explicit, at each $\bm k$, the Luttinger count of Refs.~\cite{Dzyaloshinskii03,SekiYunoki17}
[Eq.~\eqref{eq:lcount}]; whether its sum over $\bm k$ equals the number of electrons per spin \cite{Luttinger60,Rosch07}, and whether
the end of the pseudogap reconstructs the Fermi surface, we leave open.

\paragraph{What the test does and does not exclude.} The projection fixes the static energy and hybridization of the on-site field; a
dynamically dressed $\tilde f$ is not excluded, but then the dressing, not the on-site operator, carries the low-energy weight. Finite
clusters discretize the self-energy into poles; we used probe widths of the order of the cluster gaps and medians over $\bm k$ rather
than single-$\bm k$ extremes, and the conclusions agree across the 16- and 18-site clusters, $t'=0$ and $-0.3t$, and $U=8$--$16t$;
the 20-site cluster, which enters only the coherence measures of Fig.~\ref{fig:incoh}, agrees with the 18-site one. What we identify
is the operator content of the finite-cluster poles; whether the antinodal pole survives in the thermodynamic limit as an isolated
excitation, as a damped composite resonance or as part of a continuum, these clusters cannot decide. We cannot locate the doping at
which the on-site description fails, only that it is half gone with one hole and gone from $x=1/9$ on. The spin-composite result
rests on two antinodes (Table~\ref{tab:pQ}), one on the $4\times4$ cluster and one on the sheared cluster, which lacks $\bm Q$, has a
triplet ground state and a many-body gap of only $0.013t$; the slope with $c_{\rm sp}$ rests on one $4\times4$ twist each at $x=1/8$
and $1/4$ and on the sheared antinode ($U=8t$, $t'=-0.3t$); the two- and three-site projections cover the $4\times4$ cluster and four
18-site poles. On these clusters the two-site set contains every pair of sites, and
with it the split electron exactly; only larger clusters can separate it from finite-range composites.

\paragraph{Outlook.} Followed against $U$, doping and $\bm k$, does the residue $R_1$ of the pseudogap pole track the binding of
$\varphi$ below the factorized electron--spin-excitation threshold, or the magnetic correlation length, which diagrammatic Monte Carlo
finds large where the pseudogap appears at weak coupling and short at strong coupling \cite{Simkovic24}? Does the extended part of the
pseudogap fermion have a finite range, and what carries the doped self-energy away from the antinode (Sec.~\ref{sec:spread})? These
need larger clusters. The projection applies to any method that yields the Green's function matrix of a set of composites, where it
complements fluctuation diagnostics \cite{Gunnarsson15,Yu24} by locating the level at which a fluctuation enters, and it extends to the
anomalous self-energy through a Nambu version \cite{Sakai16PRL} and to multiorbital models, such as the three-band CuO$_2$ model
\cite{Emery87,VarmaSchmittRinkAbrahams87} and orbital-selective systems \cite{Vojta10}, where the chain coefficients become matrices.
The question this paper leaves open is the origin of $\varphi$: what sets its energy, $t$, $J=4t^2/U$ or an emergent scale, why it is
coherent at the antinode, and what places the pole on one side of $\mu$ (Sec.~\ref{sec:repulsion}).

\begin{acknowledgments}
This work was partially supported by the Simons Foundation. AI tools (Claude Code and Claude, Anthropic; ChatGPT, OpenAI) were used to develop the exact-diagonalization and analysis code, to search the literature, and to review and improve the manuscript. The author checked all code, results, references and text, and takes full responsibility for the content.
\end{acknowledgments}

\section*{Data availability}
The exact-diagonalization and analysis code, together with the job lists that generate every spectrum used in this work, is
available at \url{https://github.com/lijun99/hidden_fermion_ed}. The raw spectra (about 250~MB) and the field-projection
outputs (about 1.1~GB) can be regenerated with this code and are available from the author upon reasonable request.

\appendix
\section{Numerical methods}
\label{app:numerics}

\paragraph{Lanczos spectra.} Ground states and spectra are obtained by Lanczos on GPUs in double precision
\cite{GaglianoBalseiro87,Dagotto94}. For each momentum the electron spectrum is computed in two runs: one from
$c_{\bm k\sigma}|\psi_0\rangle$ in the $N-1$ sector (removal), one from $c^\dagger_{\bm k\sigma}|\psi_0\rangle$ in the $N+1$ sector
(addition). Each run takes 200 steps of the plain three-term recurrence and gives Ritz poles and weights. The spectrum of any other field
$A$ ($e$, $d$, the composites) comes from $A|\psi_0\rangle$ and $A^\dagger|\psi_0\rangle$ in the same way. Energies are measured from
$\mu=[E_0(N_e+1)-E_0(N_e-1)]/2$, the midpoint of the lowest addition and removal energies.

\paragraph{Chain.} The chain of Eq.~\eqref{eq:cf} is the Lanczos chain of $c_{\bm k}$ in $\mathcal H_{N-1}\oplus\mathcal H_{N+1}$, which
represents an operator $A$ by $(A|\psi_0\rangle,A^\dagger|\psi_0\rangle)$ with inner product $(A|B)$. Since
$(\mathcal L^nc_{\bm k})|\psi_0\rangle=(E_0-H-\mu)^nc_{\bm k}|\psi_0\rangle$, Lanczos applies only $H$: the operators $\xi_n$ are never
written down, and fields enter only as seeds and in the projections. We do not run this chain directly but split it and merge the
result. The removal and addition runs are chains of their own, each orthonormal in its sector and with its own coefficients, and neither
has the $\xi_n$ as its vectors. The split keeps the poles nearest $\mu$ at the edge of each run, where they converge first; in the
combined chain they would lie inside the spectrum. To merge, the Ritz poles of both sides form the discrete measure $A_c(\bm k,\omega)$,
and a second Lanczos recursion on this measure, with full reorthogonalization, gives the $a_n$ and $b_n$ of Eq.~\eqref{eq:cf}, 170--350 levels deep. Up to rounding this is the chain of Eq.~\eqref{eq:cf}. The coefficients are fixed by the moments of $A_c$: in exact
arithmetic an $N$-step run reproduces the first $2N$ moments of its side \cite{MeurantStrakos06}, and the levels of the static truncation
tests ($n\le6$) depend only on the moments up to degree 13. The deeper levels of Sec.~\ref{sec:chain} rest on the whole merged
spectrum; their sensitivity to the weight cutoff is examined there. The poles $s_j$ and residues $R_j$ of $\Sigma_c$ are the eigenvalues and $V^2$ times the first-component
weights of the doorway chain $T'$ [Eq.~\eqref{eq:Gq}], and $\Sigma_{\tilde q}=z-\varepsilon_{\tilde
q}-V^2/\Sigma_c$ follows from Eq.~\eqref{eq:sigmaq}.

\paragraph{Projections.} For a field basis, $S$ and $M^{(1)}$ of Eq.~\eqref{eq:sigmar} are the zeroth and first moments of the field
spectra and $G(z)$ their pole sums, with off-diagonal elements by polarization (Appendix~\ref{app:pt}); the residual $\Sigma_r$ then
follows from Eq.~\eqref{eq:sigmar} with no further approximation. Since also $q=d-e$, $G_{ed}=\tfrac12(G_{ee}+G_{dd}-G_q)$ gives a second
route from an independent run; on all runs with the four spectra the two agree to $6\times10^{-13}$ of $|G_{ee}|+|G_{dd}|$ on the
imaginary axis and to $10^{-9}$ in the pole contents at the poles of $\Sigma_c$. A run seeded with $e_{\bm k}+i\,d_{\bm k}$ at one
production point ($4\times4$, $x=1/8$, $t'=-0.3t$) gives $|G_{ed}-G_{de}|$ below $10^{-12}$ of $|G_{ee}|+|G_{dd}|$ on the imaginary
axis at all 16 momenta, as Appendix~\ref{app:pt} requires. For the operator content of a pole (Sec.~\ref{sec:extended}) we build
$\Psi_j=(s_j-\mathcal L)^{-1}c_{\bm k}$ explicitly. On each side a first pass of 400 steps gives the tridiagonal matrix $T$, and a second
pass reruns the recurrence and sums the Lanczos vectors with the components of $\|v_0\|\,(s_j-T)^{-1}e_1$, with $\|v_0\|$
the norm of the starting vector $c_{\bm k}|\psi_0\rangle$ or $c^\dagger_{\bm k}|\psi_0\rangle$ and $T$ measured from $\mu$ like $s_j$;
the norms fix the relative weight of the removal and addition images of $\Psi_j$. Its content in the span of a field set $\mathcal F$ is $R_j\,B^\dagger S_{\mathcal F}^+B$, with $B_a=(a|\Psi_j)$ and $S_{\mathcal F}^+$ the pseudoinverse of the Gram matrix of $\mathcal F$ (eigenvalues below $10^{-10}$ of the largest dropped). The residual
$\|(\mathcal Q\mathcal L\mathcal Q-s_j)\hat\Psi_j\|$ of the normalized operator $\hat\Psi_j$ [Eq.~\eqref{eq:hidden_coupling}] tests that it is an
eigenoperator: it is $1.5\times10^{-14}$ for the antinodal pole at $x=1/8$, and at most $3\times10^{-9}$ for all 19 poles on the 16-site
clusters that carry at least half of $\lambda_c$.

\paragraph{Convergence.} Poles at the low-energy edge of each side are extremal eigenvalues of its run and converge first
\cite{MeurantStrakos06}. Poles of $\Sigma_c$ and $\Sigma_{\tilde q}$ inside the addition spectrum, such as the doped partner poles,
have no such guarantee, so we test convergence by the depth of the run: rebuilding the tridiagonal matrix of a run from its Ritz poles
and keeping the first $n$ levels gives the spectrum of an $n$-step run from the same starting vector. At half filling (periodic
$4\times4$ cluster, $t'=-0.3t$, hottest momentum; 18-site cluster, $(+,-)$, $t'=0$, $\bm k=(\pi,0)$) the Mott pole moves by at most
$7\times10^{-4}t$ and $R_1/V^2$ by at most $1.1\times10^{-3}$ between $n=5$ and $200$. The doped antinodal pole converges more slowly
[twisted $4\times4$ cluster, $x=1/8$, $t'=-0.3t$, $\bm k=(0.08,-0.92)\pi$; 18-site cluster, $(+,-)$, $t'=0$, $x=1/9$, $(\pi,0)$]. At
$n=5$ it lies $0.009t$ and $0.004t$ from its converged position, with $R_1/V^2$ too large by 17\% and 5\%, and its partner in
$\Sigma_{\tilde q}$ is off by $0.08t$ and $0.03t$. From $n=20$ on, $s_1$, $R_1$, $f_1$, $\lambda_c$ and the partner position change by
less than $10^{-3}$ (relative) and the partner residue by $4\times10^{-3}$; from $n=50$ to $200$ none of them changes by more than
$10^{-4}$. The 400-step runs of the projections reproduce $s_1$ and $R_1$ of both poles to six digits. Counts over twist grids converge
more slowly. In the $t'$ test at $x=1/4$, over the distinct momenta (one per orbit of the lattice symmetries that preserve the
twist) of the twists that pass the gap cut, six at $t'=-0.2t$ and seven at $-0.3t$ and $-0.4t$, 5 of 69, 16 of 104 and 46 of 98
have a strong partner ($g^2\ge0.7t^2$), and 2, 10 and 40 of these lie below the threshold. The counts of strong partners are 8, 26
and 47 at $n=20$, 5, 17 and 46 at $n=50$, and 5, 16 and 46 from $n=100$ to $200$. We rebuild each truncated chain from the Ritz
poles of the 200-step run, discarding those with normalized weight below $10^{-14}$; keeping them changes some classifications at
$n=20$ but none from $n=50$ on. Without reorthogonalization, loss of orthogonality
sets in once a Ritz value has converged and can add nearby copies of it \cite{MeurantStrakos06}; these depth tests bound its effect on
the quantities we use.

\paragraph{Clusters and parameters.} We use the $4\times4$ cluster, the sheared 16-site cluster $(4,1)\times(0,4)$ (the ``sheared
cluster''), the 18-site cluster $(4,2)\times(-1,4)$ and the 20-site cluster $(4,2)\times(-2,4)$, with periodic, antiperiodic or twisted
boundary conditions \cite{Poilblanc91}, labeled $(\pm,\pm)$ along the two lattice vectors or, for twists, by the phases
$(\theta_1,\theta_2)/\pi$; twist grids on the 16-site clusters supply the Fermi-surface momenta. We use $U=8t$ ($4t$--$16t$ for the $U$ dependence, extended to $20t$ at the antinode of Fig.~\ref{fig:level}(a)), $t'=0$ and $-0.3t$ ($-0.2t$ and $-0.4t$ at $x=1/4$
on the twisted $4\times4$ cluster for the $t'$ test), and $x=0$, $1/16$, $1/8$, $3/16$, $1/4$, $3/8$
(16-site clusters) and $0$, $1/9$, $2/9$, $1/3$ (18-site cluster); the 20-site cluster enters only the coherence measures, at $x=1/5$ and $3/10$, and a 10-site cluster $(3,1)\times(-1,3)$ only the two-site factorization test of
the composite norms. Boundary conditions are chosen to make the non-interacting ground state a closed shell where possible, twists
with a many-body gap below $0.02t$ are discarded or flagged, and for an odd number of electrons the two spin sectors are averaged, as are
degenerate ground states of different momentum. Where the ground state is a spin multiplet of integer $S$ we keep its $S_z=0$
member (for Fig.~\ref{fig:incoh} the 18- and 20-site runs average over the multiplet explicitly): by spin-rotation symmetry its electron Green's function, whose vector part vanishes there, equals the multiplet-averaged one,
so the self-energies and pole measures reconstructed from it are those of the spin-rotation-invariant ensemble. Spin spectra have a
rank-two part as well, so the threshold analysis of Sec.~\ref{sec:repulsion} drops such runs. A ground state that breaks the lattice
symmetries preserving the twist is one member of a degenerate set that Lanczos does not resolve (the $(1,1)$ twist at $x=1/8$,
$t'=-0.3t$, a spin triplet whose many-body gap of $0.04t$ lies above that set). For Fig.~\ref{fig:dopk} and Table~\ref{tab:robust_tw} we
average $G_c$ over the symmetry-related momenta before the self-energy is taken; Fig.~\ref{fig:pole} shows the raw momenta, and the $(1,1)$ twist contributes no pole to the 362 of Appendix~\ref{app:checks}. The many-body gap is the excitation gap of the $N$-electron ground state in its
$(N_\uparrow,N_\downarrow)$ sector. Every momentum is computed on both the removal and addition sides, in the full
$(N_\uparrow,N_\downarrow)$ sectors (dimensions up to $1.7\times10^8$ for 16 and $2.4\times10^9$ for 18 sites); only the composite
projections and the spin-multiplet averages on the 18-site cluster, and all 20-site
runs (sector dimensions up to $1.1\times10^9$), use momentum sectors.

\section{Truncated chains and models of the doped pole}
\label{app:checks}

\paragraph{Interaction strength.} On the sheared cluster at half filling ($t'=0$) the dominant low-energy pole of $\Sigma_c$ at the
hottest momentum carries $R_1/V^2=0.22$, $0.39$, $0.53$ and $0.63$ at $U=6$, $8$, $10$ and $12t$, with $f_1=0.98$--$0.99$ (the medians
over $\bm k$ of $R_1/V^2$ are the same). For every $U\ge6t$ this pole lies at the same momentum, $(0.62,-0.50)\pi$, and moves steadily from
$s_1=-0.12t$ to $-0.53t$ as the gap opens. The $\tilde q$ content of the Mott pole thus grows steadily with $U$ toward the atomic limit,
where the pole is $\tilde q$ itself ($R_1/V^2=1$), and the dressing by $\Sigma_{\tilde q}$ shrinks. At $U=4t$ no single pole dominates
($f_1=0.31$, $\lambda_c=0.5$, $R_1/V^2=0.03$).

\begin{table}[t]
\centering\footnotesize
\begin{tabular}{lcccccc}
\toprule
 & runs & $n=2$ & 3 & 4 & 5 & 6\\
\midrule
$x=0$ & 8 & 0.14--0.42 & 4--20 & 0.05--0.25 & 2--16 & 0.03--0.25\\
$x=1/16$ & 2 & 0.88--0.90 & 1.7--2.0 & 0.87--0.92 & 1.4--1.5 & 1.0--2.1\\
$x\ge1/9$ & 20 & 0.92--3.5 & 0.80--3.0 & 0.34--3.5 & 0.70--2.4 & 0.10--3.8\\
\bottomrule
\end{tabular}
\caption{The chain cut after $n$ levels ($\Sigma^{(n)}=0$, exact $a_l$, $b_l$): relative $L^2$ deviation from the exact $G_c$ over all
$\bm k$ and $iw$, $w=0.05$--$1t$; range over the 30 runs with $U\ge8t$ behind Table~\ref{tab:ladder}, including the periodic $4\times4$ run at $x=1/8$ that its doped row leaves out: those of Fig.~\ref{fig:closure}a and four 18-site runs at
$x=1/9$ with electron spectra only. $n=2$ is the static $\{e,d\}$ level. The
range $w=0.05$--$20t$ gives nearly the same values.}
\label{tab:trunc}
\end{table}

\paragraph{Static truncation of the chain.} Table~\ref{tab:ladder} gives the low-energy self-energy left beyond level $n$;
Table~\ref{tab:trunc} gives the Green's function obtained by dropping it. For $n=2$ this is the two-pole approximation
\cite{Roth69,AvellaMancini98} with the exact static parameters $V^2$ and $\varepsilon_{\tilde q}(\bm k)$. At half filling it already
reproduces $G_c$ near $\mu$ to 14--42\%, and the even truncations improve on it (3--25\% at $n=6$). The odd ones leave their last level
inside the gap as an isolated pole that $G_c$ does not have, the alternation of Table~\ref{tab:ladder}. On doping no truncation up to
$n=6$ works: for $x\le1/8$ the best one deviates by 87--109\%, barely better than $G_c=0$ (deviation 1), and the deviation does not fall steadily with $n$.
At $t'=-0.3t$ the best deviation stays at 53--86\% up to $x=3/8$. Only at $t'=0$ from $x=2/9$ on, where the low-energy self-energy is largely
gone (Sec.~\ref{sec:doping}), does $n=6$ come within 10--48\%. The doped Green's function near $\mu$ is not that of a short static
chain: it needs the dynamics of $\Sigma_{\tilde q}$. This does not exclude a short dressed model: the Krylov levels are fixed by
moments, not by the low-energy spectrum, and the three-level model below keeps one pole of $\Sigma_{\tilde q}$, built from all the
levels, together with the static part of the others.

\paragraph{Three-level model of the doped pole.} At the doped antinode one pole of $\Sigma_{\tilde q}$, at $\varepsilon_\varphi=+0.54t$
($4\times4$, $x=1/8$) and $+0.55t$ (18-site, $x=1/9$), carries 87\% and 95\% of the weight of $\Sigma_{\tilde q}$ within $1.5t$ above
$\mu$ (Figs.~\ref{fig:sigq} and \ref{fig:sigma}). Keeping only this pole, with residue $g^2=2.7t^2$ and $2.3t^2$, gives
$\Sigma_c=V^2/[z-\varepsilon_{\tilde q}-g^2/(z-\varepsilon_\varphi)]$, a three-level problem for $c$, $\tilde q$ and one composite $\varphi$,
whose poles are the levels of the $\tilde q$--$\varphi$ block, with $\varepsilon_{\tilde q}=3.53t$ and $2.92t$.
This bare model fails: its lower level lies at $-0.18t$ and $-0.19t$, below $\mu$, with $\tilde q$ content 0.16 and 0.19, against the
exact pole at $+0.14t$ and $+0.13t$ with $R_1/V^2=0.045$ and $0.060$. The other poles of $\Sigma_{\tilde q}$ shift the
$\tilde q$ level by $\mathrm{Re}\,\Sigma_{\tilde q}$ evaluated at $\mu$ without the $\varphi$ pole, $+4.0t$ and $+3.0t$, almost entirely
through its poles within $2t$ below $\mu$ ($+4.4t$ and $+2.8t$; the poles above $2t$ give $-1.3t$ on both clusters). With this static shift
and no other input the model gives the pole at $+0.18t$ and $+0.16t$, with $\tilde q$ content 0.047 and 0.064. The doped pole is
therefore the lower level of $\tilde q$ and $\varphi$, pushed toward $\mu$ by level repulsion from a $\tilde q$ level that the rest of
$\Sigma_{\tilde q}$ places at $7.6t$ and $6.0t$. The remaining error, $0.02$--$0.04t$ in position, comes from the frequency dependence of that
background: evaluated at the exact pole it is $+3.3t$ and $+2.7t$, and it then reproduces the position by construction, with $\tilde q$
contents 0.057 and 0.071. On the $4\times4$ cluster, without the poles of $\Sigma_{\tilde q}$ within $2t$ below $\mu$, which appear
on doping (at half filling $\Sigma_{\tilde q}$ has almost no weight within $2t$ of $\mu$), the lower level lies at $-0.25t$; the poles above
$2t$, the upper Hubbard band among them, move the pole by only $0.05t$, and the remaining $+0.9t$ of $B$ comes from the poles below
$-2t$, net of the other poles between $\mu$ and $2t$.

\paragraph{Level repulsion beyond the antinode.} We applied the same construction to every strong low-energy pole of $\Sigma_c$
($f_1\ge0.5$, $|s_1|\le0.6t$) in the doped runs of the 16- and 18-site clusters, $x=1/16$--$3/8$, $t'=0$ and $-0.3t$, at $U=8t$ and, on the twisted $4\times4$ cluster at $x=3/16$ and $1/4$, also at 12 and $16t$.
We keep the 362 that have a pole of $\Sigma_{\tilde q}$ beyond $s_1$ on its side of $\mu$ within $1.5t$; the other 16, three poles
of one twist and their symmetry copies, have their partner farther away and fit the block below to $0.005t$. Poles at
symmetry-equivalent momenta are counted separately (268 distinct poles, 10 of the 18 antinodal ones; over distinct poles the
errors of the block and the share of $\varphi$ below are unchanged for the 164 above $\mu$, and $0.066t$, 1.8 and 77\% for the 198
below). For each we took as $\varphi$ the pole $\varepsilon_\alpha$ of $\Sigma_{\tilde q}$, with residue $g_\alpha^2$, that has the largest
content $Z_\alpha=wg_\alpha^2/(s_1-\varepsilon_\alpha)^2$ in the pole operator [Eq.~\eqref{eq:hf}], and the rest of $\Sigma_{\tilde q}$ at
$\mu$ as $B$. This choice uses the exact pole $s_1$,
so the block reconstructs the pole from its dominant partner rather than predicting it; predicting $\varphi$ and its level
without $s_1$ is open (Sec.~\ref{sec:repulsion}). All 164 poles above $\mu$ have the order
of the antinodal pole, $0<s_1<\varepsilon_\varphi$ with $\tilde q$ above both ($\Delta>0$). The other 198, below $\mu$, have the same
order apart from $\mu$: $\varphi$ lies above the pole in 99\% of them and above $\mu$ in 79\%, and every one with $\varphi$ above $\mu$
satisfies $\varepsilon_\varphi(\varepsilon_{\tilde q}+B)<g^2$, so the lower level of the block lies below $\mu$. Their coupling is
stronger and their background smaller than above $\mu$ (medians $g^2=3.5t^2$ against $1.5t^2$, $B=1.2t$ against $2.3t$), and the
block places them more roughly, to a median $0.096t$ (90th percentile $0.33t$) in position and a weight ratio $w_{\rm LR}/w=2.2$
(10th--90th percentile 1.1--5.9), since $\varphi$ holds a smaller share (74\%, an effective number of composites 1.8). Each of
the 198 is a zero of $G_c$ between removal weight below and addition weight above, with no weight between it and $\mu$, as for the
164. For the 164 above $\mu$ the $2\times2$ block gives the position to a median of
$0.013t$ (90th percentile $0.08t$) and the content to a median ratio $w_{\rm LR}/w=0.95$ (10th--90th percentile 0.67--1.06); for the 18
within $0.2\pi$ of the antinode at $t'=-0.3t$ the median position error is $0.040t$ and the median content ratio 1.00. The share of $\varphi$ in the part orthogonal to $\tilde q$, $Z_\varphi/(1-w)$, is a
median 89\% (antinode 78\%), an effective number of composites $(1-w)^2/\sum_\alpha Z_\alpha^2=1.25$ (1.6).
The largest error, $0.26t$ ($s_{\rm LR}=0.60t$ against $s_1=0.34t$), is at the antinode at $x=1/16$ (twisted
$4\times4$ cluster, $(\tfrac13,\tfrac13)$, $U=8t$, $t'=-0.3t$), where $\varphi$ lies $0.45t$ above the factorized
electron--spin-excitation threshold and has $Z_\varphi/(1-w)=0.31$, with an effective number of composites of 7.2:
the weight of $\Sigma_{\tilde q}$ above the pole is spread over poles between $0.79t$ and $1.2t$, whose contribution
changes by $2.2t$ between $\mu$ and $s_1$, so the static $B$, taken at $\mu$, misplaces the pole.
The medians are $\varepsilon_\varphi=0.46t$ ($0.54t$ at the antinode), $g^2=1.5t^2$ ($1.7t^2$),
$\Delta=9.2t$ ($7.0t$) and $w=0.024$ (0.045). Position and content are uncorrelated [$\mathrm{corr}(\ln s_1,\ln w)=-0.02$; 0.29
at the antinode], and the position follows the composite level, with a linear regression slope of $s_1$ on $\varepsilon_\varphi$ across the poles of
0.54 (0.27 at the antinode); the regression compares different poles, for which the couplings and the other levels also vary,
while the partial derivative of Eq.~\eqref{eq:hf} holds them fixed.
Thirteen of the 362 poles, at $x=1/3$ and $3/8$, lie past the van Hove doping of the $U=0$ band, as do the 43 at $t'=0$
(Sec.~\ref{sec:pole}); without the thirteen these medians change by at most one unit in their last digit, and without the $t'=0$
poles as well the 156 below $\mu$ give a position error of $0.086t$, a weight ratio of 2.0 and a share of $\varphi$ of 77\%.
Leaving out the runs with a many-body gap below $0.02t$ or a known spin-multiplet ground state (from the spin spectra of the twisted
$4\times4$ cluster, and the 18-site quintet of Table~\ref{tab:content}) keeps 121 of the 164 poles above $\mu$ and leaves their
medians nearly unchanged: position error $0.014t$, weight ratio 0.94, share of $\varphi$ 89\%, and $\mathrm{corr}(\ln s_1,\ln w)=-0.05$.
Adding the later $U=12$ and $16t$ runs at $x=1/16$ and $1/8$ gives 400 poles, 194 above $\mu$, all with the same order, with median
position error $0.014t$, weight ratio 0.94 and share of $\varphi$ 89\%.

\paragraph{Partner and threshold.} For the comparison with the factorized electron--spin-excitation threshold of
Sec.~\ref{sec:repulsion}, $\varphi$ is taken at each momentum as the largest-residue pole of $\Sigma_{\tilde q}$ in $0<\omega\le1.5t$, so
no exact pole operator is needed, and $E_{\rm add}(\bm k)$ and $E_S(\bm q)$ are the lowest poles carrying at least 5\% of their
spectral weight at that momentum; the minimizing $\bm q$ generally differs from $\bm Q$. The antinodal Fermi-surface momenta are those
with the free band within $0.5t$ of its Fermi level and within $20^\circ$ of an axis, on all nine twists at $x=3/16$ and $1/4$ for
$U=8$, 12 and $16t$, on three twists at $x=1/16$ and $1/8$ for the same $U$ and on three at $x=3/8$ for $U=8t$. We keep the twists that
pass the gap cut and the momenta with a resolved threshold, and exclude the two runs whose ground state is a spin multiplet (a triplet
at twist $(1,1)\pi$ and $x=1/8$, $S=3$ at twist $(1/3,1)\pi$ and $x=3/8$), whose spin spectra are those of one member
(Appendix~\ref{app:numerics}).

\paragraph{Interaction dependence of the doped pole.} In the scan of Fig.~\ref{fig:level}(a), at $U=20t$ $\varphi$ lies $0.03t$ above
the threshold and $g^2=0.49t^2$, although the many-body gap is then only $0.021t$ and $f_1=0.45$. Over the scan the addition pole above
the pseudogap pole approaches the zero of $G_c$, its electron weight falling from $0.16$ to $0.013$, and at $U=20t$ the pseudogap mode
accounts for about 70\% of it [Eq.~\eqref{eq:Zh}]. The nearest removal pole, near $-0.3t$, behaves differently: its electron weight
falls from $0.041$ to $3.6\times10^{-4}$, the residue of the pole of $\Sigma_c$ just below it falls from $0.12$ to $5\times10^{-4}t^2$,
and the excitation becomes almost entirely that projected mode, its share rising from 76\% to 99.7\%, as the mode decouples from the
electron. In the Lanczos basis neither change weakens an early link: $b_1$, the smallest of $b_1,\dots,b_{19}$ at every $U$, goes from
$4.85$ to $4.38t$. These comparisons follow the nearest poles at each $U$ without establishing their adiabatic continuity. At $x=1/4$
(fixed twist and momentum) raising $U$ from $8t$ to $12t$ and $16t$ moves a pole from $+0.23t$ to $+0.09t$ and $+0.10t$, while $w$ stays
between 0.033 and 0.041.

\section{On-site content and the Fermi-level quasiparticle}
\label{app:composition}

\paragraph{The doorway structure fixes the on-site content.} By Eq.~\eqref{eq:Uud}, a state that the electron cannot reach has $u_e=u_d=u_q=0$. With $A_{AB}=-\mathrm{Im}\,G_{AB}(\bm k,\omega+i0^+)/\pi$, $A_o\equiv A_{oo}$ and
$y=(\omega+\mu-\varepsilon_{\bm k})/U$, every on-site fermion $f=\alpha e+\beta d$ ($\alpha$, $\beta$ complex and possibly $\bm k$-dependent) has
the electron's spectrum reweighted state by state,
\begin{eqnarray}
A_f&=&|\alpha(1-y)+\beta y|^2A_c,
\label{eq:Af}\\
A_e&=&(1-y)^2A_c,\quad A_d=y^2A_c,\nonumber\\
A_q&=&(1-2y)^2A_c,\quad A_{de}=y(1-y)A_c,
\label{eq:Aed}
\end{eqnarray}
and thus no weight where the electron has none and no pole on a surface of Green's function zeros; for $f=\tilde q$ this is
$G_{\tilde q}$ of Eq.~\eqref{eq:Gq}. At a quasiparticle pole
$\omega^*+\mu-\varepsilon_{\bm k}=\Sigma_c(\bm k,\omega^*)$, so the weight of $q$ relative to the electron and the $e/d$ amplitude ratio
$\rho=u_d/u_e$ are
\begin{eqnarray}
\frac{Z_q}{Z_c}&=&\Big(1-\frac{2\Sigma_c(\bm k,\omega^*)}{U}\Big)^2=\Big(\frac{1-\rho}{1+\rho}\Big)^2,\nonumber\\
\rho&=&\frac{\Sigma_c(\bm k,\omega^*)}{U-\Sigma_c(\bm k,\omega^*)},
\label{eq:rho}
\end{eqnarray}
with $\omega$, $\omega^*$ measured from $\mu$ and $\Sigma_c$ including its Hartree term. The composition of a pole thus
carries no information beyond $\Sigma_c$ there; Eq.~\eqref{eq:rho} holds on every converged Fermi-level pole of our clusters to
$6\times10^{-8}$.

\paragraph{The $q$ diagnostic.} In the two-impurity Anderson model \cite{ZhuZhu13}, with $q_{i\sigma}=f_{i\sigma}(2n_{i\nb}-1)$ as
the on-site candidate, the direct diagnostic of $q$ as the hidden fermion is the sign of the $e$--$d$ interference $A_{de}=(A_c-A_q)/4$, which there
changes at the Fermi level as the interimpurity exchange grows, $q$ carrying Fermi-level weight in the RKKY regime. In the Hubbard model the
doorway structure ties $q$ to the electron: by Eq.~\eqref{eq:Aed}, $A_{de}=y(1-y)A_c$ changes sign only for $\omega+\mu<\varepsilon_{\bm k}$ or
$\omega+\mu>\varepsilon_{\bm k}+U$, and $q$ cannot carry weight where the electron is suppressed. On the twisted $4\times4$ cluster at
$x=1/8$ and $t'=-0.3t$, $A_{de}(\bm k,0)>0$ at all 24 momenta with $\lambda_c>4$, and the weight of $q$ within $0.5t$ of the gap edge is $0.22$ of the
electron's ($0.14$ at the antinodal pole), within the range $Z_q/Z_c=0.12$--$0.28$ that Eq.~\eqref{eq:rho} gives for the Fermi-level amplitude ratio there, $\rho_F=0.40\pm0.09$ (40 poles within $0.3t$
of $\mu$ on nine twists). Unlike the impurity model, the lattice therefore hides the hidden
fermion from the spectrum of $q$, a reweighted electron: it appears only in the self-energy, through $\Sigma_{\tilde q}$.

\section{Hybridization and static level of the doorway \texorpdfstring{$\tilde q$}{q\textasciitilde}}
\label{app:epsq}

\paragraph{Hybridization.} Up to normalization, the part of $q$ orthogonal to the electron is that of $d$, $\delta d_{i\sigma}=d_{i\sigma}-m\,c_{i\sigma}$, with
$m=\langle n_{i\nb}\rangle=(1-x)/2$ and norm $m(1-m)$, so $\tilde q=\delta d/\sqrt{m(1-m)}$ [Eq.~\eqref{eq:qtilde}]. By
Eq.~\eqref{eq:comm} the part of $[c_{\bm k\sigma},H]$ orthogonal to $c_{\bm k\sigma}$ is $U\,\delta d_{\bm k\sigma}$, whose norm involves only on-site anticommutators, so $V^2=b_0^2=U^2m(1-m)$,
independent of $\bm k$ and $z$, also for the spin-averaged spectra at odd electron number.

\paragraph{Static level.} The level is the first moment
$\varepsilon_{\tilde q}(\bm k)=\langle\{[\tilde q_{\bm k\sigma},H-\mu N],\tilde q^\dagger_{\bm k\sigma}\}\rangle
=\langle\{[\delta d_{\bm k\sigma},H-\mu N],\delta d^\dagger_{\bm k\sigma}\}\rangle/[m(1-m)]$. With Eq.~\eqref{eq:dH0},
for $j\ne i$, $\langle\{[d_{i\sigma},H],d^\dagger_{j\sigma}\}\rangle=t_{ij}[\langle n_{i\nb}n_{j\nb}\rangle+\langle c^\dagger_{i\nb}c_{i\sigma}c^\dagger_{j\sigma}c_{j\nb}\rangle-\langle P^\dagger_jP_i\rangle]$,
a density, a spin-flip and a pair-hopping correlation ($P_i=c_{i\downarrow}c_{i\uparrow}$), so $\tilde q$ hops with
$\tilde t_{ij}=t_{ij}\Gamma_{ij}/[m(1-m)]$,
\begin{eqnarray}
\Gamma_{ij}&=&\langle n_{i\nb}n_{j\nb}\rangle-m^2+\langle c^\dagger_{i\nb}c_{i\sigma}c^\dagger_{j\sigma}c_{j\nb}\rangle-\langle P^\dagger_jP_i\rangle,\nonumber\\
\varepsilon_{\tilde q}(\bm k)&=&C+\frac{1}{m(1-m)}\sum_jt_{ij}\Gamma_{ij}\,e^{i\bm k\cdot(\bm r_i-\bm r_j)},
\label{eq:epsqbond}
\end{eqnarray}
with $C$ the on-site terms (checked to $10^{-14}$ on a $4\times2$ cluster). In a spin-rotation-invariant state
$\Gamma_{ij}=\langle\bm S_i\cdot\bm S_j\rangle+\tfrac14\langle n_in_j\rangle_c-\langle P^\dagger_jP_i\rangle$, which gives Eq.~\eqref{eq:epsqS}.
A classical N\'eel state at $m=\tfrac12$ has $\Gamma_{ij}=\mp m(1-m)$ on nearest- and next-nearest-neighbor bonds, so
$\varepsilon_{\tilde q}(\bm k)=C+\varepsilon_{\bm k+\bm Q}$.

\paragraph{Numerical level.} On every cluster $a_1(\bm k)$ is a tight-binding band on the bonds of the hopping to numerical precision. As in
Roth's two-pole theory \cite{Roth69,AvellaMancini98}, its $\bm k$ dependence is the hopping weighted by the equal-time correlations on the
bond; the Hubbard-I approximation, which neglects them, gives a flat level. Fitting $a_1=C+D\,F(\bm k)$, with $F(\bm k)$ the spin and charge
part of Eq.~\eqref{eq:epsqS}, on nine clusters from $x=0$ to $1/4$ gives $D=1.04$--$1.08$ and residuals below $0.015t$, the excess being
the pair term; the charge part is 2--15\% of the dispersion. At half filling the band is inverted, $a_1(\bm k)\approx-(1.1$--$1.2)\,
\varepsilon_{\bm k}$ at $U=8$--$12t$, close to the N\'eel limit, and lies within $0.13t$ of every dominant pole of $\Sigma_c$ within $1.5t$ of $\mu$ on the $4\times4$ cluster and
within $1.2t$ on the 18-site cluster (Fig.~\ref{fig:epsq}a). On doping it shifts up and flattens (Fig.~\ref{fig:epsq}b): at $x=1/9$--$1/8$ its center lies at $+3.0$--$3.7t$ and
its slope against $\varepsilon_{\bm k}$ is $-(0.46$--$0.80)$, falling to $-(0.33$--$0.52)$ for $x\ge1/4$.
The next link continues the fold at half filling: the static level of $\xi_2$ follows the band again,
$a_2(\bm k)\approx+0.7\,\varepsilon_{\bm k}$ at $U=8$--$12t$, so that the levels of $c$, $\tilde q$ and $\xi_2$ track $\varepsilon_{\bm k}$,
$\varepsilon_{\bm k+\bm Q}$ and $\varepsilon_{\bm k}$, as for successive transfers of $\bm Q$, and the weight $b_1^2$ of $\Sigma_{\tilde q}$
is largest on the magnetic zone boundary ($\approx22t^2$ where $\varepsilon_{\bm k}=0$ against $9$--$12t^2$ at the band edges, $U=8t$).
On doping the fold of $a_2$ is lost (slope $0$--$0.2$ against $\varepsilon_{\bm k}$ at $x=1/9$ and $1/8$).

\section{Real residues of the Green's function matrix}
\label{app:pt}

Let $\mathcal I$ be site inversion, $K$ complex conjugation in the occupation basis with $S_z$ quantization (not the physical time
reversal $i\sigma_yK$), and $\Theta=\mathcal IK$ (antiunitary).

\paragraph{Lemma.} For operators $A_{\bm k}$, $B_{\bm k}$ with $\Theta A_{\bm k}\Theta^{-1}=A_{\bm k}$ and $\Theta B_{\bm k}\Theta^{-1}=B_{\bm k}$, if $[\Theta,H]=0$ and the ground state is $\Theta$-invariant, then $G_{AB}(\bm k,z)=G_{BA}(\bm k,z)$.

\paragraph{Proof.} For the Fourier components of on-site fields with real coefficients, $\mathcal I$ and $K$ each map $o_{\bm k}\to o_{-\bm k}$, so
$\Theta o_{\bm k}\Theta^{-1}=o_{\bm k}$, for $e$, $d$, $c$ and $q$ alike, since $n_{\bm r\nb}$ sits on the site of $c_{\bm r\sigma}$.
Composites with real weights even under inversion are invariant too, such as $z_{\bm q}$, $f_{\bm q}$, $r_{\bm q}$
[Eq.~\eqref{eq:pfields}] and $x_o$, $x_s$, $s_f$ (Appendix~\ref{app:nbfields}); a
composite at a single offset $\bm d$ is not, since $\Theta$ maps it to the one at $-\bm d$. For $\Pi_E$ the projector on an eigenspace of $H$, antiunitarity gives
$X_E\equiv\langle0|B_{\bm k}\Pi_EA^\dagger_{\bm k}|0\rangle=X_E^*$, so every residue of $G_{AB}$ is real, and $G_{AB}=G_{BA}$ since
$G_{AB}(z)=G_{BA}(z^*)^*$.

\paragraph{Application.} For $A=e$ and $B=d$ the lemma gives $G_{ed}(\bm k,z)=G_{de}(\bm k,z)$: the matrix of Eq.~\eqref{eq:Ged} is
symmetric, and since $c_{\bm k\sigma}=e_{\bm k\sigma}+d_{\bm k\sigma}$ its off-diagonal element follows from three diagonal spectra,
\begin{equation}
G_{ed}=G_{de}=\tfrac12\big(G_c-G_{ee}-G_{dd}\big),
\label{eq:Ged_pol}
\end{equation}
the polarization identity of Sec.~\ref{sec:krylov}; the same holds for every pair of the $\Theta$-invariant fields above. For a
non-degenerate pole $u_d/u_e$ is thus real: $\rho$ in Eq.~\eqref{eq:rho} carries a sign but no phase. Single-offset composites enter
only through projections computed with complex amplitudes, which do not need the lemma.

Neither factor suffices alone: $K$ gives only $G_{AB}(\bm k)=G_{BA}(-\bm k)$, and $\mathcal I$ only $G_{AB}(\bm k)=G_{AB}(-\bm k)$. Every
Bravais-lattice torus is inversion symmetric, the hopping is real and inversion symmetric, a uniform
boundary twist is odd under both $\mathcal I$ and $K$, hence $\Theta$-even, and collinear $S_z$ order breaks physical time reversal but not
$\Theta$. Only the $\Theta$ invariance of the ground state can fail, in a degenerate ground manifold, one more reason to discard twists with a small
many-body gap.

\section{Sum rules of the chain}
\label{app:sumrules}

At fixed $\bm k$ and $\sigma$ the operators $\mathcal L^nc_{\bm k}$ span the Krylov space of the electron, finite on a cluster,
with dimension $D$ equal to the number of poles of $G_c$. In the metric $(A|B)$, $\mathcal L$ is Hermitian
(Appendix~\ref{app:numerics}), and in the basis $\xi_0=c_{\bm k}$, $\xi_1=\tilde q_{\bm k}$, \dots, $\xi_{D-1}$ it is the real symmetric
tridiagonal matrix $T$ of Eq.~\eqref{eq:cf}, $T_{nn}=a_n$, $T_{n,n+1}=b_n>0$. Its eigenvalues $\omega_j$ are the poles of $G_c$, and
its eigenvectors $\psi_j$ are orthonormal and complete,
\begin{equation}
\sum_n\psi_j(n)\psi_{j'}(n)=\delta_{jj'},\qquad\sum_j\psi_j(n)\psi_j(n')=\delta_{nn'}.
\label{eq:complete}
\end{equation}
The normalized eigenoperator $\Xi_j=\sum_n\psi_j(n)\xi_n$ is the excitation at $\omega_j$, and $Z_j^{(n)}=\psi_j(n)^2$ is the
weight of $\xi_n$ in it, also the residue at $\omega_j$ of the Green's function of $\xi_n$,
$G_{\xi_n}(\bm k,z)=\sum_jZ_j^{(n)}/(z-\omega_j)$. Equation~\eqref{eq:complete} gives two sum rules,
\begin{equation}
\sum_nZ_j^{(n)}=1,\qquad\sum_jZ_j^{(n)}=1.
\label{eq:Zsum}
\end{equation}
Each excitation is a unit-norm combination of the electron, the doorway and the composites behind it: at a pole at the Fermi
level $Z_c+Z_{\tilde q}+\sum_{n\ge2}Z^{(n)}=1$, with $Z_c=Z^{(0)}$ the quasiparticle weight. And the spectral weight of each chain
fermion, removal and addition together, is shared over the excitations and sums to one; with $\mu$ in the gap every excitation
below $\mu$ is a removal, so the part below $\mu$ is the occupation $\langle\xi_n^\dagger\xi_n\rangle$. The doorway chain, the matrix
$T'$ of $T$ without its first row and column, obeys the same rules: its eigenvalues are the poles $s_j$ of $\Sigma_c$, its
eigenvectors $\chi_j$ the normalized pole operators $\hat\Psi_j=\sum_{n\ge1}\chi_j(n)\xi_n$ of Sec.~\ref{sec:measures}, with
$R_j=b_0^2\chi_j(1)^2$, and its completeness at $n=1$ is Eq.~\eqref{eq:wj}. We write $Z_j^{(n)}=\chi_j(n)^2$ also for the content of
$\xi_n$ in $\hat\Psi_j$, so that $Z_j^{(1)}=w_j$; which chain is meant is clear from the pole.
Since $\psi_j(0)\neq0$ for every $j$, every pole of $G_c$ has $Z_c>0$; the zeros are instead the levels of $T'$, whose eigenvectors
have no electron content and with the electron form a second orthonormal basis, one electron and $D-1$ zeros against $D$ poles.
In this second basis the excitation at a pole $E$ of $G_c$ has the weights
\begin{equation}
Z_{\hat\Psi_j}=Z_c\,\frac{R_j}{(E-s_j)^2},\qquad Z_c^{-1}=1+\sum_j\frac{R_j}{(E-s_j)^2},
\label{eq:Zh}
\end{equation}
from Eq.~\eqref{eq:hidden_coupling} and $\mathcal Lc_{\bm k}=a_0c_{\bm k}-\sum_j\sqrt{R_j}\,\hat\Psi_j$; the second is normalization,
$Z_c+\sum_jZ_{\hat\Psi_j}=1$. A small electron weight can thus accompany either an appreciable coupling to a nearby projected mode
or a mode whose own coupling to the electron is small.

\paragraph{Luttinger count.} By the cofactor of the first element,
$G_c(\bm k,z)=\det(z-T')/\det(z-T)=\prod_j(z-s_j)/\prod_j(z-\omega_j)$, and since $T$ is an unreduced Jacobi matrix the zeros and
poles interlace strictly, $\omega_1<s_{(1)}<\omega_2<\cdots<s_{(D-1)}<\omega_D$ in energy order. With $N_<$ the number of negative eigenvalues (below $\mu$), the
signs of the two products then give (the limit from below, which also covers a pole or zero at $\mu$, such as the Mott zero at
particle--hole symmetry of Sec.~\ref{sec:chain})
\begin{equation}
\theta[G_c(\bm k,0^-)]=N_<(T)-N_<(T')\in\{0,1\}:
\label{eq:lcount}
\end{equation}
poles of $G_c$ below $\mu$ count $+1$ and zeros $-1$ because the zeros are the levels of the chain one site down.

\paragraph{Position of a pole of $\Sigma_c$.} In the basis of the poles $\varepsilon_\alpha$ of $\Sigma_{\tilde q}$, with residues
$g_\alpha^2$, the doorway chain $T'$ is a star: $\tilde q$, at $\varepsilon_{\tilde q}$, is coupled to each level $\alpha$ by $g_\alpha$,
and the levels are not coupled to each other. Its eigenvector at a pole $s$ of $\Sigma_c$ has content $w$ in $\tilde q$ and, from the
row of level $\alpha$, $Z_\alpha=wg_\alpha^2/(s-\varepsilon_\alpha)^2$ on level $\alpha$, with $w+\sum_\alpha Z_\alpha=1$ by
Eq.~\eqref{eq:Zsum}.
The $Z_\alpha$ and the chain contents $Z_n$ ($n\ge2$) divide the same part $1-w$ of the pole operator, by composite
level and by chain level; $Z_\varphi$ is not $Z_2$, since $\varphi$ itself is spread over many levels of the chain. Since
$G^{(1)\,-1}=z-\varepsilon_{\tilde q}-\Sigma_{\tilde q}$ [Eq.~\eqref{eq:Gq}] has the form of $G_c^{-1}$,
$w=[1-\partial_z\Sigma_{\tilde q}(\bm k,s)]^{-1}=[1+\sum_\alpha g_\alpha^2/(s-\varepsilon_\alpha)^2]^{-1}$ is the quasiparticle
weight of $G^{(1)}$ at its pole $s$, the counterpart of $Z_c$ in Eq.~\eqref{eq:Zh}; it is a content of the pole operator, not a
spectral weight of the full $G_{\tilde q}$, which has no pole at $s$. By the Feynman--Hellmann theorem the derivative of $s$ with respect to an element of $T'$ is the expectation
value of the derivative of $T'$ in this eigenvector, so
\begin{equation}
\frac{\partial s}{\partial\varepsilon_{\tilde q}}=w,\qquad\frac{\partial s}{\partial\varepsilon_\alpha}=Z_\alpha,\qquad
\frac{\partial s}{\partial g_\alpha^2}=\frac{w}{s-\varepsilon_\alpha}.
\label{eq:hf}
\end{equation}
Their sum, $\partial s/\partial\varepsilon_{\tilde q}+\sum_\alpha\partial s/\partial\varepsilon_\alpha=w+\sum_\alpha Z_\alpha=1$, is fixed,
since shifting every level shifts $s$ by the same amount. At fixed couplings a change of
the levels therefore moves the pole by $ds=w\,d\varepsilon_{\tilde q}+\sum_\alpha Z_\alpha\,d\varepsilon_\alpha$, an average with
nonnegative weights, and $|ds|\le w|d\varepsilon_{\tilde q}|+(1-w)\max_\alpha|d\varepsilon_\alpha|$: for $w\ll1$ the pole moves with
the composite levels, mostly with $\varphi$, and $\tilde q$ enters only with content $w$. A stronger coupling to a level above the
pole lowers it, the level repulsion of Eq.~\eqref{eq:lr}. Across changes of $U$, $x$ or $t'$ the couplings change as well, so the
slope of $s$ against $\varepsilon_\varphi$ across poles (Appendix~\ref{app:checks}) is not $Z_\varphi$.

\paragraph{Generality.} Nothing above uses the form of the Hubbard interaction. For any Hamiltonian and any starting fermion, in the
metric $(A|B)=\langle\{A,B^\dagger\}\rangle$, in which $\mathcal L$ is Hermitian, the Lanczos recursion gives a real symmetric
tridiagonal $T$ whose first link leads to a doorway, the normalized part of $\mathcal Lc_{\bm k}$ orthogonal to the electron; what the
Hubbard model adds is that this doorway is on site [Eq.~\eqref{eq:comm}]. With several orbitals per cell, such as copper and oxygen in the
three-band model, the recursion starts from the block of orbitals at $\bm k$, and $a_n$, $b_n$ become matrices: $G$ is a matrix
continued fraction, $\psi_j(n)$ a vector on the block, and $Z_j^{(n)}=|\psi_j(n)|^2$. Completeness still gives
Eqs.~\eqref{eq:complete}--\eqref{eq:lcount}: every excitation has unit total weight, each block column sums to the number of its
orbitals, and the count of Eq.~\eqref{eq:lcount}, through $\det G=\det(z-T')/\det(z-T)$, runs from 0 to that number. The sum rules are
exact on every cluster and for every interaction; only the composition of the chain operators is model specific.

\section{Neighbor-dressed fields and higher Krylov levels}
\begin{table*}[t]
\centering\small
\begin{tabular}{llccccccccccc}
\toprule
$x$, $t'/t$ & $\bm k/\pi$ & $s_1$ & $f_1$ & $R_1/V^2$ & $+z_{\bm Q},f_{\bm Q}$ & spin & charge & two-site & three-site & $c_{\rm sp}$ & $\{e,d,c_{\rm sp}\}$ & $c_{\rm sp}$ on site\\
\midrule
\multicolumn{13}{l}{$4\times4$, $(\tfrac13,\tfrac13)$ twist}\\
$0$, $-0.3$   & $(0.08,-0.92)$ & $-0.58$ & 0.98 & 0.43 & 0.81 & 0.99 & 0.98 & 0.99 & --   & 0.86 & 0.98 & 0.78\\
$1/8$, $-0.3$ & $(0.08,-0.92)$ & $+0.14$ & 0.81 & 0.04 & 0.39 & 0.91 & 0.87 & 0.92 & 0.95 & 0.55 & 0.87 & 0.59\\
$1/8$, $0$    & $(0.08,-0.92)$ & $+0.44$ & 0.41 & 0.02 & 0.39 & 0.87 & 0.79 & 0.89 & 0.92 & 0.44 & 0.78 & 0.58\\
$1/8$, $-0.3$ & $(0.58,0.58)$ & $-0.48$ & 0.52 & 0.03 & 0.31 & 0.63 & 0.39 & 0.64 & 0.77 & 0.30 & 0.37 & 0.47\\
$1/8$, $0$    & $(0.58,0.58)$ & $-0.56$ & 0.50 & 0.04 & 0.29 & 0.62 & 0.46 & 0.63 & 0.75 & 0.35 & 0.43 & 0.46\\
$1/8$, $0$    & $(0.45,0.60)$ & $-0.13$ & 0.74 & 0.03 & 0.41 & 0.81 & 0.66 & 0.83 & 0.90 & 0.47 & 0.64 & 0.46\\
\midrule
\multicolumn{13}{l}{18-site cluster}\\
$0$, $-0.3$   & $(1,0)$       & $-0.95$ & 0.92 & 0.40 & --   & --   & --   & --   & --   & 0.80 & 0.93 & 0.79\\
$1/9$, $0$    & $(1,0)$       & $+0.13$ & 0.88 & 0.06 & --   & 0.94 & 0.91 & 0.96 & 0.97 & 0.61 & 0.90 & 0.58\\
$1/9$, $0$    & $(0.78,0.44)$ & $-0.32$ & 0.71 & 0.05 & --   & 0.78 & 0.58 & 0.81 & 0.90 & 0.41 & 0.54 & 0.52\\
$1/9$, $-0.3$ & $(0.89,0.22)$ & $-0.52$ & 0.65 & 0.07 & --   & 0.82 & 0.66 & 0.84 & 0.91 & 0.44 & 0.62 & 0.63\\
$1/3$, $-0.3$ & $(1,0)$       & $-0.04$ & 0.64 & 0.01 & --   & 0.94 & 0.90 & 0.95 & 0.96 & --   & --   & --  \\
\bottomrule
\end{tabular}
\caption{Operator content of the dominant low-energy pole of $\Sigma_c$ ($U=8t$; $s_1$ in units of $t$). Columns 5--10: content in
$\mathrm{span}\{e,d\}$ ($=R_1/V^2$); with $z_{\bm Q},f_{\bm Q}$ added; with all two-site spin composites; with all two-site charge
composites instead; with all two-site composites; and with all three-site composites $[O,H]$ added as well. Columns 11--13: content in
the split electron $c_{\rm sp}$, Eq.~\eqref{eq:qsplit} [$=w_{\rm sp}$, Eq.~\eqref{eq:wsplit}]; in $\mathrm{span}\{e,d,c_{\rm sp}\}$; and the
fraction of $c_{\rm sp}$ itself in $\mathrm{span}\{e,d\}$. The 18-site cluster lacks $\bm Q$ (column 6), and its half-filling row would need
the momentum-sector projection for columns 7--10; in the $4\times4$, $x=0$ row the two-site content is already 0.99. 18-site cluster: boundary
condition $(+,-)$, $(+,+)$ in the fourth row; the $x=1/3$ ground state is a spin quintet (gap $0.026t$), for which the split-electron columns
were not computed. That doping is past the end of the antinodal suppression (Sec.~\ref{sec:pole}), and its pole,
$0.04t$ from $\mu$ in a ground state with a small many-body gap, is listed for its content, not as a pseudogap pole. $4\times4$: the $(0.45,0.60)$ row is on the $(0.2,0.4)$ twist; the $(\tfrac13,\tfrac13)$ twist at
$t'=0$ has a many-body gap of $0.019t$.}
\label{tab:content}
\end{table*}

\label{app:nbfields}

The $s$-wave neighbor composites $x_{o,j\sigma}=c_{j\sigma}\langle2n_{j+\delta,\nb}-1\rangle_\delta$,
$x_{s,j\sigma}=c_{j\sigma}\langle2n_{j+\delta,\sigma}-1\rangle_\delta$ and $s_{f,j\sigma}=\langle c_{j\nb}S^{\mp}_{j+\delta}\rangle_\delta$, with
$\langle\cdots\rangle_\delta$ the average over the four nearest neighbors, span the composite operator method's third field $c_s$
\cite{Avella14}, and $x_o$, $x_s$ the dark fermion of Ref.~\cite{ImadaSuzuki19} with bond-independent weights and no doublon
term. With $\{e,d,x_o,x_s,s_f\}$ the median of
$\lambda_r/\lambda_c$ stays at $0.5$--$1.1$ at every doping ($2.5$ at $x=1/4$, $t'=-0.3t$; Fig.~\ref{fig:closure}a), against $0.05$--$0.21$
at half filling, whichever band $\Sigma_r$ is projected on. Only at the hottest antinodal point (sheared cluster, $x=1/8$, $t'=-0.3t$,
$\lambda_c=12.4$, many-body gap $0.013t$) does $\lambda_r$ drop, from $5.0$ to $1.9$; the spin composites at $(\pm\tfrac34,1)\pi$ do better, and the split electron
better still (Sec.~\ref{sec:extended}). These
fields are not a subset of $\mathcal K_3$, which contains only the sum of the composites of Eq.~\eqref{eq:dH0} with the weights
$t_{\bm\delta}e^{-i\bm k\cdot\bm\delta}$, uniform on nearest-neighbor bonds only at $\bm k=0$ and $(\pi,\pi)$.
The $d_{x^2-y^2}$ combinations, with weights $+1$ on $x$ and $-1$ on $y$ bonds, are no new test. Centered on the electron they
carry the form factor $\cos q_x-\cos q_y$ in the fluctuation momentum $\bm q$, which vanishes at $(\pi,\pi)$, and on the zone
diagonal they are odd under the mirror $x\leftrightarrow y$, under which $c_{\bm k}$ is even, so they do not couple to the electron
there. Near $(\pi,0)$, where $e^{-i\bm k\cdot\bm\delta}$ is $-1$ on $x$ and $+1$ on $y$ bonds, the $d$-wave fields centered on the
fluctuation are the $s$-wave fields above, which contain the $d$-wave pair-dressed hole
$c^\dagger_{j\nb}\sum_{\bm\delta}\pm(c_{j\uparrow}c_{j+\bm\delta,\downarrow}-c_{j\downarrow}c_{j+\bm\delta,\uparrow})$, and those centered
on the electron are the channels of $\mathcal K_3$. On the $4\times4$ cluster ($x=1/8$, $t'=-0.3t$) the electron-centered $d$-wave
fields raise the content of the antinodal pole only from 4\% ($\{e,d\}$) to 5\%, against 33\% for $x_o$, $x_s$, $s_f$ and 31\% for
the $d$-wave fields centered on the fluctuation, and leave the nodal pole unchanged (3\%).
The dark fermion of Ref.~\cite{ImadaSuzuki19} itself [their Eqs.~(33) and (34)] dresses the electron with the densities of a
neighbor only, $c_{j\sigma}\sum_{\bm\delta}\big(g_{\bm\delta}-\alpha_{\bm\delta}n_{j+\bm\delta,\nb}-\beta_{\bm\delta}n_{j+\bm\delta,\sigma}
+\gamma_{\bm\delta}n_{j+\bm\delta,\uparrow}n_{j+\bm\delta,\downarrow}\big)$, without a spin flip. With each bond weighted independently it
carries 16\% of the antinodal pole, and 5--19\% of the doped 18-site poles of Table~\ref{tab:content}, and the doublon term $\gamma$
adds nothing; as many spin composites $c_{j\sigma}S^z_{j+\bm\delta}$ and $c_{j\nb}S^{\mp}_{j+\bm\delta}$ carry about twice as much at
every one of these poles (32\% and 17--42\%). The nearest-neighbor content is carried by the spin flip: the term $\kappa_{\bm\delta}$
that Ref.~\cite{Ido20} adds to the dark fermion [their Eqs.~(27)--(29)] raises it to 33\% (19--43\%).
Over the twisted $4\times4$ cluster ($t'=-0.3t$, $x=1/8$--$3/8$, three twist classes, all $\bm k$) the dark fermion carries
6--17\% of the poles with single-pole share $\ge0.4$ and its extension 9--42\%; only at one twist at $x=1/4$, where a single
coherent pole carries $\Sigma_c$, do the nearest-neighbor composites nearly absorb it (88\%). The doublon--holon exciton of
Ref.~\cite{ImadaSuzuki19} [their Eq.~(24)] does not help either: dressing the electron with it on the bonds next to the electron
adds 1--4\% to the two-site content of every pole at $x=1/8$ (1--6\% with the other doublon and holon projections), less at
every pole than as many spin-flip composites on neighboring sites (2--16\%).

The weak poles away from the antinode (Sec.~\ref{sec:spread}) need larger composites still. On the $(\tfrac13,\tfrac13)$ twist at
$x=1/8$ ($t'=-0.3t$) we take the strongest pole of $\Sigma_c$ at each of the ten momenta (two at $(-0.92,-0.42)\pi$) and dress the
electron at site $j$ with particle--hole pairs $c^\dagger_{a\sigma}c_{b\sigma'}$, densities or spin flips. Every one-pair composite
$c^\dagger_{a\sigma}c_{b\sigma'}c_{j\sigma''}$ on the cluster, at any range, adds only 2--10\% to the two-site content. With two pairs on
up to three sites as well, spin flips on two neighboring sites most of all, and the dark fermion and the exciton dressing above
included (1032 composites), the three strong poles, at the antinode, near $(\tfrac12,\tfrac12)\pi$ and near $\Gamma$, reach 88--97\%,
but the five weakest, which lie near the energy of an electron at $\bm k-\bm q$ plus a spin excitation at $\bm q$, stay at 51--60\%.
Three further families add a few percent each: spin strings over four sites along nearest-neighbor paths together with the
electron dressed by exchange on bonds away from $j$ (7--10\%), the commutators with $H$ of the two-site spin-flip strings (2--4\%),
and products of the electron at $\bm k-\bm q$ and the spin at $\bm q$, over all $\bm q\ne0$, each with up to two commutators with
$H$ (3--5\%). With all of them (1786 composites, 1395 independent) the five weakest poles reach 64--72\% and the strong ones
93--98\%: about a third of each weak pole lies outside, and no one family carries most of it. Table~\ref{tab:fields} lists every set we tested at this point, with its content in the antinodal, the other strong and the
scattering poles.

\begin{table*}[t]
\centering\small
\begin{tabular}{llrccc}
\toprule
Set & Fields added & $n$ (rank) & AN & strong & scattering\\
\midrule
$\{e,d\}$ & on site, Eq.~\eqref{eq:ed} & 2 & 0.04 & 0.01--0.03 & 0.01--0.03\\
$+c_{\rm sp}$ & split electron, Eq.~\eqref{eq:qsplit} & 3 & 0.87 & 0.37--0.44 & 0.01--0.22\\
$+z_{\bm Q},f_{\bm Q}$ & Eq.~\eqref{eq:pfields} at $\bm Q$ & 4 & 0.39 & 0.05--0.31 & 0.01--0.12\\
$+x_o,x_s,s_f$ & $s$-wave nearest-neighbor averages & 5 & 0.33 & 0.03--0.18 & 0.01--0.08\\
$+$dark fermion & $c_{j\sigma}n_{j+\bm\delta,\sigma'}$, $c_{j\sigma}n_{j+\bm\delta,\uparrow}n_{j+\bm\delta,\downarrow}$ per bond \cite{ImadaSuzuki19} & 14 & 0.16 & 0.02--0.09 & 0.01--0.05\\
$+$nearest-neighbor spin & $c_{j\sigma}S^z_{j+\bm\delta}$, $c_{j\nb}S^\mp_{j+\bm\delta}$ per bond & 10 & 0.32 & 0.03--0.18 & 0.01--0.08\\
$+$dark fermion, $\kappa$ & dark fermion and $c_{j\nb}S^\mp_{j+\bm\delta}$ \cite{Ido20} & 18 & 0.33 & 0.04--0.18 & 0.01--0.09\\
\midrule
$W$ & $c_{j\sigma}n_{l\sigma'}$, $c_{j\nb}S^\mp_l$, $c^\dagger_{l\nb}c_{j\uparrow}c_{j\downarrow}$, every $l\ne j$ & 62 (60) & 0.92 & 0.58--0.64 & 0.21--0.40\\
$W+[W,H]$ & three-site composites $H$ generates from $W$ & -- & 0.95 & 0.77$^a$ & --\\
$W+W_5$ & two pairs on two sites: $d_{j\sigma}n_{l\sigma'}$, $d_{j\sigma}S^\mp_l$, \dots & 152 (148) & 0.95 & 0.77--0.80 & 0.30--0.44\\
$W+P_1$ & every one-pair composite $c^\dagger_{as}c_{bs}c_{j\sigma}$ & 558 (375) & 0.94 & 0.67--0.71 & 0.29--0.48\\
$W+P_2^{\rm s}$ & spin-flip strings $c_{j\sigma}S^\pm_aS^\mp_b$, $c_{j\nb}S^\mp_an_b$ on three sites & 206 (168) & 0.94 & 0.66--0.75 & 0.33--0.49\\
$W+P_3$ & electron dressed by the doublon--holon exciton \cite{ImadaSuzuki19} & 206 (198) & 0.93 & 0.63--0.66 & 0.23--0.43\\
$W+C$ & products $(\mathcal L^{l}c_{\bm k-\bm q})(\mathcal L^{l'}S_{\bm q})$, $l,l'\le2$, every $\bm q\ne0$ & 332 (292) & 0.97 & 0.86--0.87 & 0.39--0.54\\
\midrule
$A=W+W_5+P_1+P_2+P_3$ & $P_2$: $P_2^{\rm s}$ and the charge strings $c_{j\sigma}n_an_b$ & 1032 (780) & 0.97 & 0.88--0.89 & 0.51--0.60\\
$A+P_4$ & strings over four sites along nearest-neighbor paths & 1212 (954) & 0.97 & 0.90 & 0.55--0.64\\
$A+P_B$ & exchange $\bm S_a\cdot\bm S_b$ of a distant bond & 1192 (940) & 0.98 & 0.89--0.90 & 0.54--0.65\\
$A+[P_2^{\rm s},H]$ & commutators of the spin-flip strings & 1176 (888) & 0.97 & 0.89 & 0.52--0.63\\
$A+C$ & products as above & 1302 (953) & 0.98 & 0.90--0.91 & 0.53--0.64\\
all of the above & & 1786 (1395) & 0.98 & 0.93 & 0.64--0.72\\
\bottomrule
\end{tabular}
\caption{Field sets projected on the pole operators of $\Sigma_c$: content (squared norm of the projection relative to the pole's own) at
the 11 strongest poles of the twisted $4\times4$ cluster [$(\tfrac13,\tfrac13)$ twist, $x=1/8$, $U=8t$, $t'=-0.3t$; one per momentum,
two at $(-0.92,-0.42)\pi$]. AN: the antinodal pole, $(0.08,-0.92)\pi$, single-pole share $0.81$; strong: the other two with share
$\ge0.3$, at $(0.58,0.58)\pi$ and $(0.08,0.08)\pi$; scattering: the five with the lowest content, at $(-0.92,-0.42)\pi$ (two poles),
$(-0.42,-0.42)\pi$, $(0.58,-0.92)\pi$ and $(-0.92,-0.92)\pi$, $0.6$--$1.1t$ from $\mu$ (four below), near the energy of an electron at
$\bm k-\bm q$ plus a spin excitation at $\bm q$ (Sec.~\ref{sec:spread}); the remaining three, at $(0.58,-0.42)\pi$, $(0.08,-0.42)\pi$ and
$(0.08,0.58)\pi$, lie in between. Every set contains $e$ and
$d$. Spin-up removal, $j$ the site of the electron, $\bm\delta$ a nearest-neighbor offset, $l$, $a$, $b$ other sites, $\mathcal L=[\,\cdot\,,H-\mu N]$;
$n$ is the number of fields on 16 sites and, in parentheses, the rank of their Gram matrix (fields rescaled to unit norm,
eigenvalues below $10^{-8}$ of the largest dropped; the same at every momentum within one); the 1395 independent fields of the last row compare with the $1.5\times10^7$ dimensions
that the images $\Psi_j|\psi_0\rangle$, $\Psi_j^\dagger|\psi_0\rangle$ of a pole operator can span at its momentum. $^a$Computed for the AN pole and the pole at $(0.58,0.58)\pi$ only.}
\label{tab:fields}
\end{table*}

The complete levels follow from the continued fraction of $G_c$ (Table~\ref{tab:ladder}). The half-filling alternation is that of the
dimerized auxiliary chain of Ref.~\cite{Sen20} ($b_1/b_2=0.5$--$0.7$ for $U\ge8t$); on doping the low-energy self-energy is not generated
by a short continued fraction.

\section{Spin-fluctuation forms of the self-energy}
\label{app:bubble}

From the exact cluster spectra we built the one-loop composite as a spectral density and its Hilbert transform,
\begin{equation}
\begin{aligned}
A_\Pi(\bm k,\omega)&=\frac1N\sum_{\bm q}\int_0^\infty\!d\nu\,B(\bm q,\nu)\big[A_+(\bm k-\bm q,\omega-\nu)\\
&\qquad+A_-(\bm k-\bm q,\omega+\nu)\big],\\
\Pi(\bm k,z)&=\int\!d\omega\,\frac{A_\Pi(\bm k,\omega)}{z-\omega},
\end{aligned}
\label{eq:bubble}
\end{equation}
of the exact spin (or charge) structure factor $B$ of the cluster with the addition and removal parts $A_\pm$ of an electron line, either
the exact electron spectral function $A_c$ or the free band at the same density; the latter is the phenomenological spin-fermion form. We compared three forms of $\Sigma_c$ with the exact one: the decoupled form $g_{\rm sf}^2\Pi$, the chain
$V^2/(z-\varepsilon_{\tilde q}-g'^2_{\rm sf}\Pi)$, with couplings fitted or fixed at each $\bm k$ by $g_{\rm sf}^2\!\int\!A_\Pi=V^2$ and
$g'^2_{\rm sf}\!\int\!A_\Pi=b_1^2$, and the static level $V^2/(z-\varepsilon_{\tilde q})$ alone. The error is the relative $L^2$ deviation of $G_c$ over all $\bm k$ and a
logarithmic grid of imaginary frequencies $0.05t\le w\le20t$; on this measure $\Sigma_c=0$ has an error of $1.4$--$27$ and $G_c=0$ has
$1$. We used $U=8t$, the $4\times4$ and sheared clusters at $0\le x\le1/4$ for the decoupled forms, and the twisted $4\times4$
cluster at $x=1/16$--$3/8$ for the composite closure.

\paragraph{Half filling.} The static $\tilde q$ alone reproduces $G_c$ to $0.28$--$0.31$. With the exact $A_c$ in the bubble no coupling
does better than $0.82$. With the free band and the sum-rule coupling, which leaves no free parameter, the bubble reaches $0.31$ on the
$4\times4$ cluster with $t'=0$, where $S(\bm q)$ is concentrated at $\bm Q$ [$S(\bm Q)=3.8$ against a median of $0.5$] and both forms reduce
to the spin-density-wave one. On the same cluster with $t'=-0.3t$, $S(\bm q)$ is unchanged and $\tilde q$ still gives $0.31$. The bubble
falls to $0.68$ if the free band keeps its own Fermi level, but recovers $0.37$ ($0.32$ with $g_{\rm sf}$ fitted) once it is placed at the exact
electron level $\varepsilon_{\bm k}+\tfrac U2(1-x)-\mu$, which $t'$ moves off zero ($0.38t$). On the sheared cluster with $t'=-0.3t$, where
$S(\bm q)$ is spread over the four momenta nearest $\bm Q$, the same placement leaves $0.83$ ($0.62$), and no constant shift brings it
below $0.6$: the bubble turns the spread of $S(\bm q)$ into a smeared gap, $\tilde q$ into one pole at the averaged energy
[Eq.~\eqref{eq:epsqS}]. The two-particle self-consistent form \cite{VilkTremblay97}, with $U_{\rm sp}$ and $U_{\rm ch}$ fixed by the exact local
moment and charge fluctuation, does not open the Mott gap on these clusters (error $1.7$--$12$); on 16 sites, however, its free-band
susceptibility is dominated by discrete level spacings, so this does not test the method in the thermodynamic limit.

\paragraph{Doped clusters.} No decoupled form is quantitative with either electron line (errors $0.5$--$1.0$): $\Sigma_c\simeq g_{\rm sf}^2\Pi$
requires $g_{\rm sf}^2\approx0.3$--$12V^2$, depending on the electron line and the cluster, and then overestimates the low-energy self-energy
across the zone 2- to 18-fold. The coupling-free comparison of centroids, the first moments of $-\mathrm{Im}\,\Sigma$, is clearer. From
$x=1/8$ on, the spin bubble lies within $0.5$--$1.4t$ of the centroid of $\Sigma_{\tilde q}$ but $1.6$--$3.1t$ from that of $\Sigma_c$, which
is $\varepsilon_{\tilde q}$ (at $x=1/16$ it is $1.4t$ from both): the spin fluctuation fits the second link, as the projection
suggested. And $\Sigma_{\tilde q}$ is $1.3$--$4$ times more concentrated at low energy than the bubble, so the second-link composite is again
correlated rather than a decoupled electron and spin fluctuation, as $\varphi$, near or below the factorized electron--spin-excitation threshold near the antinode, shows (Sec.~\ref{sec:repulsion}); this is why dressing $\tilde q$ with the bubble improves on the static level
at some dopings but never brings the error below $0.5$.

\paragraph{Composite closure.} The failure lies in the decoupling, not in the composites. We projected the electron's dynamics onto
$c$, $d$ and the composites $c_{j\uparrow}n_l$ and $c_{j\uparrow}S^z_l+c_{j\downarrow}S^-_l$, the charge and spin-doublet dressings of an
electron at $\bm r_j$ by site $\bm r_l$, at all offsets $\bm r_l-\bm r_j$ (32 operators at each $\bm k$), keeping their exact equal-time
matrices $\langle\{a,b^\dagger\}\rangle$ and $\langle\{[a,H-\mu N],b^\dagger\}\rangle$; this is the static level of the chain in a composite
basis. On the twisted $4\times4$ cluster with $t'=-0.3t$ and $x=1/16$--$3/8$ (14 boundary conditions, same error measure) it gives
errors of $0.12$--$0.66$ (median $0.35$, largest at $x=1/16$). The bubble with the exact electron line and sum-rule couplings gives
$0.6$--$1.3$ on the electron and $0.5$--$1.7$ in $\Sigma_{\tilde q}$ on the 11 of these clusters where we computed it, the static $\tilde q$ $0.8$--$2.1$, and the
electron chain cut at the same rank $0.2$--$2.2$, worse than the composites on 13 of the 14. Moving the bubble one level down, into
the self-energy of $\xi_2$ below the exact $a_2$ and $b_2^2$, lowers its error to $0.48$--$0.95$, and a single featureless level with the
exact center and rms width of the propagator it replaces does better still ($0.37$--$0.81$ for a Lorentzian with that rms width as its
half width; a Gaussian or semicircle gives nearly the same, since
$b_2\approx6.5t$ makes the levels below $\tilde q$ act as a wide-band bath). Near $\mu$ the order reverses: such a bath overestimates
$\lambda_c$ about threefold and the bubble one level down about fourfold, whereas the bubble in $\Sigma_{\tilde q}$ is within a
factor 1.6 (closer on all 11 clusters) and the composites within 5\% (medians, Table~\ref{tab:closurebench}). What the bubble seems to capture is the suppression
of scattering near $\mu$, and only when placed directly below the doorway; none of these forms, the composites included, places the strong near-$\mu$ poles of
$\Sigma_c$ (at most 11\% within $0.25t$ and a factor 2 in height). Within the composite space $\tilde q$ couples
$77$--$85\%$ of its weight to the spin dressing by the nearest neighbors. Replacing the exact norms by their two-site factorization,
as a decoupled bubble does, loses most of the low-energy weight of $\Sigma_{\tilde q}$ (median $\lambda_{\tilde q}=3.2$ against the
exact $10.3$ on a 10-site cluster at $x=0.2$): the missing correlations involve three sites, a hole and the spins on both sides of
it, which are antiferromagnetically correlated across the hole at twice the bulk value
($\langle\bm S\cdot\bm S\rangle=-0.087$ against $-0.040$). No model of the composite block with a few fitted levels and hoppings
survives a change of boundary condition. A closure can thus fit $G_c$ over a broad frequency range and still miss the low-energy
self-energy: the error in $G_c$ and the low-energy slope rank the forms differently (Table~\ref{tab:closurebench}).

\begin{table}[ht]
\centering\small
\begin{tabular}{lcc}
\toprule
form & error in $G_c$ & $\lambda_c/\lambda_c^{\rm exact}$\\
\midrule
static $\tilde q$ ($\Sigma_{\tilde q}=0$) & 0.84--2.07 (1.07) & 0.44\\
bubble in $\Sigma_c$ & 0.61--1.32 (1.10) & --\\
bubble in $\Sigma_{\tilde q}$ & 0.51--1.66 (1.14) & 1.6\\
bubble one level down & 0.48--0.95 (0.84) & 4.3\\
featureless level one level down & 0.37--0.81 (0.65) & 3.2\\
composites (32 per $\bm k$) & 0.12--0.66 (0.32) & 0.95\\
\bottomrule
\end{tabular}
\caption{Closures of the chain on the 11 twisted $4\times4$ runs ($U=8t$, $t'=-0.3t$, $x=1/16$--$3/8$) for which all forms were
computed. Error in $G_c$: relative $L^2$ deviation over all $\bm k$ and $0.05t\le w\le20t$ (Appendix~\ref{app:bubble}), range over
runs (median). $\lambda_c/\lambda_c^{\rm exact}$: low-energy slope ($w_0=0.3t$) of the resulting $\Sigma_c$ relative to the exact one,
median over runs of the median over $\bm k$, taken on the logarithm. Bubbles: exact spin structure factor and electron spectral
function, sum-rule coupling. Featureless level: a Lorentzian centered at the exact first moment of the propagator it replaces, with
that propagator's exact rms width as its half width (a Lorentzian has no finite rms width of its own); a Gaussian or semicircle with
the same center and rms width gives $0.32$--$0.95$ and $0.38$--$0.84$.}
\label{tab:closurebench}
\end{table}

On these clusters spin fluctuations thus appear to couple through $\tilde q$ rather than directly to the electron: at half filling the
static doorway level, with no free parameter, matches or beats the bubble, and at finite doping the bubble fits the second link best.
No placement of a decoupled spin-fluctuation vertex, in $\Sigma_c$, $\Sigma_{\tilde q}$ or one level lower, is quantitative once the
system is doped; the equal-time correlations of the composites fix the low-energy slope but not the strong poles near $\mu$.

\section{Robustness and doping dependence of the low-energy measures}
\label{app:robust}

The low-energy measures of Sec.~\ref{sec:measures} depend on a probe width $w_0$, a window $\Lambda$, a broadening $\eta$ and a cutoff
on the many-body gap. Tables~\ref{tab:robust_closure} and \ref{tab:robust_tw} repeat the main tests over a range of each; the values
quoted in the text use $w_0=0.3t$, $\Lambda=0.5t$, $\eta=0.1t$ and a gap of at least $0.02t$.

\begin{figure*}[t]
\centering
\includegraphics[width=0.8\textwidth]{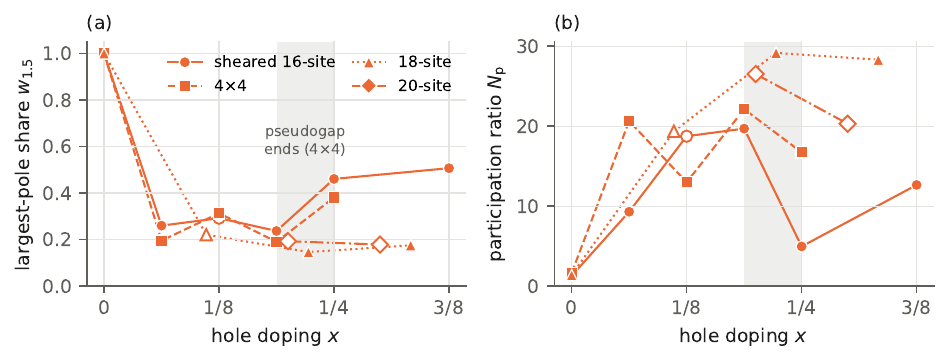}
\caption{Coherence of the low-energy electron self-energy versus hole doping, $U=8t$, $t'=-0.3t$. (a) Largest-pole share $w_{1.5}$, the largest residue over the
summed residues of the poles of $\Sigma_c$ within $1.5t$ of $\mu$. (b) Participation ratio $N_{\rm p}=(\sum_jc_j)^2/\sum_jc_j^2$ of the
pole contributions $c_j=R_j/(s_j^2+w_0^2)$ to the low-energy slope $\lambda_c=\sum_jc_j$ ($w_0=0.3t$), the effective number of poles
that make the slope; $n$ equal poles give $N_{\rm p}=n$ (Sec.~\ref{sec:spread}). Both are medians over all momenta (and over the twists of the $4\times4$ cluster, three at $x=1/16$, nine at $x=1/8$
and eight at $x=3/16$ and $1/4$, leaving out twists with a many-body gap below $0.02t$, or over the boundary conditions of the 18-site
cluster, three at $x=1/9$ and four at $x=2/9$ and $1/3$, and of the 20-site cluster, the three inequivalent ones at $x=1/5$ and $3/10$; the sheared cluster has one boundary condition, $(-,+)$,
periodic at $x=0$ and $3/8$); a single coherent pole gives 1 in both. Open symbols: many-body gap below
$0.02t$. Where the ground state is a spin multiplet (on 18 sites a triplet at $x=2/9$ and a quintet at $x=1/3$, two boundary conditions
each; on 20 sites a triplet at $x=3/10$, one boundary condition), those runs average over the degenerate multiplet with equal weights, the $T\to0$ limit of the thermal state and the only
spin-rotation-invariant choice. The $4\times4$ cluster at $x=3/8$ is omitted: one of its three twists has a many-body gap of
$0.001t$, which leaves an incomplete twist set. Shading: doping range in which the antinodal suppression of the $4\times4$ cluster ends.}
\label{fig:incoh}
\end{figure*}

\begin{figure*}[t]
\centering
\includegraphics[width=\textwidth]{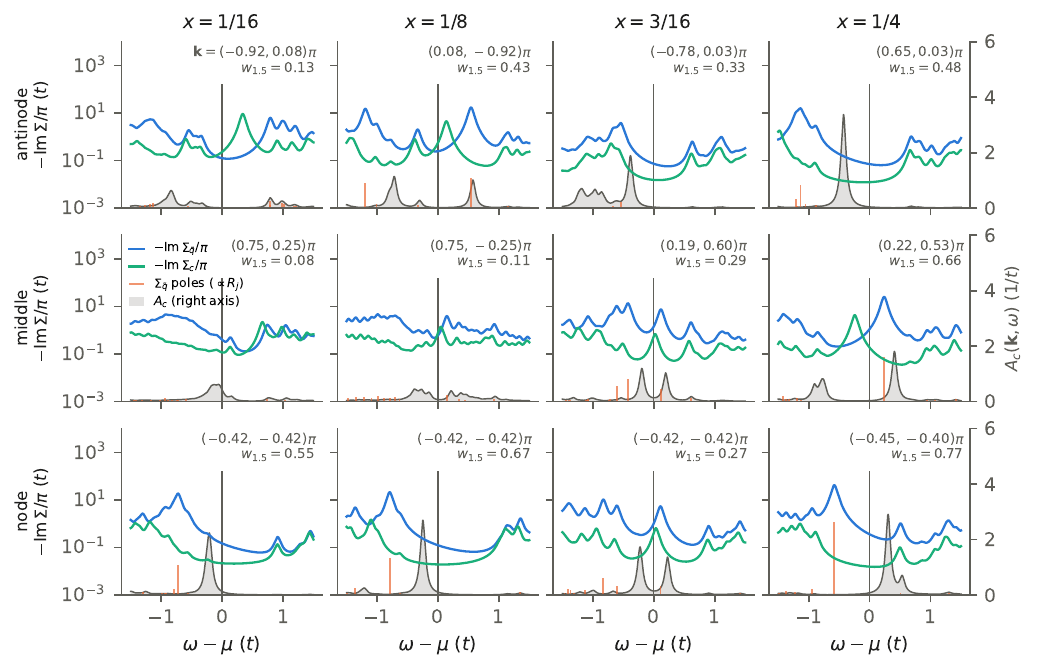}
\caption{Self-energies of the doorway $\tilde q$ and of the electron on the Fermi surface, twisted $4\times4$ cluster, $U=8t$, $t'=-0.3t$:
$-\mathrm{Im}\,\Sigma_{\tilde q}/\pi$ (blue) and $-\mathrm{Im}\,\Sigma_c/\pi$ (green), $\eta=0.05t$, at one Fermi-surface momentum
($|\varepsilon_{\bm k}-\mu_0|<0.5t$, $\mu_0$ the $U=0$ Fermi energy) per bin of the angle $\theta$ about $\Gamma$: antinode
($\theta<15^\circ$), middle ($15$--$30^\circ$) and node ($30$--$45^\circ$). Sticks (orange, common linear scale): poles of
$\Sigma_{\tilde q}$ within $1.5t$ of $\mu$, height proportional to the residue; one tall stick is a coherent $\Sigma_{\tilde q}$, a comb an
incoherent one. Printed with $\bm k$: the largest-pole share $w_{1.5}$ of $\Sigma_{\tilde q}$, the tallest stick over the sum of all sticks
(1 for a single pole; Sec.~\ref{sec:spread}). In each bin the momentum shown is the one, over twists with a many-body gap
$\ge0.02t$, whose $w_{1.5}$ is closest to the bin median; at $x=1/8$ the antinodal panel
shows the momentum of Fig.~\ref{fig:dopk}, where the $\Sigma_c$ pole at $+0.14t$ and its $\Sigma_{\tilde q}$ partner at $+0.54t$ repeat
Fig.~\ref{fig:sigma}, right ($+0.13t$ and $+0.55t$ on the 18-site cluster). Shaded (right axis, common scale): $A_c(\bm k,\omega)$. Inside the gaps around $\mu$ the values
are set by the broadening.}
\label{fig:sigq}
\end{figure*}

\begin{table*}[t]
\centering\small
\begin{tabular}{lccccccccc}
\toprule
 & & \multicolumn{4}{c}{median$_{\bm k}$ $\lambda_r/\lambda_c$} & \multicolumn{3}{c}{$\sum_{\bm k}W_r/\sum_{\bm k}W_c$} \\
\cmidrule(lr){3-6}\cmidrule(lr){7-9}
runs & $N$ & $w_0=0.1t$ & $0.2t$ & $0.3t$ & $0.5t$ & $\Lambda=0.25t$ & $0.5t$ & $1.0t$\\
\midrule
$x=0$, $U=8$--$12t$ & 8 & 0.01--0.10 & 0.01--0.10 & 0.01--0.10 & 0.02--0.10 & $\le0.01$ & $\le0.01$ & $\le0.01$\\
$x=1/16$, $U=8t$ & 2 & 0.50--0.55 & 0.52--0.56 & 0.54--0.56 & 0.60--0.63 & 0.11--0.29 & 1.06--1.16 & 1.01--1.53\\
$x\ge1/9$, $U=8$--$12t$ & 15 & 0.59--1.38 & 0.74--1.45 & 0.74--1.54 & 0.76--1.65 & 1.05--36 & 1.18--13 & 1.22--19\\
outlier (periodic $4\times4$, $x=1/8$, $t'=-0.3t$) & 1 & 2.09 & 4.40 & 6.70 & 6.77 & 237 & 113 & 12\\
\bottomrule
\end{tabular}
\caption{The $\{e,d\}$ projection of Fig.~\ref{fig:closure} for several probe widths and windows: range over runs of the median over
$\bm k$ of $\lambda_r/\lambda_c$, and of the low-energy weight of the residual relative to the electron ($w_0=0.3t$ for the choice of band;
only runs that store every momentum). $N$: number of runs. The outlier is the closed-shell run of Fig.~\ref{fig:closure}. The largest
weight ratios belong to runs where the electron itself has little weight near $\mu$ ($\sum_{\bm k}W_c(0.5t)=0.05$--$0.5$).}
\label{tab:robust_closure}
\end{table*}

\begin{table*}[t]
\centering\small
\begin{tabular}{lcccccccccccc}
\toprule
 & & \multicolumn{4}{c}{hidden-pole momenta} & \multicolumn{4}{c}{antinodal $f_1$} & & \multicolumn{2}{c}{contrast}\\
\cmidrule(lr){3-6}\cmidrule(lr){7-10}\cmidrule(lr){12-13}
$x$ & momenta & $w_0=0.1t$ & $0.2t$ & $0.3t$ & $0.5t$ & $0.1t$ & $0.2t$ & $0.3t$ & $0.5t$ & $N_{\rm p}$ & $\eta=0.05$--$0.2t$ & gap $\ge0.05t$\\
\midrule
$1/16$ & 144 & 28 & 28 & 20 & 20 & 0.84 & 0.81 & 0.78 & 0.69 & 17--20 & 10.0, 8.9, 6.4 & 8.9\\
$1/8$ & 144 & 48 & 32 & 8 & 8 & 0.93 & 0.88 & 0.81 & 0.67 & 11--16 & 4.9, 4.6, 3.6 & 4.6\\
$3/16$ & 896 & 84 & 52 & 16 & 0 & 0.94 & 0.86 & 0.77 & 0.58 & 18--27 & 2.4, 2.2, 1.8 & 2.5\\
$1/4$ & 848 & 72 & 64 & 48 & 16 & $0.87^\ast$ & $0.73^\ast$ & $0.59^\ast$ & $0.37^\ast$ & 18--22 & 0.9, 0.9, 0.9 & 0.8\\
$3/8$ & 128 & 24 & 24 & 24 & 0 & 0.24 & 0.24 & 0.23 & 0.22 & 11--14 & 0.5, 0.5, 0.5 & 0.5\\
\bottomrule
\end{tabular}
\caption{Twisted $4\times4$ cluster, $U=8t$, $t'=-0.3t$, twists with a many-body gap $\ge0.02t$, completed by the square group. Hidden-pole
momenta: $f_1\ge0.6$, $|s_1|<0.5t$ and $\lambda_c\ge3$, at each $w_0$. Antinodal $f_1$: at $\bm k=(0.08,-0.92)\pi$ on the
$(\tfrac13,\tfrac13)$ twist [$^\ast$that twist has a gap of $0.019t$ at $x=1/4$ and is included for this column only]. $N_{\rm p}$: range of
the median over $w_0=0.1$--$0.5t$. Contrast: node-to-antinode ratio of $A_c(\bm k,0)$ near the $U=0$ Fermi surface for $\eta=0.05$, $0.1$
and $0.2t$, and at $\eta=0.1t$ with the gap cutoff raised to $0.05t$.}
\label{tab:robust_tw}
\end{table*}

\paragraph{On-site projection.} At half filling the residual beyond $\{e,d\}$ keeps $\lambda_r/\lambda_c\le0.10$ and less than 1\% of
the electron's low-energy weight for every $w_0$ and $\Lambda$. With one hole the slope ratio stays at $0.50$--$0.63$, but the weight
ratio depends on the window: $0.1$--$0.3$ within $0.25t$ of $\mu$, about 1 within $0.5t$. From $x=1/9$ on the slope ratio stays near or
above 1 and the residual has more low-energy weight than the electron at every window, so the conclusion of Sec.~\ref{sec:doping} does not
depend on $w_0$ or $\Lambda$. The closed-shell outlier remains an outlier at every $w_0$.

\paragraph{Antinodal pole and pseudogap.} At $x=1/8$ the antinodal pole keeps $f_1=0.67$--$0.93$ for $w_0=0.1$--$0.5t$, and at
$w_0\ge0.3t$ it is the only pole that passes the hidden-pole test (eight momenta, $5.6\%$ of the zone). Below $w_0=0.3t$, poles inside the finite-size gap ($|s_1|$ down to $0.01t$) dominate $\lambda_c$, each contributing $R_1/(s_1^2+w_0^2)$, up to $R_1/w_0^2$, and pass the
test at up to 48 momenta, all within $31^\circ$ of the axis; none lies in the nodal window near the free Fermi surface. This is why we use $w_0$ comparable to the
cluster gaps (Sec.~\ref{sec:measures}). At $x=1/4$ the qualifying poles lie $22$--$31^\circ$ from the axis, consistent with
Sec.~\ref{sec:pole}; at $x=3/8$ they are three isolated momentum classes (one with a pole at $|s_1|=0.002t$, inside the gap), all on the
$(\tfrac13,1)$ twist, whose ground state is an $S=3$ multiplet (the other usable twist has none), and the median
$\lambda_c$ is only $0.76$. The median participation ratio rises by 15--50\% from $w_0=0.1t$ to $0.5t$ and stays above 10 at every doping. The
node-to-antinode contrast changes by at most 40\% between $\eta=0.05t$ and $0.2t$ and by at most 15\% when the gap cutoff is raised to
$0.05t$; it falls with doping and is gone at
$x=1/4$ for every choice.

\paragraph{Coherence over doping.} Over doping at $t'=-0.3t$ (Fig.~\ref{fig:incoh}; measures of Sec.~\ref{sec:spread}) the median $w_{1.5}$ is $0.19$--$0.31$ and $N_{\rm p}=9$--22 on every cluster from one
hole to $x=3/16$, smallest at $x=3/16$, where the antinodal suppression ends, and partly recovers at $x=1/4$ on the 16-site clusters ($0.38$--$0.46$), and the sheared cluster, the only 16-site run past the van Hove
doping in Fig.~\ref{fig:incoh}, rises further to $0.51$ at $x=3/8$ ($N_{\rm p}=5$ at $x=1/4$). On the 18- and 20-site clusters it does not: the medians over the boundary conditions are
$0.15$ at $x=2/9$ and $0.18$ at $x=1/3$ on 18 sites ($N_{\rm p}=29$ and 28), and $0.19$ at $x=1/5$ and $0.18$ at $x=3/10$ on 20 sites
($N_{\rm p}=27$ and 20; $0.19$ and $0.20$, with $N_{\rm p}=28$ and 19, without the one run at each doping whose
many-body gap is below $0.02t$). Single boundary conditions spread widely, from $0.10$ to $0.36$ on 18 sites at $x=2/9$ and from $0.26$ to
$0.48$ for the $4\times4$ twists at $x=1/4$ (one twist, with a single pole, aside), but on 20 sites the runs above the gap cutoff stay between $0.18$ and $0.21$
($0.12$--$0.23$ with the other two) at both dopings, which bracket $x=1/4$, below every $4\times4$ twist there. On 18 sites the spread follows the level structure more than the doping:
half the boundary conditions at $x=2/9$ and $1/3$ have a spin-triplet or quintet ground state, and at $x=2/9$ the two triplets give
the lowest values and the two singlets the highest. The recovery on 16 sites is thus cluster-sensitive, probably a 16-site feature; whether the coherence
returns past the end of the pseudogap and the van Hove doping ($x=3/10$ and $1/3$ lie beyond it) in the thermodynamic limit we cannot settle.

Figure~\ref{fig:sigq} shows the two self-energies on the Fermi surface at each doping (Secs.~\ref{sec:doping} and
\ref{sec:spread}).

\section{Notation}
\label{app:notation}

Table~\ref{tab:notation} lists the symbols used in the text and where they are defined.

\begin{table*}[t]
\centering\small
\renewcommand{\arraystretch}{0.94}
\begin{tabular}{p{0.2\textwidth}p{0.74\textwidth}}
\toprule
Symbol & Meaning (where defined)\\
\midrule
$e_{i\sigma}$, $d_{i\sigma}$ & Hubbard operators $c_{i\sigma}(1-n_{i\nb})$, $c_{i\sigma}n_{i\nb}$; the on-site fields [Eq.~\eqref{eq:ed}]\\
$q_{i\sigma}$, $\tilde q_{\bm k\sigma}$ & $c_{i\sigma}(2n_{i\nb}-1)=d_{i\sigma}-e_{i\sigma}$; its part orthogonal to the electron, the doorway [Eq.~\eqref{eq:qtilde}]; $m=\langle n_{i\nb}\rangle=(1-x)/2$\\
on-site, extended & a combination of $e$ and $d$ on one site (and its Bloch sums); an operator with products on different sites (Sec.~\ref{sec:intro})\\
$\mathcal K_n$, $\xi_n$, $a_n$, $b_n$ & Krylov level, Lanczos vectors and continued-fraction coefficients of $G_c$ [Eq.~\eqref{eq:cf}]\\
$\Sigma^{(n)}$, $\lambda^{(n)}$ & remainder of the continued fraction from level $n$ on, and its low-energy slope; $\Sigma^{(1)}=\Sigma_c$, $\Sigma^{(2)}=\Sigma_{\tilde q}$; $\Sigma^{(n)}=b_{n-1}^2G^{(n)}$, with $G^{(n)}$ the propagator of $\xi_n$ projected off $\mathcal K_n$\\
$G^{(1)}$, $G_{\tilde q}$ & propagator of $\tilde q$ with the electron projected out, and the full one [Eq.~\eqref{eq:Gq}]\\
$V^2$, $\varepsilon_{\tilde q}(\bm k)$ & weight $b_0^2$ and static level $a_1$ of the doorway [Eqs.~\eqref{eq:V2} and \eqref{eq:epsqS}]\\
$T$, $T'$; $\psi_j$, $\chi_j$ & Jacobi matrix of Eq.~\eqref{eq:cf} and the same without its electron site (the doorway chain, Eq.~\eqref{eq:Gq}), whose eigenvalues are the poles of $G_c$ and of $\Sigma_c$; their eigenvectors (Appendix~\ref{app:sumrules})\\
$Z_j^{(n)}$, $Z_n$ & weight of $\xi_n$ in the excitation $\Xi_j$ at the $j$-th pole of $G_c$, $Z_c=Z^{(0)}$, or its content in the pole operator $\hat\Psi_j$ of $\Sigma_c$, $w_j=Z_j^{(1)}$ [Eqs.~\eqref{eq:wj} and \eqref{eq:Zsum}]; $Z_n$ with $j$ fixed (Fig.~\ref{fig:chainweight})\\
$\Sigma_r$ & residual self-energy matrix of a field basis [Eq.~\eqref{eq:sigmar}]\\
$\lambda(w_0)$, $W(\Lambda)$ & low-energy slope and weight of a self-energy [Eq.~\eqref{eq:measures}]; $w_0=0.3t$, $\Lambda=0.5t$ unless stated\\
$\lambda_c$, $\lambda_r$, $W_c$, $W_r$ & those of $\Sigma_c$ and of $\Sigma_r$ on the band nearest $\mu$ (Sec.~\ref{sec:measures})\\
$s_j$, $R_j$, $\Psi_j$, $\hat\Psi_j$ & position, residue and operator of a pole of $\Sigma_c$, $\hat\Psi_j=\sqrt{R_j}\Psi_j$ normalized [Eq.~\eqref{eq:hidden_coupling}]; the operator of a dominant pole is a hidden fermion (Sec.~\ref{sec:measures})\\
$w_j$ & $\tilde q$ content $R_j/V^2$ of pole $j$, the residue of $G^{(1)}$ at $s_j$; $w=R_1/V^2$ for the dominant pole [Eq.~\eqref{eq:wj}]\\
$V_h$ & effective hybridization $\sqrt{R_1}$ of the electron with its dominant pole (Sec.~\ref{sec:pole})\\
$f_1$ & largest single-pole share of $\lambda_c$\\
$w_{1.5}$, $N_{\rm p}$ & largest residue over the summed residues within $1.5t$ of $\mu$; participation ratio of the pole contributions to $\lambda_c$ (Sec.~\ref{sec:spread})\\
content, on-site fraction & squared norm of the projection of an operator onto a set of fields, relative to its own; onto $\{e,d\}$ for the on-site fraction\\
$c_{\rm sp}$ & split electron, the occupation-weighted difference of the electron's removal and addition parts, orthogonal to the electron [Eq.~\eqref{eq:qsplit}]\\
$z_{\bm q}$, $f_{\bm q}$, $r_{\bm q}$ & electron dressed by spin ($z$, $f$) or charge ($r$) fluctuations of momentum $\bm q$ [Eq.~\eqref{eq:pfields}]\\
$x_o$, $x_s$, $s_f$ & $s$-wave nearest-neighbor composites (Appendix~\ref{app:nbfields})\\
$u_o$ & matrix element of $o=c,d,e,q$ between the ground state and an eigenstate [Eq.~\eqref{eq:Uud}]; over the states of a pole of $G_c$, $\sum|u_c|^2=Z_c$, and $Z_q/Z_c=|u_q/u_c|^2$ [Eq.~\eqref{eq:rho}]\\
$\rho$, $Z_q/Z_c$ & $e/d$ amplitude ratio and relative weight of $q$ at a quasiparticle pole [Eq.~\eqref{eq:rho}]\\
$R^*$ & dressed coupling of the electron to the second link [Eq.~\eqref{eq:Rstar}]\\
$g_{\rm sf}$, $g'_{\rm sf}$ & effective couplings of the decoupled (bubble) form, $\Sigma_c\simeq g_{\rm sf}^2\Pi$ and $V^2/(z-\varepsilon_{\tilde q}-g'^2_{\rm sf}\Pi)$ [Sec.~\ref{sec:discussion}, Eq.~\eqref{eq:bubble}]\\
$\varphi$ & operator of the dominant pole of $\Sigma_{\tilde q}$ near $\mu$ at the doped antinode, a spin-dressed composite of the electron (Sec.~\ref{sec:repulsion}); for other poles of $\Sigma_c$, that of the pole of $\Sigma_{\tilde q}$ with the largest share of it (Appendix~\ref{app:checks}); in
the twist scans (Secs.~\ref{sec:pole} and \ref{sec:repulsion}), the largest-residue pole of $\Sigma_{\tilde q}$ in $0<\omega\le1.5t$\\
$\varepsilon_\varphi$, $g^2$ & position and residue of the pole of $\Sigma_{\tilde q}$ kept in the three-level model of the doped pole [Eq.~\eqref{eq:lr}, Appendix~\ref{app:checks}]\\
$B$, $\Delta$ & static shift of the $\tilde q$ level by the other poles of $\Sigma_{\tilde q}$ ($\mathrm{Re}\,\Sigma_{\tilde q}$ at $\mu$ without the $\varphi$ pole); $\Delta=\varepsilon_{\tilde q}+B-\varepsilon_\varphi$ (Sec.~\ref{sec:repulsion})\\
$\varepsilon_\alpha$, $g_\alpha^2$, $Z_\alpha$ & poles and residues of $\Sigma_{\tilde q}$, and the content of level $\alpha$ in a pole operator of $\Sigma_c$ [Eq.~\eqref{eq:hf}]\\
$E_{\rm add}(\bm k)$, $E_S(\bm q)$ & lowest addition pole at $\bm k$ and lowest spin excitation at $\bm q$ carrying at least 5\% of their spectral weight; $\min_{\bm q\ne0}[E_{\rm add}(\bm k-\bm q)+E_S(\bm q)]$ is the factorized electron--spin-excitation threshold (Sec.~\ref{sec:repulsion})\\
many-body gap & gap between the ground state and the first excited state of the cluster in its sector; twists below $0.02t$ are discarded or flagged (Appendix~\ref{app:numerics})\\
\bottomrule
\end{tabular}
\caption{Symbols and terms used in the text.}
\label{tab:notation}
\end{table*}

\bibliography{paper_refs_v2}

\begin{thebibliography}{78}%
\makeatletter
\providecommand \@ifxundefined [1]{%
 \@ifx{#1\undefined}
}%
\providecommand \@ifnum [1]{%
 \ifnum #1\expandafter \@firstoftwo
 \else \expandafter \@secondoftwo
 \fi
}%
\providecommand \@ifx [1]{%
 \ifx #1\expandafter \@firstoftwo
 \else \expandafter \@secondoftwo
 \fi
}%
\providecommand \natexlab [1]{#1}%
\providecommand \enquote  [1]{``#1''}%
\providecommand \bibnamefont  [1]{#1}%
\providecommand \bibfnamefont [1]{#1}%
\providecommand \citenamefont [1]{#1}%
\providecommand \href@noop [0]{\@secondoftwo}%
\providecommand \href [0]{\begingroup \@sanitize@url \@href}%
\providecommand \@href[1]{\@@startlink{#1}\@@href}%
\providecommand \@@href[1]{\endgroup#1\@@endlink}%
\providecommand \@sanitize@url [0]{\catcode `\\12\catcode `\$12\catcode
  `\&12\catcode `\#12\catcode `\^12\catcode `\_12\catcode `\%12\relax}%
\providecommand \@@startlink[1]{}%
\providecommand \@@endlink[0]{}%
\providecommand \url  [0]{\begingroup\@sanitize@url \@url }%
\providecommand \@url [1]{\endgroup\@href {#1}{\urlprefix }}%
\providecommand \urlprefix  [0]{URL }%
\providecommand \Eprint [0]{\href }%
\providecommand \doibase [0]{https://doi.org/}%
\providecommand \selectlanguage [0]{\@gobble}%
\providecommand \bibinfo  [0]{\@secondoftwo}%
\providecommand \bibfield  [0]{\@secondoftwo}%
\providecommand \translation [1]{[#1]}%
\providecommand \BibitemOpen [0]{}%
\providecommand \bibitemStop [0]{}%
\providecommand \bibitemNoStop [0]{.\EOS\space}%
\providecommand \EOS [0]{\spacefactor3000\relax}%
\providecommand \BibitemShut  [1]{\csname bibitem#1\endcsname}%
\let\auto@bib@innerbib\@empty
\bibitem [{\citenamefont {Hubbard}(1963)}]{Hubbard63}%
  \BibitemOpen
  \bibfield  {author} {\bibinfo {author} {\bibfnamefont {J.}~\bibnamefont
  {Hubbard}},\ }\bibfield  {title} {\bibinfo {title} {Electron correlations in
  narrow energy bands},\ }\href {https://doi.org/10.1098/rspa.1963.0204}
  {\bibfield  {journal} {\bibinfo  {journal} {Proc. R. Soc. London, Ser. A}\
  }\textbf {\bibinfo {volume} {276}},\ \bibinfo {pages} {238} (\bibinfo {year}
  {1963})}\BibitemShut {NoStop}%
\bibitem [{\citenamefont {Georges}\ \emph {et~al.}(1996)\citenamefont
  {Georges}, \citenamefont {Kotliar}, \citenamefont {Krauth},\ and\
  \citenamefont {Rozenberg}}]{Georges96}%
  \BibitemOpen
  \bibfield  {author} {\bibinfo {author} {\bibfnamefont {A.}~\bibnamefont
  {Georges}}, \bibinfo {author} {\bibfnamefont {G.}~\bibnamefont {Kotliar}},
  \bibinfo {author} {\bibfnamefont {W.}~\bibnamefont {Krauth}},\ and\ \bibinfo
  {author} {\bibfnamefont {M.~J.}\ \bibnamefont {Rozenberg}},\ }\bibfield
  {title} {\bibinfo {title} {Dynamical mean-field theory of strongly correlated
  fermion systems and the limit of infinite dimensions},\ }\href
  {https://doi.org/10.1103/RevModPhys.68.13} {\bibfield  {journal} {\bibinfo
  {journal} {Rev. Mod. Phys.}\ }\textbf {\bibinfo {volume} {68}},\ \bibinfo
  {pages} {13} (\bibinfo {year} {1996})}\BibitemShut {NoStop}%
\bibitem [{\citenamefont {Sakai}\ \emph {et~al.}(2009)\citenamefont {Sakai},
  \citenamefont {Motome},\ and\ \citenamefont {Imada}}]{Sakai09}%
  \BibitemOpen
  \bibfield  {author} {\bibinfo {author} {\bibfnamefont {S.}~\bibnamefont
  {Sakai}}, \bibinfo {author} {\bibfnamefont {Y.}~\bibnamefont {Motome}},\ and\
  \bibinfo {author} {\bibfnamefont {M.}~\bibnamefont {Imada}},\ }\bibfield
  {title} {\bibinfo {title} {Evolution of electronic structure of doped {Mott}
  insulators: {Reconstruction} of poles and zeros of {Green's} function},\
  }\href {https://doi.org/10.1103/PhysRevLett.102.056404} {\bibfield  {journal}
  {\bibinfo  {journal} {Phys. Rev. Lett.}\ }\textbf {\bibinfo {volume} {102}},\
  \bibinfo {pages} {056404} (\bibinfo {year} {2009})}\BibitemShut {NoStop}%
\bibitem [{\citenamefont {Dzyaloshinskii}(2003)}]{Dzyaloshinskii03}%
  \BibitemOpen
  \bibfield  {author} {\bibinfo {author} {\bibfnamefont {I.}~\bibnamefont
  {Dzyaloshinskii}},\ }\bibfield  {title} {\bibinfo {title} {Some consequences
  of the {Luttinger} theorem: The {Luttinger} surfaces in non-{Fermi} liquids
  and {Mott} insulators},\ }\href {https://doi.org/10.1103/PhysRevB.68.085113}
  {\bibfield  {journal} {\bibinfo  {journal} {Phys. Rev. B}\ }\textbf {\bibinfo
  {volume} {68}},\ \bibinfo {pages} {085113} (\bibinfo {year}
  {2003})}\BibitemShut {NoStop}%
\bibitem [{\citenamefont {Stanescu}\ \emph {et~al.}(2007)\citenamefont
  {Stanescu}, \citenamefont {Phillips},\ and\ \citenamefont
  {Choy}}]{StanescuPhillipsChoy07}%
  \BibitemOpen
  \bibfield  {author} {\bibinfo {author} {\bibfnamefont {T.~D.}\ \bibnamefont
  {Stanescu}}, \bibinfo {author} {\bibfnamefont {P.}~\bibnamefont {Phillips}},\
  and\ \bibinfo {author} {\bibfnamefont {T.-P.}\ \bibnamefont {Choy}},\
  }\bibfield  {title} {\bibinfo {title} {Theory of the {Luttinger} surface in
  doped {Mott} insulators},\ }\href
  {https://doi.org/10.1103/PhysRevB.75.104503} {\bibfield  {journal} {\bibinfo
  {journal} {Phys. Rev. B}\ }\textbf {\bibinfo {volume} {75}},\ \bibinfo
  {pages} {104503} (\bibinfo {year} {2007})}\BibitemShut {NoStop}%
\bibitem [{\citenamefont {Wagner}\ \emph {et~al.}(2023)\citenamefont {Wagner},
  \citenamefont {Crippa}, \citenamefont {Amaricci}, \citenamefont {Hansmann},
  \citenamefont {Klett}, \citenamefont {K{\"o}nig}, \citenamefont
  {Sch{\"a}fer}, \citenamefont {Sante}, \citenamefont {Cano}, \citenamefont
  {Millis}, \citenamefont {Georges},\ and\ \citenamefont
  {Sangiovanni}}]{Wagner23}%
  \BibitemOpen
  \bibfield  {author} {\bibinfo {author} {\bibfnamefont {N.}~\bibnamefont
  {Wagner}}, \bibinfo {author} {\bibfnamefont {L.}~\bibnamefont {Crippa}},
  \bibinfo {author} {\bibfnamefont {A.}~\bibnamefont {Amaricci}}, \bibinfo
  {author} {\bibfnamefont {P.}~\bibnamefont {Hansmann}}, \bibinfo {author}
  {\bibfnamefont {M.}~\bibnamefont {Klett}}, \bibinfo {author} {\bibfnamefont
  {E.~J.}\ \bibnamefont {K{\"o}nig}}, \bibinfo {author} {\bibfnamefont
  {T.}~\bibnamefont {Sch{\"a}fer}}, \bibinfo {author} {\bibfnamefont {D.~D.}\
  \bibnamefont {Sante}}, \bibinfo {author} {\bibfnamefont {J.}~\bibnamefont
  {Cano}}, \bibinfo {author} {\bibfnamefont {A.~J.}\ \bibnamefont {Millis}},
  \bibinfo {author} {\bibfnamefont {A.}~\bibnamefont {Georges}},\ and\ \bibinfo
  {author} {\bibfnamefont {G.}~\bibnamefont {Sangiovanni}},\ }\bibfield
  {title} {\bibinfo {title} {Mott insulators with boundary zeros},\ }\href
  {https://doi.org/10.1038/s41467-023-42773-7} {\bibfield  {journal} {\bibinfo
  {journal} {Nat. Commun.}\ }\textbf {\bibinfo {volume} {14}},\ \bibinfo
  {pages} {7531} (\bibinfo {year} {2023})}\BibitemShut {NoStop}%
\bibitem [{\citenamefont {Keimer}\ \emph {et~al.}(2015)\citenamefont {Keimer},
  \citenamefont {Kivelson}, \citenamefont {Norman}, \citenamefont {Uchida},\
  and\ \citenamefont {Zaanen}}]{Keimer15}%
  \BibitemOpen
  \bibfield  {author} {\bibinfo {author} {\bibfnamefont {B.}~\bibnamefont
  {Keimer}}, \bibinfo {author} {\bibfnamefont {S.~A.}\ \bibnamefont
  {Kivelson}}, \bibinfo {author} {\bibfnamefont {M.~R.}\ \bibnamefont
  {Norman}}, \bibinfo {author} {\bibfnamefont {S.}~\bibnamefont {Uchida}},\
  and\ \bibinfo {author} {\bibfnamefont {J.}~\bibnamefont {Zaanen}},\
  }\bibfield  {title} {\bibinfo {title} {From quantum matter to
  high-temperature superconductivity in copper oxides},\ }\href
  {https://doi.org/10.1038/nature14165} {\bibfield  {journal} {\bibinfo
  {journal} {Nature (London)}\ }\textbf {\bibinfo {volume} {518}},\ \bibinfo
  {pages} {179} (\bibinfo {year} {2015})}\BibitemShut {NoStop}%
\bibitem [{\citenamefont {Proust}\ and\ \citenamefont
  {Taillefer}(2019)}]{ProustTaillefer19}%
  \BibitemOpen
  \bibfield  {author} {\bibinfo {author} {\bibfnamefont {C.}~\bibnamefont
  {Proust}}\ and\ \bibinfo {author} {\bibfnamefont {L.}~\bibnamefont
  {Taillefer}},\ }\bibfield  {title} {\bibinfo {title} {The remarkable
  underlying ground states of cuprate superconductors},\ }\href
  {https://doi.org/10.1146/annurev-conmatphys-031218-013210} {\bibfield
  {journal} {\bibinfo  {journal} {Annu. Rev. Condens. Matter Phys.}\ }\textbf
  {\bibinfo {volume} {10}},\ \bibinfo {pages} {409} (\bibinfo {year}
  {2019})}\BibitemShut {NoStop}%
\bibitem [{\citenamefont {Arovas}\ \emph {et~al.}(2022)\citenamefont {Arovas},
  \citenamefont {Berg}, \citenamefont {Kivelson},\ and\ \citenamefont
  {Raghu}}]{Arovas22}%
  \BibitemOpen
  \bibfield  {author} {\bibinfo {author} {\bibfnamefont {D.~P.}\ \bibnamefont
  {Arovas}}, \bibinfo {author} {\bibfnamefont {E.}~\bibnamefont {Berg}},
  \bibinfo {author} {\bibfnamefont {S.~A.}\ \bibnamefont {Kivelson}},\ and\
  \bibinfo {author} {\bibfnamefont {S.}~\bibnamefont {Raghu}},\ }\bibfield
  {title} {\bibinfo {title} {The {Hubbard} model},\ }\href
  {https://doi.org/10.1146/annurev-conmatphys-031620-102024} {\bibfield
  {journal} {\bibinfo  {journal} {Annu. Rev. Condens. Matter Phys.}\ }\textbf
  {\bibinfo {volume} {13}},\ \bibinfo {pages} {239} (\bibinfo {year}
  {2022})}\BibitemShut {NoStop}%
\bibitem [{\citenamefont {Qin}\ \emph {et~al.}(2022)\citenamefont {Qin},
  \citenamefont {Sch{\"a}fer}, \citenamefont {Andergassen}, \citenamefont
  {Corboz},\ and\ \citenamefont {Gull}}]{Qin22}%
  \BibitemOpen
  \bibfield  {author} {\bibinfo {author} {\bibfnamefont {M.}~\bibnamefont
  {Qin}}, \bibinfo {author} {\bibfnamefont {T.}~\bibnamefont {Sch{\"a}fer}},
  \bibinfo {author} {\bibfnamefont {S.}~\bibnamefont {Andergassen}}, \bibinfo
  {author} {\bibfnamefont {P.}~\bibnamefont {Corboz}},\ and\ \bibinfo {author}
  {\bibfnamefont {E.}~\bibnamefont {Gull}},\ }\bibfield  {title} {\bibinfo
  {title} {The {Hubbard} model: A computational perspective},\ }\href
  {https://doi.org/10.1146/annurev-conmatphys-090921-033948} {\bibfield
  {journal} {\bibinfo  {journal} {Annu. Rev. Condens. Matter Phys.}\ }\textbf
  {\bibinfo {volume} {13}},\ \bibinfo {pages} {275} (\bibinfo {year}
  {2022})}\BibitemShut {NoStop}%
\bibitem [{\citenamefont {Maier}\ \emph {et~al.}(2005)\citenamefont {Maier},
  \citenamefont {Jarrell}, \citenamefont {Pruschke},\ and\ \citenamefont
  {Hettler}}]{Maier05}%
  \BibitemOpen
  \bibfield  {author} {\bibinfo {author} {\bibfnamefont {T.}~\bibnamefont
  {Maier}}, \bibinfo {author} {\bibfnamefont {M.}~\bibnamefont {Jarrell}},
  \bibinfo {author} {\bibfnamefont {T.}~\bibnamefont {Pruschke}},\ and\
  \bibinfo {author} {\bibfnamefont {M.~H.}\ \bibnamefont {Hettler}},\
  }\bibfield  {title} {\bibinfo {title} {Quantum cluster theories},\ }\href
  {https://doi.org/10.1103/RevModPhys.77.1027} {\bibfield  {journal} {\bibinfo
  {journal} {Rev. Mod. Phys.}\ }\textbf {\bibinfo {volume} {77}},\ \bibinfo
  {pages} {1027} (\bibinfo {year} {2005})}\BibitemShut {NoStop}%
\bibitem [{\citenamefont {Kyung}\ \emph {et~al.}(2006)\citenamefont {Kyung},
  \citenamefont {Kancharla}, \citenamefont {S{\'e}n{\'e}chal}, \citenamefont
  {Tremblay}, \citenamefont {Civelli},\ and\ \citenamefont
  {Kotliar}}]{Kyung06}%
  \BibitemOpen
  \bibfield  {author} {\bibinfo {author} {\bibfnamefont {B.}~\bibnamefont
  {Kyung}}, \bibinfo {author} {\bibfnamefont {S.~S.}\ \bibnamefont
  {Kancharla}}, \bibinfo {author} {\bibfnamefont {D.}~\bibnamefont
  {S{\'e}n{\'e}chal}}, \bibinfo {author} {\bibfnamefont {A.-M.~S.}\
  \bibnamefont {Tremblay}}, \bibinfo {author} {\bibfnamefont {M.}~\bibnamefont
  {Civelli}},\ and\ \bibinfo {author} {\bibfnamefont {G.}~\bibnamefont
  {Kotliar}},\ }\bibfield  {title} {\bibinfo {title} {Pseudogap induced by
  short-range spin correlations in a doped {Mott} insulator},\ }\href
  {https://doi.org/10.1103/PhysRevB.73.165114} {\bibfield  {journal} {\bibinfo
  {journal} {Phys. Rev. B}\ }\textbf {\bibinfo {volume} {73}},\ \bibinfo
  {pages} {165114} (\bibinfo {year} {2006})}\BibitemShut {NoStop}%
\bibitem [{\citenamefont {Gull}\ \emph {et~al.}(2010)\citenamefont {Gull},
  \citenamefont {Ferrero}, \citenamefont {Parcollet}, \citenamefont {Georges},\
  and\ \citenamefont {Millis}}]{Gull10}%
  \BibitemOpen
  \bibfield  {author} {\bibinfo {author} {\bibfnamefont {E.}~\bibnamefont
  {Gull}}, \bibinfo {author} {\bibfnamefont {M.}~\bibnamefont {Ferrero}},
  \bibinfo {author} {\bibfnamefont {O.}~\bibnamefont {Parcollet}}, \bibinfo
  {author} {\bibfnamefont {A.}~\bibnamefont {Georges}},\ and\ \bibinfo {author}
  {\bibfnamefont {A.~J.}\ \bibnamefont {Millis}},\ }\bibfield  {title}
  {\bibinfo {title} {Momentum-space anisotropy and pseudogaps: A comparative
  cluster dynamical mean-field analysis of the doping-driven metal-insulator
  transition in the two-dimensional {Hubbard} model},\ }\href
  {https://doi.org/10.1103/PhysRevB.82.155101} {\bibfield  {journal} {\bibinfo
  {journal} {Phys. Rev. B}\ }\textbf {\bibinfo {volume} {82}},\ \bibinfo
  {pages} {155101} (\bibinfo {year} {2010})}\BibitemShut {NoStop}%
\bibitem [{\citenamefont {Gunnarsson}\ \emph {et~al.}(2015)\citenamefont
  {Gunnarsson}, \citenamefont {Sch{\"a}fer}, \citenamefont {LeBlanc},
  \citenamefont {Gull}, \citenamefont {Merino}, \citenamefont {Sangiovanni},
  \citenamefont {Rohringer},\ and\ \citenamefont {Toschi}}]{Gunnarsson15}%
  \BibitemOpen
  \bibfield  {author} {\bibinfo {author} {\bibfnamefont {O.}~\bibnamefont
  {Gunnarsson}}, \bibinfo {author} {\bibfnamefont {T.}~\bibnamefont
  {Sch{\"a}fer}}, \bibinfo {author} {\bibfnamefont {J.~P.~F.}\ \bibnamefont
  {LeBlanc}}, \bibinfo {author} {\bibfnamefont {E.}~\bibnamefont {Gull}},
  \bibinfo {author} {\bibfnamefont {J.}~\bibnamefont {Merino}}, \bibinfo
  {author} {\bibfnamefont {G.}~\bibnamefont {Sangiovanni}}, \bibinfo {author}
  {\bibfnamefont {G.}~\bibnamefont {Rohringer}},\ and\ \bibinfo {author}
  {\bibfnamefont {A.}~\bibnamefont {Toschi}},\ }\bibfield  {title} {\bibinfo
  {title} {Fluctuation diagnostics of the electron self-energy: Origin of the
  pseudogap physics},\ }\href {https://doi.org/10.1103/PhysRevLett.114.236402}
  {\bibfield  {journal} {\bibinfo  {journal} {Phys. Rev. Lett.}\ }\textbf
  {\bibinfo {volume} {114}},\ \bibinfo {pages} {236402} (\bibinfo {year}
  {2015})}\BibitemShut {NoStop}%
\bibitem [{\citenamefont {Yang}\ \emph {et~al.}(2006)\citenamefont {Yang},
  \citenamefont {Rice},\ and\ \citenamefont {Zhang}}]{YRZ06}%
  \BibitemOpen
  \bibfield  {author} {\bibinfo {author} {\bibfnamefont {K.-Y.}\ \bibnamefont
  {Yang}}, \bibinfo {author} {\bibfnamefont {T.~M.}\ \bibnamefont {Rice}},\
  and\ \bibinfo {author} {\bibfnamefont {F.-C.}\ \bibnamefont {Zhang}},\
  }\bibfield  {title} {\bibinfo {title} {Phenomenological theory of the
  pseudogap state},\ }\href {https://doi.org/10.1103/PhysRevB.73.174501}
  {\bibfield  {journal} {\bibinfo  {journal} {Phys. Rev. B}\ }\textbf {\bibinfo
  {volume} {73}},\ \bibinfo {pages} {174501} (\bibinfo {year}
  {2006})}\BibitemShut {NoStop}%
\bibitem [{\citenamefont {Stanescu}\ and\ \citenamefont
  {Kotliar}(2006)}]{StanescuKotliar06}%
  \BibitemOpen
  \bibfield  {author} {\bibinfo {author} {\bibfnamefont {T.~D.}\ \bibnamefont
  {Stanescu}}\ and\ \bibinfo {author} {\bibfnamefont {G.}~\bibnamefont
  {Kotliar}},\ }\bibfield  {title} {\bibinfo {title} {Fermi arcs and hidden
  zeros of the {Green} function in the pseudogap state},\ }\href
  {https://doi.org/10.1103/PhysRevB.74.125110} {\bibfield  {journal} {\bibinfo
  {journal} {Phys. Rev. B}\ }\textbf {\bibinfo {volume} {74}},\ \bibinfo
  {pages} {125110} (\bibinfo {year} {2006})}\BibitemShut {NoStop}%
\bibitem [{\citenamefont {Bertinshaw}\ \emph {et~al.}(2019)\citenamefont
  {Bertinshaw}, \citenamefont {Kim}, \citenamefont {Khaliullin},\ and\
  \citenamefont {Kim}}]{Bertinshaw19}%
  \BibitemOpen
  \bibfield  {author} {\bibinfo {author} {\bibfnamefont {J.}~\bibnamefont
  {Bertinshaw}}, \bibinfo {author} {\bibfnamefont {Y.~K.}\ \bibnamefont {Kim}},
  \bibinfo {author} {\bibfnamefont {G.}~\bibnamefont {Khaliullin}},\ and\
  \bibinfo {author} {\bibfnamefont {B.~J.}\ \bibnamefont {Kim}},\ }\bibfield
  {title} {\bibinfo {title} {Square lattice iridates},\ }\href
  {https://doi.org/10.1146/annurev-conmatphys-031218-013113} {\bibfield
  {journal} {\bibinfo  {journal} {Annu. Rev. Condens. Matter Phys.}\ }\textbf
  {\bibinfo {volume} {10}},\ \bibinfo {pages} {315} (\bibinfo {year}
  {2019})}\BibitemShut {NoStop}%
\bibitem [{\citenamefont {Kugler}\ and\ \citenamefont
  {Kotliar}(2022)}]{Kugler22}%
  \BibitemOpen
  \bibfield  {author} {\bibinfo {author} {\bibfnamefont {F.~B.}\ \bibnamefont
  {Kugler}}\ and\ \bibinfo {author} {\bibfnamefont {G.}~\bibnamefont
  {Kotliar}},\ }\bibfield  {title} {\bibinfo {title} {Is the orbital-selective
  {Mott} phase stable against interorbital hopping?},\ }\href
  {https://doi.org/10.1103/PhysRevLett.129.096403} {\bibfield  {journal}
  {\bibinfo  {journal} {Phys. Rev. Lett.}\ }\textbf {\bibinfo {volume} {129}},\
  \bibinfo {pages} {096403} (\bibinfo {year} {2022})}\BibitemShut {NoStop}%
\bibitem [{\citenamefont {Kirchner}\ \emph {et~al.}(2020)\citenamefont
  {Kirchner}, \citenamefont {Paschen}, \citenamefont {Chen}, \citenamefont
  {Wirth}, \citenamefont {Feng}, \citenamefont {Thompson},\ and\ \citenamefont
  {Si}}]{Kirchner20}%
  \BibitemOpen
  \bibfield  {author} {\bibinfo {author} {\bibfnamefont {S.}~\bibnamefont
  {Kirchner}}, \bibinfo {author} {\bibfnamefont {S.}~\bibnamefont {Paschen}},
  \bibinfo {author} {\bibfnamefont {Q.}~\bibnamefont {Chen}}, \bibinfo {author}
  {\bibfnamefont {S.}~\bibnamefont {Wirth}}, \bibinfo {author} {\bibfnamefont
  {D.}~\bibnamefont {Feng}}, \bibinfo {author} {\bibfnamefont {J.~D.}\
  \bibnamefont {Thompson}},\ and\ \bibinfo {author} {\bibfnamefont
  {Q.}~\bibnamefont {Si}},\ }\bibfield  {title} {\bibinfo {title}
  {{Colloquium}: {Heavy}-electron quantum criticality and single-particle
  spectroscopy},\ }\href {https://doi.org/10.1103/RevModPhys.92.011002}
  {\bibfield  {journal} {\bibinfo  {journal} {Rev. Mod. Phys.}\ }\textbf
  {\bibinfo {volume} {92}},\ \bibinfo {pages} {011002} (\bibinfo {year}
  {2020})}\BibitemShut {NoStop}%
\bibitem [{\citenamefont {Paschen}\ and\ \citenamefont
  {Si}(2021)}]{PaschenSi21}%
  \BibitemOpen
  \bibfield  {author} {\bibinfo {author} {\bibfnamefont {S.}~\bibnamefont
  {Paschen}}\ and\ \bibinfo {author} {\bibfnamefont {Q.}~\bibnamefont {Si}},\
  }\bibfield  {title} {\bibinfo {title} {Quantum phases driven by strong
  correlations},\ }\href {https://doi.org/10.1038/s42254-020-00262-6}
  {\bibfield  {journal} {\bibinfo  {journal} {Nat. Rev. Phys.}\ }\textbf
  {\bibinfo {volume} {3}},\ \bibinfo {pages} {9} (\bibinfo {year}
  {2021})}\BibitemShut {NoStop}%
\bibitem [{\citenamefont {Ledwith}\ \emph {et~al.}(2025)\citenamefont
  {Ledwith}, \citenamefont {Dong}, \citenamefont {Vishwanath},\ and\
  \citenamefont {Khalaf}}]{Ledwith25}%
  \BibitemOpen
  \bibfield  {author} {\bibinfo {author} {\bibfnamefont {P.~J.}\ \bibnamefont
  {Ledwith}}, \bibinfo {author} {\bibfnamefont {J.}~\bibnamefont {Dong}},
  \bibinfo {author} {\bibfnamefont {A.}~\bibnamefont {Vishwanath}},\ and\
  \bibinfo {author} {\bibfnamefont {E.}~\bibnamefont {Khalaf}},\ }\bibfield
  {title} {\bibinfo {title} {Nonlocal moments and {Mott} semimetal in the
  {Chern} bands of twisted bilayer graphene},\ }\href
  {https://doi.org/10.1103/PhysRevX.15.021087} {\bibfield  {journal} {\bibinfo
  {journal} {Phys. Rev. X}\ }\textbf {\bibinfo {volume} {15}},\ \bibinfo
  {pages} {021087} (\bibinfo {year} {2025})}\BibitemShut {NoStop}%
\bibitem [{\citenamefont {Hu}\ \emph {et~al.}(2025)\citenamefont {Hu},
  \citenamefont {Song},\ and\ \citenamefont {Bernevig}}]{HuSongBernevig25}%
  \BibitemOpen
  \bibfield  {author} {\bibinfo {author} {\bibfnamefont {H.}~\bibnamefont
  {Hu}}, \bibinfo {author} {\bibfnamefont {Z.-D.}\ \bibnamefont {Song}},\ and\
  \bibinfo {author} {\bibfnamefont {B.~A.}\ \bibnamefont {Bernevig}},\
  }\href@noop {} {\bibinfo {title} {Projected and solvable topological heavy
  fermion model of twisted bilayer graphene}} (\bibinfo {year} {2025}),\
  \Eprint {https://arxiv.org/abs/2502.14039} {arXiv:2502.14039
  [cond-mat.str-el]} \BibitemShut {NoStop}%
\bibitem [{\citenamefont {Song}\ and\ \citenamefont
  {Bernevig}(2022)}]{SongBernevig22}%
  \BibitemOpen
  \bibfield  {author} {\bibinfo {author} {\bibfnamefont {Z.-D.}\ \bibnamefont
  {Song}}\ and\ \bibinfo {author} {\bibfnamefont {B.~A.}\ \bibnamefont
  {Bernevig}},\ }\bibfield  {title} {\bibinfo {title} {Magic-angle twisted
  bilayer graphene as a topological heavy fermion problem},\ }\href
  {https://doi.org/10.1103/PhysRevLett.129.047601} {\bibfield  {journal}
  {\bibinfo  {journal} {Phys. Rev. Lett.}\ }\textbf {\bibinfo {volume} {129}},\
  \bibinfo {pages} {047601} (\bibinfo {year} {2022})}\BibitemShut {NoStop}%
\bibitem [{\citenamefont {Checkelsky}\ \emph {et~al.}(2024)\citenamefont
  {Checkelsky}, \citenamefont {Bernevig}, \citenamefont {Coleman},
  \citenamefont {Si},\ and\ \citenamefont {Paschen}}]{Checkelsky24}%
  \BibitemOpen
  \bibfield  {author} {\bibinfo {author} {\bibfnamefont {J.~G.}\ \bibnamefont
  {Checkelsky}}, \bibinfo {author} {\bibfnamefont {B.~A.}\ \bibnamefont
  {Bernevig}}, \bibinfo {author} {\bibfnamefont {P.}~\bibnamefont {Coleman}},
  \bibinfo {author} {\bibfnamefont {Q.}~\bibnamefont {Si}},\ and\ \bibinfo
  {author} {\bibfnamefont {S.}~\bibnamefont {Paschen}},\ }\bibfield  {title}
  {\bibinfo {title} {Flat bands, strange metals and the {Kondo} effect},\
  }\href {https://doi.org/10.1038/s41578-023-00644-z} {\bibfield  {journal}
  {\bibinfo  {journal} {Nat. Rev. Mater.}\ }\textbf {\bibinfo {volume} {9}},\
  \bibinfo {pages} {509} (\bibinfo {year} {2024})}\BibitemShut {NoStop}%
\bibitem [{\citenamefont {Anderson}(2008)}]{Anderson08}%
  \BibitemOpen
  \bibfield  {author} {\bibinfo {author} {\bibfnamefont {P.~W.}\ \bibnamefont
  {Anderson}},\ }\bibfield  {title} {\bibinfo {title} {Hidden {Fermi} liquid:
  The secret of high-{$T_c$} cuprates},\ }\href
  {https://doi.org/10.1103/PhysRevB.78.174505} {\bibfield  {journal} {\bibinfo
  {journal} {Phys. Rev. B}\ }\textbf {\bibinfo {volume} {78}},\ \bibinfo
  {pages} {174505} (\bibinfo {year} {2008})}\BibitemShut {NoStop}%
\bibitem [{\citenamefont {Casey}\ and\ \citenamefont
  {Anderson}(2011)}]{CaseyAnderson11}%
  \BibitemOpen
  \bibfield  {author} {\bibinfo {author} {\bibfnamefont {P.~A.}\ \bibnamefont
  {Casey}}\ and\ \bibinfo {author} {\bibfnamefont {P.~W.}\ \bibnamefont
  {Anderson}},\ }\bibfield  {title} {\bibinfo {title} {Hidden {Fermi} liquid:
  Self-consistent theory for the normal state of high-{$T_c$}
  superconductors},\ }\href {https://doi.org/10.1103/PhysRevLett.106.097002}
  {\bibfield  {journal} {\bibinfo  {journal} {Phys. Rev. Lett.}\ }\textbf
  {\bibinfo {volume} {106}},\ \bibinfo {pages} {097002} (\bibinfo {year}
  {2011})}\BibitemShut {NoStop}%
\bibitem [{\citenamefont {Fabrizio}(2022)}]{Fabrizio22}%
  \BibitemOpen
  \bibfield  {author} {\bibinfo {author} {\bibfnamefont {M.}~\bibnamefont
  {Fabrizio}},\ }\bibfield  {title} {\bibinfo {title} {Emergent quasiparticles
  at {Luttinger} surfaces},\ }\href
  {https://doi.org/10.1038/s41467-022-29190-y} {\bibfield  {journal} {\bibinfo
  {journal} {Nat. Commun.}\ }\textbf {\bibinfo {volume} {13}},\ \bibinfo
  {pages} {1561} (\bibinfo {year} {2022})}\BibitemShut {NoStop}%
\bibitem [{\citenamefont {Yamaji}\ and\ \citenamefont
  {Imada}(2011)}]{Yamaji11}%
  \BibitemOpen
  \bibfield  {author} {\bibinfo {author} {\bibfnamefont {Y.}~\bibnamefont
  {Yamaji}}\ and\ \bibinfo {author} {\bibfnamefont {M.}~\bibnamefont {Imada}},\
  }\bibfield  {title} {\bibinfo {title} {Composite-fermion theory for
  pseudogap, {Fermi} arc, hole pocket, and non-{Fermi} liquid of underdoped
  cuprate superconductors},\ }\href
  {https://doi.org/10.1103/PhysRevLett.106.016404} {\bibfield  {journal}
  {\bibinfo  {journal} {Phys. Rev. Lett.}\ }\textbf {\bibinfo {volume} {106}},\
  \bibinfo {pages} {016404} (\bibinfo {year} {2011})}\BibitemShut {NoStop}%
\bibitem [{\citenamefont {Zhu}\ and\ \citenamefont {Zhu}(2013)}]{ZhuZhu13}%
  \BibitemOpen
  \bibfield  {author} {\bibinfo {author} {\bibfnamefont {L.}~\bibnamefont
  {Zhu}}\ and\ \bibinfo {author} {\bibfnamefont {J.-X.}\ \bibnamefont {Zhu}},\
  }\bibfield  {title} {\bibinfo {title} {Singularity in self-energy and
  composite fermion excitations of interacting electrons},\ }\href
  {https://doi.org/10.1103/PhysRevB.87.085120} {\bibfield  {journal} {\bibinfo
  {journal} {Phys. Rev. B}\ }\textbf {\bibinfo {volume} {87}},\ \bibinfo
  {pages} {085120} (\bibinfo {year} {2013})}\BibitemShut {NoStop}%
\bibitem [{\citenamefont {Sakai}\ \emph
  {et~al.}(2016{\natexlab{a}})\citenamefont {Sakai}, \citenamefont {Civelli},\
  and\ \citenamefont {Imada}}]{Sakai16PRL}%
  \BibitemOpen
  \bibfield  {author} {\bibinfo {author} {\bibfnamefont {S.}~\bibnamefont
  {Sakai}}, \bibinfo {author} {\bibfnamefont {M.}~\bibnamefont {Civelli}},\
  and\ \bibinfo {author} {\bibfnamefont {M.}~\bibnamefont {Imada}},\ }\bibfield
   {title} {\bibinfo {title} {Hidden fermionic excitation boosting
  high-temperature superconductivity in cuprates},\ }\href
  {https://doi.org/10.1103/PhysRevLett.116.057003} {\bibfield  {journal}
  {\bibinfo  {journal} {Phys. Rev. Lett.}\ }\textbf {\bibinfo {volume} {116}},\
  \bibinfo {pages} {057003} (\bibinfo {year} {2016}{\natexlab{a}})}\BibitemShut
  {NoStop}%
\bibitem [{\citenamefont {Sakai}\ \emph
  {et~al.}(2016{\natexlab{b}})\citenamefont {Sakai}, \citenamefont {Civelli},\
  and\ \citenamefont {Imada}}]{Sakai16PRB}%
  \BibitemOpen
  \bibfield  {author} {\bibinfo {author} {\bibfnamefont {S.}~\bibnamefont
  {Sakai}}, \bibinfo {author} {\bibfnamefont {M.}~\bibnamefont {Civelli}},\
  and\ \bibinfo {author} {\bibfnamefont {M.}~\bibnamefont {Imada}},\ }\bibfield
   {title} {\bibinfo {title} {Hidden-fermion representation of self-energy in
  pseudogap and superconducting states of the two-dimensional {Hubbard}
  model},\ }\href {https://doi.org/10.1103/PhysRevB.94.115130} {\bibfield
  {journal} {\bibinfo  {journal} {Phys. Rev. B}\ }\textbf {\bibinfo {volume}
  {94}},\ \bibinfo {pages} {115130} (\bibinfo {year}
  {2016}{\natexlab{b}})}\BibitemShut {NoStop}%
\bibitem [{\citenamefont {Sakai}\ \emph {et~al.}(2015)\citenamefont {Sakai},
  \citenamefont {Civelli}, \citenamefont {Nomura},\ and\ \citenamefont
  {Imada}}]{Sakai15}%
  \BibitemOpen
  \bibfield  {author} {\bibinfo {author} {\bibfnamefont {S.}~\bibnamefont
  {Sakai}}, \bibinfo {author} {\bibfnamefont {M.}~\bibnamefont {Civelli}},
  \bibinfo {author} {\bibfnamefont {Y.}~\bibnamefont {Nomura}},\ and\ \bibinfo
  {author} {\bibfnamefont {M.}~\bibnamefont {Imada}},\ }\bibfield  {title}
  {\bibinfo {title} {Hidden fermionic excitation in the superconductivity of
  the strongly attractive {Hubbard} model},\ }\href
  {https://doi.org/10.1103/PhysRevB.92.180503} {\bibfield  {journal} {\bibinfo
  {journal} {Phys. Rev. B}\ }\textbf {\bibinfo {volume} {92}},\ \bibinfo
  {pages} {180503(R)} (\bibinfo {year} {2015})}\BibitemShut {NoStop}%
\bibitem [{\citenamefont {Zhang}\ and\ \citenamefont
  {Sachdev}(2020)}]{ZhangSachdev20}%
  \BibitemOpen
  \bibfield  {author} {\bibinfo {author} {\bibfnamefont {Y.-H.}\ \bibnamefont
  {Zhang}}\ and\ \bibinfo {author} {\bibfnamefont {S.}~\bibnamefont
  {Sachdev}},\ }\bibfield  {title} {\bibinfo {title} {From the pseudogap metal
  to the {Fermi} liquid using ancilla qubits},\ }\href
  {https://doi.org/10.1103/PhysRevResearch.2.023172} {\bibfield  {journal}
  {\bibinfo  {journal} {Phys. Rev. Res.}\ }\textbf {\bibinfo {volume} {2}},\
  \bibinfo {pages} {023172} (\bibinfo {year} {2020})}\BibitemShut {NoStop}%
\bibitem [{\citenamefont {Mascot}\ \emph {et~al.}(2022)\citenamefont {Mascot},
  \citenamefont {Nikolaenko}, \citenamefont {Tikhanovskaya}, \citenamefont
  {Zhang}, \citenamefont {Morr},\ and\ \citenamefont {Sachdev}}]{Mascot22}%
  \BibitemOpen
  \bibfield  {author} {\bibinfo {author} {\bibfnamefont {E.}~\bibnamefont
  {Mascot}}, \bibinfo {author} {\bibfnamefont {A.}~\bibnamefont {Nikolaenko}},
  \bibinfo {author} {\bibfnamefont {M.}~\bibnamefont {Tikhanovskaya}}, \bibinfo
  {author} {\bibfnamefont {Y.-H.}\ \bibnamefont {Zhang}}, \bibinfo {author}
  {\bibfnamefont {D.~K.}\ \bibnamefont {Morr}},\ and\ \bibinfo {author}
  {\bibfnamefont {S.}~\bibnamefont {Sachdev}},\ }\bibfield  {title} {\bibinfo
  {title} {Electronic spectra with paramagnon fractionalization in the
  single-band {Hubbard} model},\ }\href
  {https://doi.org/10.1103/PhysRevB.105.075146} {\bibfield  {journal} {\bibinfo
   {journal} {Phys. Rev. B}\ }\textbf {\bibinfo {volume} {105}},\ \bibinfo
  {pages} {075146} (\bibinfo {year} {2022})}\BibitemShut {NoStop}%
\bibitem [{\citenamefont {Imada}\ and\ \citenamefont
  {Suzuki}(2019)}]{ImadaSuzuki19}%
  \BibitemOpen
  \bibfield  {author} {\bibinfo {author} {\bibfnamefont {M.}~\bibnamefont
  {Imada}}\ and\ \bibinfo {author} {\bibfnamefont {T.~J.}\ \bibnamefont
  {Suzuki}},\ }\bibfield  {title} {\bibinfo {title} {Excitons and dark fermions
  as origins of {Mott} gap, pseudogap and superconductivity in cuprate
  superconductors---general concept and basic formalism based on gap physics},\
  }\href {https://doi.org/10.7566/JPSJ.88.024701} {\bibfield  {journal}
  {\bibinfo  {journal} {J. Phys. Soc. Jpn.}\ }\textbf {\bibinfo {volume}
  {88}},\ \bibinfo {pages} {024701} (\bibinfo {year} {2019})}\BibitemShut
  {NoStop}%
\bibitem [{\citenamefont {Ido}\ \emph {et~al.}(2020)\citenamefont {Ido},
  \citenamefont {Imada},\ and\ \citenamefont {Misawa}}]{Ido20}%
  \BibitemOpen
  \bibfield  {author} {\bibinfo {author} {\bibfnamefont {K.}~\bibnamefont
  {Ido}}, \bibinfo {author} {\bibfnamefont {M.}~\bibnamefont {Imada}},\ and\
  \bibinfo {author} {\bibfnamefont {T.}~\bibnamefont {Misawa}},\ }\bibfield
  {title} {\bibinfo {title} {Charge dynamics of correlated electrons:
  Variational description with inclusion of composite fermions},\ }\href
  {https://doi.org/10.1103/PhysRevB.101.075124} {\bibfield  {journal} {\bibinfo
   {journal} {Phys. Rev. B}\ }\textbf {\bibinfo {volume} {101}},\ \bibinfo
  {pages} {075124} (\bibinfo {year} {2020})}\BibitemShut {NoStop}%
\bibitem [{\citenamefont {Pelz}\ \emph
  {et~al.}(2026{\natexlab{a}})\citenamefont {Pelz}, \citenamefont {Kotliar},
  \citenamefont {{von Delft}},\ and\ \citenamefont {Gleis}}]{Pelz26a}%
  \BibitemOpen
  \bibfield  {author} {\bibinfo {author} {\bibfnamefont {M.}~\bibnamefont
  {Pelz}}, \bibinfo {author} {\bibfnamefont {G.}~\bibnamefont {Kotliar}},
  \bibinfo {author} {\bibfnamefont {J.}~\bibnamefont {{von Delft}}},\ and\
  \bibinfo {author} {\bibfnamefont {A.}~\bibnamefont {Gleis}},\ }\href@noop {}
  {\bibinfo {title} {Quantum criticality in the two-dimensional {Hubbard}
  model}} (\bibinfo {year} {2026}{\natexlab{a}}),\ \Eprint
  {https://arxiv.org/abs/2605.15059} {arXiv:2605.15059 [cond-mat.str-el]}
  \BibitemShut {NoStop}%
\bibitem [{\citenamefont {Pelz}\ \emph
  {et~al.}(2026{\natexlab{b}})\citenamefont {Pelz}, \citenamefont {Kotliar},
  \citenamefont {{von Delft}},\ and\ \citenamefont {Gleis}}]{Pelz26b}%
  \BibitemOpen
  \bibfield  {author} {\bibinfo {author} {\bibfnamefont {M.}~\bibnamefont
  {Pelz}}, \bibinfo {author} {\bibfnamefont {G.}~\bibnamefont {Kotliar}},
  \bibinfo {author} {\bibfnamefont {J.}~\bibnamefont {{von Delft}}},\ and\
  \bibinfo {author} {\bibfnamefont {A.}~\bibnamefont {Gleis}},\ }\href@noop {}
  {\bibinfo {title} {Dynamical scaling near the pseudogap quantum critical
  point of the two-dimensional {Hubbard} model}} (\bibinfo {year}
  {2026}{\natexlab{b}}),\ \Eprint {https://arxiv.org/abs/2605.15060}
  {arXiv:2605.15060 [cond-mat.str-el]} \BibitemShut {NoStop}%
\bibitem [{\citenamefont {Mancini}\ and\ \citenamefont
  {Avella}(2004)}]{ManciniAvella04}%
  \BibitemOpen
  \bibfield  {author} {\bibinfo {author} {\bibfnamefont {F.}~\bibnamefont
  {Mancini}}\ and\ \bibinfo {author} {\bibfnamefont {A.}~\bibnamefont
  {Avella}},\ }\bibfield  {title} {\bibinfo {title} {The {Hubbard} model within
  the equations of motion approach},\ }\href
  {https://doi.org/10.1080/00018730412331303722} {\bibfield  {journal}
  {\bibinfo  {journal} {Adv. Phys.}\ }\textbf {\bibinfo {volume} {53}},\
  \bibinfo {pages} {537} (\bibinfo {year} {2004})}\BibitemShut {NoStop}%
\bibitem [{\citenamefont {Avella}\ \emph {et~al.}(1998)\citenamefont {Avella},
  \citenamefont {Mancini}, \citenamefont {Villani}, \citenamefont
  {Siurakshina},\ and\ \citenamefont {Yushankhai}}]{AvellaMancini98}%
  \BibitemOpen
  \bibfield  {author} {\bibinfo {author} {\bibfnamefont {A.}~\bibnamefont
  {Avella}}, \bibinfo {author} {\bibfnamefont {F.}~\bibnamefont {Mancini}},
  \bibinfo {author} {\bibfnamefont {D.}~\bibnamefont {Villani}}, \bibinfo
  {author} {\bibfnamefont {L.}~\bibnamefont {Siurakshina}},\ and\ \bibinfo
  {author} {\bibfnamefont {V.~Y.}\ \bibnamefont {Yushankhai}},\ }\bibfield
  {title} {\bibinfo {title} {The {Hubbard} model in the two-pole
  approximation},\ }\href {https://doi.org/10.1142/S0217979298000065}
  {\bibfield  {journal} {\bibinfo  {journal} {Int. J. Mod. Phys. B}\ }\textbf
  {\bibinfo {volume} {12}},\ \bibinfo {pages} {81} (\bibinfo {year}
  {1998})}\BibitemShut {NoStop}%
\bibitem [{\citenamefont {Avella}(2014)}]{Avella14}%
  \BibitemOpen
  \bibfield  {author} {\bibinfo {author} {\bibfnamefont {A.}~\bibnamefont
  {Avella}},\ }\bibfield  {title} {\bibinfo {title} {The {Hubbard} model beyond
  the two-pole approximation: a composite operator method study},\ }\href
  {https://doi.org/10.1140/epjb/e2014-40630-7} {\bibfield  {journal} {\bibinfo
  {journal} {Eur. Phys. J. B}\ }\textbf {\bibinfo {volume} {87}},\ \bibinfo
  {pages} {45} (\bibinfo {year} {2014})}\BibitemShut {NoStop}%
\bibitem [{\citenamefont {Ciolo}\ and\ \citenamefont
  {Avella}(2018)}]{DiCioloAvella18}%
  \BibitemOpen
  \bibfield  {author} {\bibinfo {author} {\bibfnamefont {A.~D.}\ \bibnamefont
  {Ciolo}}\ and\ \bibinfo {author} {\bibfnamefont {A.}~\bibnamefont {Avella}},\
  }\bibfield  {title} {\bibinfo {title} {Single-particle properties of the
  {Hubbard} model in a novel three-pole approximation},\ }\href
  {https://doi.org/10.1016/j.physb.2017.09.051} {\bibfield  {journal} {\bibinfo
   {journal} {Physica B}\ }\textbf {\bibinfo {volume} {536}},\ \bibinfo {pages}
  {687} (\bibinfo {year} {2018})}\BibitemShut {NoStop}%
\bibitem [{\citenamefont {Hubbard}(1965)}]{Hubbard65}%
  \BibitemOpen
  \bibfield  {author} {\bibinfo {author} {\bibfnamefont {J.}~\bibnamefont
  {Hubbard}},\ }\bibfield  {title} {\bibinfo {title} {Electron correlations in
  narrow energy bands. {IV}. {The} atomic representation},\ }\href
  {https://doi.org/10.1098/rspa.1965.0124} {\bibfield  {journal} {\bibinfo
  {journal} {Proc. R. Soc. London, Ser. A}\ }\textbf {\bibinfo {volume}
  {285}},\ \bibinfo {pages} {542} (\bibinfo {year} {1965})}\BibitemShut
  {NoStop}%
\bibitem [{\citenamefont {Gleis}\ and\ \citenamefont {Kotliar}(2026)}]{GK26}%
  \BibitemOpen
  \bibfield  {author} {\bibinfo {author} {\bibfnamefont {A.}~\bibnamefont
  {Gleis}}\ and\ \bibinfo {author} {\bibfnamefont {G.}~\bibnamefont
  {Kotliar}},\ }\href@noop {} {\bibinfo {title} {Pseudogapped {Fermi} liquids
  from emergent quasiparticles}} (\bibinfo {year} {2026}),\ \Eprint
  {https://arxiv.org/abs/2603.15560} {arXiv:2603.15560 [cond-mat.str-el]}
  \BibitemShut {NoStop}%
\bibitem [{\citenamefont {Zwanzig}(1961)}]{Zwanzig61}%
  \BibitemOpen
  \bibfield  {author} {\bibinfo {author} {\bibfnamefont {R.}~\bibnamefont
  {Zwanzig}},\ }\bibfield  {title} {\bibinfo {title} {Memory effects in
  irreversible thermodynamics},\ }\href
  {https://doi.org/10.1103/PhysRev.124.983} {\bibfield  {journal} {\bibinfo
  {journal} {Phys. Rev.}\ }\textbf {\bibinfo {volume} {124}},\ \bibinfo {pages}
  {983} (\bibinfo {year} {1961})}\BibitemShut {NoStop}%
\bibitem [{\citenamefont {Mori}(1965{\natexlab{a}})}]{Mori65a}%
  \BibitemOpen
  \bibfield  {author} {\bibinfo {author} {\bibfnamefont {H.}~\bibnamefont
  {Mori}},\ }\bibfield  {title} {\bibinfo {title} {Transport, collective
  motion, and {Brownian} motion},\ }\href {https://doi.org/10.1143/PTP.33.423}
  {\bibfield  {journal} {\bibinfo  {journal} {Prog. Theor. Phys.}\ }\textbf
  {\bibinfo {volume} {33}},\ \bibinfo {pages} {423} (\bibinfo {year}
  {1965}{\natexlab{a}})}\BibitemShut {NoStop}%
\bibitem [{\citenamefont {Roth}(1969)}]{Roth69}%
  \BibitemOpen
  \bibfield  {author} {\bibinfo {author} {\bibfnamefont {L.~M.}\ \bibnamefont
  {Roth}},\ }\bibfield  {title} {\bibinfo {title} {Electron correlation in
  narrow energy bands. {I}. {The} two-pole approximation in a narrow $s$
  band},\ }\href {https://doi.org/10.1103/PhysRev.184.451} {\bibfield
  {journal} {\bibinfo  {journal} {Phys. Rev.}\ }\textbf {\bibinfo {volume}
  {184}},\ \bibinfo {pages} {451} (\bibinfo {year} {1969})}\BibitemShut
  {NoStop}%
\bibitem [{\citenamefont {Prelov{\v{s}}ek}\ and\ \citenamefont
  {Ram{\v{s}}ak}(2001)}]{PrelovsekRamsak01}%
  \BibitemOpen
  \bibfield  {author} {\bibinfo {author} {\bibfnamefont {P.}~\bibnamefont
  {Prelov{\v{s}}ek}}\ and\ \bibinfo {author} {\bibfnamefont {A.}~\bibnamefont
  {Ram{\v{s}}ak}},\ }\bibfield  {title} {\bibinfo {title} {Spectral functions
  and pseudogap in the $t$-$j$ model},\ }\href
  {https://doi.org/10.1103/PhysRevB.63.180506} {\bibfield  {journal} {\bibinfo
  {journal} {Phys. Rev. B}\ }\textbf {\bibinfo {volume} {63}},\ \bibinfo
  {pages} {180506} (\bibinfo {year} {2001})}\BibitemShut {NoStop}%
\bibitem [{\citenamefont {Prelov{\v{s}}ek}\ and\ \citenamefont
  {Ram{\v{s}}ak}(2002)}]{PrelovsekRamsak02}%
  \BibitemOpen
  \bibfield  {author} {\bibinfo {author} {\bibfnamefont {P.}~\bibnamefont
  {Prelov{\v{s}}ek}}\ and\ \bibinfo {author} {\bibfnamefont {A.}~\bibnamefont
  {Ram{\v{s}}ak}},\ }\bibfield  {title} {\bibinfo {title} {Spectral functions,
  {Fermi} surface, and pseudogap in the $t$-$j$ model},\ }\href
  {https://doi.org/10.1103/PhysRevB.65.174529} {\bibfield  {journal} {\bibinfo
  {journal} {Phys. Rev. B}\ }\textbf {\bibinfo {volume} {65}},\ \bibinfo
  {pages} {174529} (\bibinfo {year} {2002})}\BibitemShut {NoStop}%
\bibitem [{\citenamefont {Plakida}\ and\ \citenamefont
  {Oudovenko}(2007)}]{PlakidaOudovenko07}%
  \BibitemOpen
  \bibfield  {author} {\bibinfo {author} {\bibfnamefont {N.~M.}\ \bibnamefont
  {Plakida}}\ and\ \bibinfo {author} {\bibfnamefont {V.~S.}\ \bibnamefont
  {Oudovenko}},\ }\bibfield  {title} {\bibinfo {title} {Electron spectrum in
  high-temperature cuprate superconductors},\ }\href
  {https://doi.org/10.1134/S1063776107020082} {\bibfield  {journal} {\bibinfo
  {journal} {J. Exp. Theor. Phys.}\ }\textbf {\bibinfo {volume} {104}},\
  \bibinfo {pages} {230} (\bibinfo {year} {2007})}\BibitemShut {NoStop}%
\bibitem [{\citenamefont {Plakida}\ and\ \citenamefont
  {Oudovenko}(2014)}]{PlakidaOudovenko14}%
  \BibitemOpen
  \bibfield  {author} {\bibinfo {author} {\bibfnamefont {N.~M.}\ \bibnamefont
  {Plakida}}\ and\ \bibinfo {author} {\bibfnamefont {V.~S.}\ \bibnamefont
  {Oudovenko}},\ }\bibfield  {title} {\bibinfo {title} {Kinematic
  spin-fluctuation mechanism of high-temperature superconductivity},\ }\href
  {https://doi.org/10.1134/S1063776114080123} {\bibfield  {journal} {\bibinfo
  {journal} {J. Exp. Theor. Phys.}\ }\textbf {\bibinfo {volume} {119}},\
  \bibinfo {pages} {554} (\bibinfo {year} {2014})}\BibitemShut {NoStop}%
\bibitem [{\citenamefont {Feshbach}\ \emph {et~al.}(1967)\citenamefont
  {Feshbach}, \citenamefont {Kerman},\ and\ \citenamefont
  {Lemmer}}]{Feshbach67}%
  \BibitemOpen
  \bibfield  {author} {\bibinfo {author} {\bibfnamefont {H.}~\bibnamefont
  {Feshbach}}, \bibinfo {author} {\bibfnamefont {A.~K.}\ \bibnamefont
  {Kerman}},\ and\ \bibinfo {author} {\bibfnamefont {R.~H.}\ \bibnamefont
  {Lemmer}},\ }\bibfield  {title} {\bibinfo {title} {Intermediate structure and
  doorway states in nuclear reactions},\ }\href
  {https://doi.org/10.1016/0003-4916(67)90235-7} {\bibfield  {journal}
  {\bibinfo  {journal} {Ann. Phys. (N.Y.)}\ }\textbf {\bibinfo {volume} {41}},\
  \bibinfo {pages} {230} (\bibinfo {year} {1967})}\BibitemShut {NoStop}%
\bibitem [{\citenamefont {Bickers}\ \emph {et~al.}(1989)\citenamefont
  {Bickers}, \citenamefont {Scalapino},\ and\ \citenamefont
  {White}}]{BickersScalapinoWhite89}%
  \BibitemOpen
  \bibfield  {author} {\bibinfo {author} {\bibfnamefont {N.~E.}\ \bibnamefont
  {Bickers}}, \bibinfo {author} {\bibfnamefont {D.~J.}\ \bibnamefont
  {Scalapino}},\ and\ \bibinfo {author} {\bibfnamefont {S.~R.}\ \bibnamefont
  {White}},\ }\bibfield  {title} {\bibinfo {title} {Conserving approximations
  for strongly correlated electron systems: {Bethe-Salpeter} equation and
  dynamics for the two-dimensional {Hubbard} model},\ }\href
  {https://doi.org/10.1103/PhysRevLett.62.961} {\bibfield  {journal} {\bibinfo
  {journal} {Phys. Rev. Lett.}\ }\textbf {\bibinfo {volume} {62}},\ \bibinfo
  {pages} {961} (\bibinfo {year} {1989})}\BibitemShut {NoStop}%
\bibitem [{\citenamefont {Vilk}\ and\ \citenamefont
  {Tremblay}(1997)}]{VilkTremblay97}%
  \BibitemOpen
  \bibfield  {author} {\bibinfo {author} {\bibfnamefont {Y.~M.}\ \bibnamefont
  {Vilk}}\ and\ \bibinfo {author} {\bibfnamefont {A.-M.~S.}\ \bibnamefont
  {Tremblay}},\ }\bibfield  {title} {\bibinfo {title} {Non-perturbative
  many-body approach to the {Hubbard} model and single-particle pseudogap},\
  }\href {https://doi.org/10.1051/jp1:1997135} {\bibfield  {journal} {\bibinfo
  {journal} {J. Phys. I France}\ }\textbf {\bibinfo {volume} {7}},\ \bibinfo
  {pages} {1309} (\bibinfo {year} {1997})}\BibitemShut {NoStop}%
\bibitem [{\citenamefont {Abanov}\ \emph {et~al.}(2003)\citenamefont {Abanov},
  \citenamefont {Chubukov},\ and\ \citenamefont
  {Schmalian}}]{AbanovChubukov03}%
  \BibitemOpen
  \bibfield  {author} {\bibinfo {author} {\bibfnamefont {A.}~\bibnamefont
  {Abanov}}, \bibinfo {author} {\bibfnamefont {A.~V.}\ \bibnamefont
  {Chubukov}},\ and\ \bibinfo {author} {\bibfnamefont {J.}~\bibnamefont
  {Schmalian}},\ }\bibfield  {title} {\bibinfo {title} {Quantum-critical theory
  of the spin-fermion model and its application to cuprates: normal state
  analysis},\ }\href {https://doi.org/10.1080/0001873021000057123} {\bibfield
  {journal} {\bibinfo  {journal} {Adv. Phys.}\ }\textbf {\bibinfo {volume}
  {52}},\ \bibinfo {pages} {119} (\bibinfo {year} {2003})}\BibitemShut
  {NoStop}%
\bibitem [{\citenamefont {Mori}(1965{\natexlab{b}})}]{Mori65b}%
  \BibitemOpen
  \bibfield  {author} {\bibinfo {author} {\bibfnamefont {H.}~\bibnamefont
  {Mori}},\ }\bibfield  {title} {\bibinfo {title} {A continued-fraction
  representation of the time-correlation functions},\ }\href
  {https://doi.org/10.1143/PTP.34.399} {\bibfield  {journal} {\bibinfo
  {journal} {Prog. Theor. Phys.}\ }\textbf {\bibinfo {volume} {34}},\ \bibinfo
  {pages} {399} (\bibinfo {year} {1965}{\natexlab{b}})}\BibitemShut {NoStop}%
\bibitem [{\citenamefont {Sen}\ \emph {et~al.}(2020)\citenamefont {Sen},
  \citenamefont {Wong},\ and\ \citenamefont {Mitchell}}]{Sen20}%
  \BibitemOpen
  \bibfield  {author} {\bibinfo {author} {\bibfnamefont {S.}~\bibnamefont
  {Sen}}, \bibinfo {author} {\bibfnamefont {P.~J.}\ \bibnamefont {Wong}},\ and\
  \bibinfo {author} {\bibfnamefont {A.~K.}\ \bibnamefont {Mitchell}},\
  }\bibfield  {title} {\bibinfo {title} {The {Mott} transition as a topological
  phase transition},\ }\href {https://doi.org/10.1103/PhysRevB.102.081110}
  {\bibfield  {journal} {\bibinfo  {journal} {Phys. Rev. B}\ }\textbf {\bibinfo
  {volume} {102}},\ \bibinfo {pages} {081110} (\bibinfo {year}
  {2020})}\BibitemShut {NoStop}%
\bibitem [{\citenamefont {Pelz}\ \emph
  {et~al.}(2026{\natexlab{c}})\citenamefont {Pelz}, \citenamefont {{von
  Delft}},\ and\ \citenamefont {Gleis}}]{Pelz26L}%
  \BibitemOpen
  \bibfield  {author} {\bibinfo {author} {\bibfnamefont {M.}~\bibnamefont
  {Pelz}}, \bibinfo {author} {\bibfnamefont {J.}~\bibnamefont {{von Delft}}},\
  and\ \bibinfo {author} {\bibfnamefont {A.}~\bibnamefont {Gleis}},\
  }\href@noop {} {\bibinfo {title} {Liouvillian interpolation of the
  self-energy of cluster dynamical mean-field theories}} (\bibinfo {year}
  {2026}{\natexlab{c}}),\ \Eprint {https://arxiv.org/abs/2602.16351}
  {arXiv:2602.16351 [cond-mat.str-el]} \BibitemShut {NoStop}%
\bibitem [{\citenamefont {Gramsch}\ and\ \citenamefont
  {Potthoff}(2015)}]{GramschPotthoff15}%
  \BibitemOpen
  \bibfield  {author} {\bibinfo {author} {\bibfnamefont {C.}~\bibnamefont
  {Gramsch}}\ and\ \bibinfo {author} {\bibfnamefont {M.}~\bibnamefont
  {Potthoff}},\ }\bibfield  {title} {\bibinfo {title} {Lehmann representation
  of the nonequilibrium self-energy},\ }\href
  {https://doi.org/10.1103/PhysRevB.92.235135} {\bibfield  {journal} {\bibinfo
  {journal} {Phys. Rev. B}\ }\textbf {\bibinfo {volume} {92}},\ \bibinfo
  {pages} {235135} (\bibinfo {year} {2015})}\BibitemShut {NoStop}%
\bibitem [{\citenamefont {Gagliano}\ and\ \citenamefont
  {Balseiro}(1987)}]{GaglianoBalseiro87}%
  \BibitemOpen
  \bibfield  {author} {\bibinfo {author} {\bibfnamefont {E.~R.}\ \bibnamefont
  {Gagliano}}\ and\ \bibinfo {author} {\bibfnamefont {C.~A.}\ \bibnamefont
  {Balseiro}},\ }\bibfield  {title} {\bibinfo {title} {Dynamical properties of
  quantum many-body systems at zero temperature},\ }\href
  {https://doi.org/10.1103/PhysRevLett.59.2999} {\bibfield  {journal} {\bibinfo
   {journal} {Phys. Rev. Lett.}\ }\textbf {\bibinfo {volume} {59}},\ \bibinfo
  {pages} {2999} (\bibinfo {year} {1987})}\BibitemShut {NoStop}%
\bibitem [{\citenamefont {Dagotto}(1994)}]{Dagotto94}%
  \BibitemOpen
  \bibfield  {author} {\bibinfo {author} {\bibfnamefont {E.}~\bibnamefont
  {Dagotto}},\ }\bibfield  {title} {\bibinfo {title} {Correlated electrons in
  high-temperature superconductors},\ }\href
  {https://doi.org/10.1103/RevModPhys.66.763} {\bibfield  {journal} {\bibinfo
  {journal} {Rev. Mod. Phys.}\ }\textbf {\bibinfo {volume} {66}},\ \bibinfo
  {pages} {763} (\bibinfo {year} {1994})}\BibitemShut {NoStop}%
\bibitem [{\citenamefont {Eder}\ \emph {et~al.}(2011)\citenamefont {Eder},
  \citenamefont {Seki},\ and\ \citenamefont {Ohta}}]{Eder11}%
  \BibitemOpen
  \bibfield  {author} {\bibinfo {author} {\bibfnamefont {R.}~\bibnamefont
  {Eder}}, \bibinfo {author} {\bibfnamefont {K.}~\bibnamefont {Seki}},\ and\
  \bibinfo {author} {\bibfnamefont {Y.}~\bibnamefont {Ohta}},\ }\bibfield
  {title} {\bibinfo {title} {Self-energy and {Fermi} surface of the
  two-dimensional {Hubbard} model},\ }\href
  {https://doi.org/10.1103/PhysRevB.83.205137} {\bibfield  {journal} {\bibinfo
  {journal} {Phys. Rev. B}\ }\textbf {\bibinfo {volume} {83}},\ \bibinfo
  {pages} {205137} (\bibinfo {year} {2011})}\BibitemShut {NoStop}%
\bibitem [{\citenamefont {Badoux}\ \emph {et~al.}(2016)\citenamefont {Badoux},
  \citenamefont {Tabis}, \citenamefont {Lalibert{\'e}}, \citenamefont
  {Grissonnanche}, \citenamefont {Vignolle}, \citenamefont {Vignolles},
  \citenamefont {B{\'e}ard}, \citenamefont {Bonn}, \citenamefont {Hardy},
  \citenamefont {Liang}, \citenamefont {Doiron-Leyraud}, \citenamefont
  {Taillefer},\ and\ \citenamefont {Proust}}]{Badoux16}%
  \BibitemOpen
  \bibfield  {author} {\bibinfo {author} {\bibfnamefont {S.}~\bibnamefont
  {Badoux}}, \bibinfo {author} {\bibfnamefont {W.}~\bibnamefont {Tabis}},
  \bibinfo {author} {\bibfnamefont {F.}~\bibnamefont {Lalibert{\'e}}}, \bibinfo
  {author} {\bibfnamefont {G.}~\bibnamefont {Grissonnanche}}, \bibinfo {author}
  {\bibfnamefont {B.}~\bibnamefont {Vignolle}}, \bibinfo {author}
  {\bibfnamefont {D.}~\bibnamefont {Vignolles}}, \bibinfo {author}
  {\bibfnamefont {J.}~\bibnamefont {B{\'e}ard}}, \bibinfo {author}
  {\bibfnamefont {D.~A.}\ \bibnamefont {Bonn}}, \bibinfo {author}
  {\bibfnamefont {W.~N.}\ \bibnamefont {Hardy}}, \bibinfo {author}
  {\bibfnamefont {R.}~\bibnamefont {Liang}}, \bibinfo {author} {\bibfnamefont
  {N.}~\bibnamefont {Doiron-Leyraud}}, \bibinfo {author} {\bibfnamefont
  {L.}~\bibnamefont {Taillefer}},\ and\ \bibinfo {author} {\bibfnamefont
  {C.}~\bibnamefont {Proust}},\ }\bibfield  {title} {\bibinfo {title} {Change
  of carrier density at the pseudogap critical point of a cuprate
  superconductor},\ }\href {https://doi.org/10.1038/nature16983} {\bibfield
  {journal} {\bibinfo  {journal} {Nature (London)}\ }\textbf {\bibinfo {volume}
  {531}},\ \bibinfo {pages} {210} (\bibinfo {year} {2016})}\BibitemShut
  {NoStop}%
\bibitem [{\citenamefont {Wu}\ \emph {et~al.}(2018)\citenamefont {Wu},
  \citenamefont {Scheurer}, \citenamefont {Chatterjee}, \citenamefont
  {Sachdev}, \citenamefont {Georges},\ and\ \citenamefont {Ferrero}}]{Wu18}%
  \BibitemOpen
  \bibfield  {author} {\bibinfo {author} {\bibfnamefont {W.}~\bibnamefont
  {Wu}}, \bibinfo {author} {\bibfnamefont {M.~S.}\ \bibnamefont {Scheurer}},
  \bibinfo {author} {\bibfnamefont {S.}~\bibnamefont {Chatterjee}}, \bibinfo
  {author} {\bibfnamefont {S.}~\bibnamefont {Sachdev}}, \bibinfo {author}
  {\bibfnamefont {A.}~\bibnamefont {Georges}},\ and\ \bibinfo {author}
  {\bibfnamefont {M.}~\bibnamefont {Ferrero}},\ }\bibfield  {title} {\bibinfo
  {title} {Pseudogap and {Fermi}-surface topology in the two-dimensional
  {Hubbard} model},\ }\href {https://doi.org/10.1103/PhysRevX.8.021048}
  {\bibfield  {journal} {\bibinfo  {journal} {Phys. Rev. X}\ }\textbf {\bibinfo
  {volume} {8}},\ \bibinfo {pages} {021048} (\bibinfo {year}
  {2018})}\BibitemShut {NoStop}%
\bibitem [{\citenamefont {Sakai}\ \emph {et~al.}(2018)\citenamefont {Sakai},
  \citenamefont {Civelli},\ and\ \citenamefont {Imada}}]{Sakai18}%
  \BibitemOpen
  \bibfield  {author} {\bibinfo {author} {\bibfnamefont {S.}~\bibnamefont
  {Sakai}}, \bibinfo {author} {\bibfnamefont {M.}~\bibnamefont {Civelli}},\
  and\ \bibinfo {author} {\bibfnamefont {M.}~\bibnamefont {Imada}},\ }\bibfield
   {title} {\bibinfo {title} {Direct connection between {Mott} insulator and
  $d$-wave high-temperature superconductor revealed by continuous evolution of
  self-energy poles},\ }\href {https://doi.org/10.1103/PhysRevB.98.195109}
  {\bibfield  {journal} {\bibinfo  {journal} {Phys. Rev. B}\ }\textbf {\bibinfo
  {volume} {98}},\ \bibinfo {pages} {195109} (\bibinfo {year}
  {2018})}\BibitemShut {NoStop}%
\bibitem [{\citenamefont {{{\v{S}}imkovic IV}}\ \emph
  {et~al.}(2024)\citenamefont {{{\v{S}}imkovic IV}}, \citenamefont {Rossi},
  \citenamefont {Georges},\ and\ \citenamefont {Ferrero}}]{Simkovic24}%
  \BibitemOpen
  \bibfield  {author} {\bibinfo {author} {\bibfnamefont {F.}~\bibnamefont
  {{{\v{S}}imkovic IV}}}, \bibinfo {author} {\bibfnamefont {R.}~\bibnamefont
  {Rossi}}, \bibinfo {author} {\bibfnamefont {A.}~\bibnamefont {Georges}},\
  and\ \bibinfo {author} {\bibfnamefont {M.}~\bibnamefont {Ferrero}},\
  }\bibfield  {title} {\bibinfo {title} {Origin and fate of the pseudogap in
  the doped {Hubbard} model},\ }\href {https://doi.org/10.1126/science.ade9194}
  {\bibfield  {journal} {\bibinfo  {journal} {Science}\ }\textbf {\bibinfo
  {volume} {385}},\ \bibinfo {pages} {eade9194} (\bibinfo {year}
  {2024})}\BibitemShut {NoStop}%
\bibitem [{\citenamefont {Yu}\ \emph {et~al.}(2024)\citenamefont {Yu},
  \citenamefont {Iskakov}, \citenamefont {Gull}, \citenamefont {Held},\ and\
  \citenamefont {Krien}}]{Yu24}%
  \BibitemOpen
  \bibfield  {author} {\bibinfo {author} {\bibfnamefont {Y.}~\bibnamefont
  {Yu}}, \bibinfo {author} {\bibfnamefont {S.}~\bibnamefont {Iskakov}},
  \bibinfo {author} {\bibfnamefont {E.}~\bibnamefont {Gull}}, \bibinfo {author}
  {\bibfnamefont {K.}~\bibnamefont {Held}},\ and\ \bibinfo {author}
  {\bibfnamefont {F.}~\bibnamefont {Krien}},\ }\bibfield  {title} {\bibinfo
  {title} {Unambiguous fluctuation decomposition of the self-energy: pseudogap
  physics beyond spin fluctuations},\ }\href
  {https://doi.org/10.1103/PhysRevLett.132.216501} {\bibfield  {journal}
  {\bibinfo  {journal} {Phys. Rev. Lett.}\ }\textbf {\bibinfo {volume} {132}},\
  \bibinfo {pages} {216501} (\bibinfo {year} {2024})}\BibitemShut {NoStop}%
\bibitem [{\citenamefont {Sim{\'o}n}\ \emph {et~al.}(1997)\citenamefont
  {Sim{\'o}n}, \citenamefont {Aligia},\ and\ \citenamefont {Gagliano}}]{SAG97}%
  \BibitemOpen
  \bibfield  {author} {\bibinfo {author} {\bibfnamefont {M.~E.}\ \bibnamefont
  {Sim{\'o}n}}, \bibinfo {author} {\bibfnamefont {A.~A.}\ \bibnamefont
  {Aligia}},\ and\ \bibinfo {author} {\bibfnamefont {E.~R.}\ \bibnamefont
  {Gagliano}},\ }\bibfield  {title} {\bibinfo {title} {Optical properties of an
  effective one-band {Hubbard} model for the cuprates},\ }\href
  {https://doi.org/10.1103/PhysRevB.56.5637} {\bibfield  {journal} {\bibinfo
  {journal} {Phys. Rev. B}\ }\textbf {\bibinfo {volume} {56}},\ \bibinfo
  {pages} {5637} (\bibinfo {year} {1997})}\BibitemShut {NoStop}%
\bibitem [{\citenamefont {Jiang}\ \emph {et~al.}(2023)\citenamefont {Jiang},
  \citenamefont {Scalapino},\ and\ \citenamefont {White}}]{JSW23}%
  \BibitemOpen
  \bibfield  {author} {\bibinfo {author} {\bibfnamefont {S.}~\bibnamefont
  {Jiang}}, \bibinfo {author} {\bibfnamefont {D.~J.}\ \bibnamefont
  {Scalapino}},\ and\ \bibinfo {author} {\bibfnamefont {S.~R.}\ \bibnamefont
  {White}},\ }\bibfield  {title} {\bibinfo {title} {Density matrix
  renormalization group based downfolding of the three-band {Hubbard} model:
  Importance of density-assisted hopping},\ }\href
  {https://doi.org/10.1103/PhysRevB.108.L161111} {\bibfield  {journal}
  {\bibinfo  {journal} {Phys. Rev. B}\ }\textbf {\bibinfo {volume} {108}},\
  \bibinfo {pages} {L161111} (\bibinfo {year} {2023})}\BibitemShut {NoStop}%
\bibitem [{\citenamefont {Pangburn}\ \emph {et~al.}(2025)\citenamefont
  {Pangburn}, \citenamefont {P{\'e}pin},\ and\ \citenamefont
  {Banerjee}}]{Pangburn25}%
  \BibitemOpen
  \bibfield  {author} {\bibinfo {author} {\bibfnamefont {E.}~\bibnamefont
  {Pangburn}}, \bibinfo {author} {\bibfnamefont {C.}~\bibnamefont
  {P{\'e}pin}},\ and\ \bibinfo {author} {\bibfnamefont {A.}~\bibnamefont
  {Banerjee}},\ }\bibfield  {title} {\bibinfo {title} {Topological charge
  excitations and {Green's} function zeros in paramagnetic {Mott} insulators},\
  }\href {https://doi.org/10.1103/4k4y-4hj4} {\bibfield  {journal} {\bibinfo
  {journal} {Phys. Rev. B}\ }\textbf {\bibinfo {volume} {112}},\ \bibinfo
  {pages} {085105} (\bibinfo {year} {2025})}\BibitemShut {NoStop}%
\bibitem [{\citenamefont {Seki}\ and\ \citenamefont
  {Yunoki}(2017)}]{SekiYunoki17}%
  \BibitemOpen
  \bibfield  {author} {\bibinfo {author} {\bibfnamefont {K.}~\bibnamefont
  {Seki}}\ and\ \bibinfo {author} {\bibfnamefont {S.}~\bibnamefont {Yunoki}},\
  }\bibfield  {title} {\bibinfo {title} {Topological interpretation of the
  {Luttinger} theorem},\ }\href {https://doi.org/10.1103/PhysRevB.96.085124}
  {\bibfield  {journal} {\bibinfo  {journal} {Phys. Rev. B}\ }\textbf {\bibinfo
  {volume} {96}},\ \bibinfo {pages} {085124} (\bibinfo {year}
  {2017})}\BibitemShut {NoStop}%
\bibitem [{\citenamefont {Luttinger}(1960)}]{Luttinger60}%
  \BibitemOpen
  \bibfield  {author} {\bibinfo {author} {\bibfnamefont {J.~M.}\ \bibnamefont
  {Luttinger}},\ }\bibfield  {title} {\bibinfo {title} {Fermi surface and some
  simple equilibrium properties of a system of interacting fermions},\ }\href
  {https://doi.org/10.1103/PhysRev.119.1153} {\bibfield  {journal} {\bibinfo
  {journal} {Phys. Rev.}\ }\textbf {\bibinfo {volume} {119}},\ \bibinfo {pages}
  {1153} (\bibinfo {year} {1960})}\BibitemShut {NoStop}%
\bibitem [{\citenamefont {Rosch}(2007)}]{Rosch07}%
  \BibitemOpen
  \bibfield  {author} {\bibinfo {author} {\bibfnamefont {A.}~\bibnamefont
  {Rosch}},\ }\bibfield  {title} {\bibinfo {title} {Breakdown of {Luttinger's}
  theorem in two-orbital {Mott} insulators},\ }\href
  {https://doi.org/10.1140/epjb/e2007-00312-3} {\bibfield  {journal} {\bibinfo
  {journal} {Eur. Phys. J. B}\ }\textbf {\bibinfo {volume} {59}},\ \bibinfo
  {pages} {495} (\bibinfo {year} {2007})}\BibitemShut {NoStop}%
\bibitem [{\citenamefont {Emery}(1987)}]{Emery87}%
  \BibitemOpen
  \bibfield  {author} {\bibinfo {author} {\bibfnamefont {V.~J.}\ \bibnamefont
  {Emery}},\ }\bibfield  {title} {\bibinfo {title} {Theory of high-{T}$_c$
  superconductivity in oxides},\ }\href
  {https://doi.org/10.1103/PhysRevLett.58.2794} {\bibfield  {journal} {\bibinfo
   {journal} {Phys. Rev. Lett.}\ }\textbf {\bibinfo {volume} {58}},\ \bibinfo
  {pages} {2794} (\bibinfo {year} {1987})}\BibitemShut {NoStop}%
\bibitem [{\citenamefont {Varma}\ \emph {et~al.}(1987)\citenamefont {Varma},
  \citenamefont {Schmitt-Rink},\ and\ \citenamefont
  {Abrahams}}]{VarmaSchmittRinkAbrahams87}%
  \BibitemOpen
  \bibfield  {author} {\bibinfo {author} {\bibfnamefont {C.~M.}\ \bibnamefont
  {Varma}}, \bibinfo {author} {\bibfnamefont {S.}~\bibnamefont
  {Schmitt-Rink}},\ and\ \bibinfo {author} {\bibfnamefont {E.}~\bibnamefont
  {Abrahams}},\ }\bibfield  {title} {\bibinfo {title} {Charge transfer
  excitations and superconductivity in ``ionic'' metals},\ }\href
  {https://doi.org/10.1016/0038-1098(87)90407-8} {\bibfield  {journal}
  {\bibinfo  {journal} {Solid State Commun.}\ }\textbf {\bibinfo {volume}
  {62}},\ \bibinfo {pages} {681} (\bibinfo {year} {1987})}\BibitemShut
  {NoStop}%
\bibitem [{\citenamefont {Vojta}(2010)}]{Vojta10}%
  \BibitemOpen
  \bibfield  {author} {\bibinfo {author} {\bibfnamefont {M.}~\bibnamefont
  {Vojta}},\ }\bibfield  {title} {\bibinfo {title} {Orbital-selective {Mott}
  transitions: {Heavy} fermions and beyond},\ }\href
  {https://doi.org/10.1007/s10909-010-0206-3} {\bibfield  {journal} {\bibinfo
  {journal} {J. Low Temp. Phys.}\ }\textbf {\bibinfo {volume} {161}},\ \bibinfo
  {pages} {203} (\bibinfo {year} {2010})}\BibitemShut {NoStop}%
\bibitem [{\citenamefont {Meurant}\ and\ \citenamefont
  {Strako{\v{s}}}(2006)}]{MeurantStrakos06}%
  \BibitemOpen
  \bibfield  {author} {\bibinfo {author} {\bibfnamefont {G.}~\bibnamefont
  {Meurant}}\ and\ \bibinfo {author} {\bibfnamefont {Z.}~\bibnamefont
  {Strako{\v{s}}}},\ }\bibfield  {title} {\bibinfo {title} {The {Lanczos} and
  conjugate gradient algorithms in finite precision arithmetic},\ }\href
  {https://doi.org/10.1017/S096249290626001X} {\bibfield  {journal} {\bibinfo
  {journal} {Acta Numer.}\ }\textbf {\bibinfo {volume} {15}},\ \bibinfo {pages}
  {471} (\bibinfo {year} {2006})}\BibitemShut {NoStop}%
\bibitem [{\citenamefont {Poilblanc}(1991)}]{Poilblanc91}%
  \BibitemOpen
  \bibfield  {author} {\bibinfo {author} {\bibfnamefont {D.}~\bibnamefont
  {Poilblanc}},\ }\bibfield  {title} {\bibinfo {title} {Twisted boundary
  conditions in cluster calculations of the optical conductivity in
  two-dimensional lattice models},\ }\href
  {https://doi.org/10.1103/PhysRevB.44.9562} {\bibfield  {journal} {\bibinfo
  {journal} {Phys. Rev. B}\ }\textbf {\bibinfo {volume} {44}},\ \bibinfo
  {pages} {9562} (\bibinfo {year} {1991})}\BibitemShut {NoStop}%
\end{thebibliography}%

\end{document}